\documentclass[%
 reprint,
 amsmath,amssymb,
 aps,
]{revtex4-2}

\usepackage{graphicx}
\usepackage{dcolumn}
\usepackage{bm}
\usepackage{amsmath}
\usepackage{amsfonts}
\usepackage{amsthm}
\newtheorem{theorem}{Theorem}
\newtheorem{corollary}[theorem]{Corollary}
\newtheorem{lemma}[theorem]{Lemma}
\newtheorem{remark}[theorem]{Remark}
\newtheorem{definition}[theorem]{Definition}
\newtheorem{prop}[theorem]{Proposition}

\usepackage{xcolor}
\usepackage{mleftright}
\definecolor{darkblue}{RGB}{0, 0, 255}
\definecolor{reddish}{rgb}{.8, 0.2, 0.2}
\usepackage[hidelinks]{hyperref}
\hypersetup{
	colorlinks=true,
	citecolor=darkblue,
	linkcolor=reddish,
	urlcolor=darkblue,
	pdfauthor={},
	pdfsubject={}
}
\usepackage{physics}
\usepackage{mathtools}
\usepackage{float}

\usepackage{booktabs} 

\usepackage{xcolor}

\usepackage{aliascnt} 
\usepackage{hyperref}
\usepackage{cleveref}
\usepackage{float}

\usepackage{comment}
\DeclareMathOperator{\Sym}{Sym}

\DeclareMathOperator{\diag}{diag}

\NewDocumentCommand{\pDist}{ O{M} O{\ensuremath{\eta} } m }{\ensuremath{p_{#3}  }}
\NewDocumentCommand{\piDist}{ O{N} O{\ensuremath{\eta} } m }{\ensuremath{\pi_{#3}  }}
\NewDocumentCommand{\snIrrepDim}{ O{N} O{M} }{\ensuremath{ m_{#2, #1} }}

\NewDocumentCommand{\PhiChannel}{ O{\ensuremath{\eta}} O{M} O{N} }{\ensuremath{ \Phi_{#2 \to #3}^{#1} }}
\NewDocumentCommand{\unnormalPhiChannel}{ O{\ensuremath{\eta}} O{M} O{N} }{\ensuremath{ \Psi_{#2 \to #3}^{#1} }}

\NewDocumentCommand{\cloneChannel}{ O{s} O{N} }{\ensuremath{ C_{#1 \to #2} }}
\NewDocumentCommand{\traceChannel}{ O{s} O{M}}{\ensuremath{ L_{#2 \to #1} }}

\newcommand{\dicke}[2]{\ket{D_{#2}^{#1}}}

\newtheoremstyle{suppplain}
  {6pt}{6pt}{\itshape}{}{\bfseries}{.}{.5em}
  {\thmname{#1}\thmnumber{ (#2)}\thmnote{ \textnormal{(#3)}}}

\newtheoremstyle{suppdefinition}
  {6pt}{6pt}{\normalfont}{}{\bfseries}{.}{.5em}
  {\thmname{#1}\thmnumber{ (#2)}\thmnote{ \textnormal{(#3)}}}

\theoremstyle{suppplain}
\newtheorem{supptheorem}{Theorem}[section]
\newtheorem{supplemma}[supptheorem]{Lemma}
\newtheorem{suppproposition}[supptheorem]{Proposition}
\newtheorem{suppcorollary}[supptheorem]{Corollary}

\theoremstyle{suppdefinition}
\newtheorem{suppdefinition}[supptheorem]{Definition}

\crefname{supptheorem}{theorem}{theorems}
\Crefname{supptheorem}{Theorem}{Theorems}
\crefname{supplemma}{lemma}{lemmas}
\Crefname{supplemma}{Lemma}{Lemmas}
\crefname{suppproposition}{proposition}{propositions}
\Crefname{suppproposition}{Proposition}{Propositions}
\crefname{suppcorollary}{corollary}{corollaries}
\Crefname{suppcorollary}{Corollary}{Corollaries}
\crefname{suppconjecture}{conjecture}{conjectures}
\Crefname{suppconjecture}{Conjecture}{Conjectures}
\crefname{suppdefinition}{definition}{definitions}
\Crefname{suppdefinition}{Definition}{Definitions}

\def\an{\hat a}

\usepackage{amsfonts}
\usepackage{amsmath}
\usepackage{amssymb}
\usepackage{braket}
\usepackage{xcolor} 
\usepackage{mleftright}
    \mleftright 
\usepackage{amsthm}
\usepackage{thmtools, thm-restate}
\usepackage[normalem]{ulem}
\usepackage{mathtools}
\usepackage{tikz}
\usepackage{graphicx}
\usetikzlibrary{arrows.meta}

\usepackage{titlesec}

\theoremstyle{definition}

\newcommand{\conj}[1]{\overline{#1}}

\def\Dis{\hat{D}}
\def\Sym{\text{Sym}}

\makeatletter
\newcommand{\cbigoplus}{\DOTSB\cbigoplus@\slimits@}
\newcommand{\cbigoplus@}{\mathop{\widehat{\bigoplus}}}
\makeatother

\def\id{\mathbb I}
\DeclareMathOperator\idMap{id}

\newcommand{\aug}[2]{\left[#1 \;|\; #2 \;\right]}

\def\Re{\text{Re}\,}
\def\Im{\text{Im}\,}
\def\im{\text{im}\,}

\DeclareMathOperator{\out}{out}

\def\G{\mathcal G}

\def\Typ{\text{Typ}}

\def\Fother{\tilde F}

\def\C{\mathbb C}
\def\R{\mathbb R}

\def\ifShowColor{\iffalse}

\newif\ifshowproof

\newcommand{\condColor}[1]{
    \ifShowColor
        \color{#1}
    \fi
}

\begin{document}

\preprint{APS/123-QED}

\title{Quantum capacity of qubit channels in Gaussian-land}  

\author{Rabsan Galib Ahmed$^{1}$}
\email{rgahmed@uwaterloo.ca}
\author{Sujeet Bhalerao$^{2}$}%
\email{sgb4@illinois.edu}
\author{Sungjai Lee$^{1}$}%
\email{sungjai.lee@uwaterloo.ca}
\author{Felix~Leditzky$^{2}$}%
\email{leditzky@illinois.edu}
\author{Debbie Leung$^{1,3}$}%
\email{wcleung@uwaterloo.ca}
\author{Luke Schaeffer$^{1}$}%
\email{lschaeffer@uwaterloo.ca}
\author{Graeme Smith$^{1}$}%
\email{graeme.smith@uwaterloo.ca}
\affiliation{$^1$University of Waterloo, Waterloo, Ontario, Canada.\\
$^2$University of Illinois Urbana-Champaign, Urbana, Illinois, USA.\\
$^3$Perimeter Institute for Theoretical Physics, Waterloo, Ontario, Canada.
}%


\date{\today}

\begin{abstract}
This paper is concerned with quantum capacity for qubit channels, focusing on whether the capacity is positive or zero. 
We provide a simple criterion for positive quantum capacity for many qubit channels which vastly extends the previously known region, narrows down the gap to the antidegradable region, and entirely eliminates it for two important channel families.  
More specifically, we derive analytic lower bounds for the quantum capacity in two steps, each of independent interest.  
%
%
First, we go from qubit-land to Gaussian-land.  
We show that a (single mode) Gaussian channel always emerges in the limit of asymptotically many uses of a qubit channel if the joint input is restricted to the symmetric subspace of the qubit channel inputs.  We further characterize all possible Gaussian channels that can emerge from an arbitrary qubit channel.  
%
%
Second, we show that the coherent information is positive for any Gaussian channel that is not antidegradable, using a new code construction based on state discrimination.    
These two steps can be composed seamlessly, by controlling the convergence and optimizing the emerging Gaussian channel, to certify positive quantum capacity. 
We highlight our expanded positive capacity region by the improvement of the best known approximate lower bounds for noise thresholds: from 0.2029161 to 0.2196699 for the depolarizing channel, from 0.1180673 to 0.1464466 for the two-Pauli channel, from 0.1183711 to 0.1464466 for the independent XZ channel, and from the range 0.4040-0.4534 to 0.5 for the generalized amplitude-damping channel.  For the last two channel families, the positive capacity region ends at the antidegradable point, closing the gap.  
Finally, we extend the Gaussian emergence phenomenon to qubit channels followed by an erasure channel. 
Our correspondence provides new rates for the dephrasure channel even though its positive capacity zone is known.    
\end{abstract}

\maketitle




{ 
\titlespacing*{\section}{0pt}{1.4\baselineskip}{0.5\baselineskip}
\titlespacing*{\subsection}{0pt}{0.8\baselineskip}{0.5\baselineskip}

\titleformat*{\section}{\normalfont\normalsize\bfseries\raggedright}
\titleformat*{\subsection}{\normalfont\normalsize\bfseries\raggedright}

\section{Introduction}

How much quantum information can a quantum device retain in the presence of environmental noise? This fundamental question lies at the heart of quantum information science due to its relevance for quantum error correction, quantum information storage, and reliable quantum communication through noisy channels. 
When the environmental noise is modeled as a memoryless quantum channel, the precise information-theoretic answer to the above question is called the \emph{quantum capacity}; its value can be expressed in terms of an optimization of a \emph{regularized} entropic quantity called the coherent information   \cite{schumacher1996quantum,schumacher1996entanglement,lloyd1997capacity, barnum1998information, barnum2000capacities,shor2002quantum,devetak2005private}.
The coherent information measures certain input/output correlations of the channel, optimized over the input.  Regularization means that the coherent information  optimization is performed over a growing number of channel copies and then normalized by that number.

If the coherent information is additive for tensor product channels, then the coherent information evaluated on one copy of the channel is the quantum capacity.  This holds for a few special classes of channels \cite{horodecki2000binding,devetak2005simultaneous,bhalerao2026singleletter,mao2026quantumcapacitylownoisechannels}.  
However, the coherent information can be superadditive for special joint inputs which we call superadditive quantum codes~\cite{shor1996quantumerrorcorrectingcodesneed,divincenzo1998capacity,smith2006degenerate,fern2008lower,bausch2020neural,bausch2021errorthresholds,bhalerao2025improvingquantumcommunicationrates,agarwal2026enhanced}.  
The coherent information is an achievable rate of faithful quantum communication, and hence this superadditivity is desirable from an operational viewpoint.   
Meanwhile, superadditivity makes the regularization in the quantum capacity formula necessary in general, and computing the capacity highly challenging as a result. 
Worse yet, even just detecting positive quantum capacity may require solving an unbounded optimization problem \cite{cubitt2015unbounded,bhalerao2026singleletter}. In response to these complications, the research community has developed various methods to approximate the quantum capacity of quantum channels~\cite{smith2008additive,smith2008symmetric,leung2009continuity,ouyang2014bounds,sutter2017approximate,tomamichel2017strong,leditzky2017useful,leditzky2018low,wang2018semidefinitequantum,wang2021pursuing,kianvash2022bounding}.

Inspired by earlier constructions of superadditive quantum codes \cite{shor1996quantumerrorcorrectingcodesneed,divincenzo1998capacity,smith2006degenerate,fern2008lower,bausch2021errorthresholds}, the recent work \cite{bhalerao2025improvingquantumcommunicationrates} 
focused on codes with permutation symmetry.  
The benefits are two-fold.  By leveraging the representation theory of the symmetric group and Schur-Weyl duality, the authors developed an efficient algorithm to compute the coherent information for this ansatz.  Furthermore, the restriction to optimize over permutation-invariant codes instead of general ones  substantially improved the lower bounds on the quantum capacity of various quantum channels of interest \cite{bhalerao2025improvingquantumcommunicationrates}. This approach was extended in \cite{agarwal2026enhanced} to further improve lower bounds on quantum capacity, including that for the well-known qubit depolarizing channel.  
These results show that permutation symmetry goes beyond being just a helpful computational tool, as it provides an excellent ansatz for superadditive quantum codes for improving communication rates and certifying positive quantum capacities.

This observation was further corroborated in the recent work \cite{choir2026} by the present authors.
A Gaussian comb structure of the symmetric quantum codes for the depolarizing channel found in \cite{agarwal2026enhanced} hinted at a connection to Gaussian channels, which we made mathematically precise in \cite{choir2026}: When restricting the independent and identically distributed (i.i.d.) action of the depolarizing channel to the symmetric subspace spanned by permutation-invariant pure states, the discrete-variable channel approximates a continuous-variable Gaussian channel for sufficiently large blocklengths.
A similar effect has also recently been observed in a different context \cite{Lami_2025,grinko2026samplecomplexityquantumresource}.
This connection provides a pleasing physical interpretation of the depolarizing channel in the large blocklength limit and further adds to our understanding of superadditivity.
Moreover, it gives a substantial numerical advantage in the study of the quantum capacities of \emph{both} channels, resulting in very significant improvements on their lower bounds in \cite{choir2026}.  

While the emergence of the Gaussian channel in \cite{choir2026} hinges on the special structure of the depolarizing channel, we noted the conceptual reminiscence to local asymptotic normality \cite{Gu__2006}, which holds more generally.  This paper reports on progress in extending this correspondence to a wider class of channels including \emph{all} qubit channels, and applications in the study of their quantum capacities. 



\section{Our contributions.} 
\label{sec:contributions}


The starting point of the present work, which is the first major result of this paper, is the generalization of the aforementioned observation concerning emergence: we show that \emph{any} qubit channel restricted to the symmetric subspace of the channel inputs spawns a Gaussian channel in the limit of asymptotically many copies of the qubit channel.  This is presented in  
Section \ref{sec:correspondence}, followed by a   
tight convergence proof in Section \ref{sec:convergence}.    
Interestingly, as in \cite{choir2026}, the emergence depends on identifying a Dicke basis in the symmetric space of the inputs with the Fock states for the Gaussian channel, and relies on a geometric characterization of the qubit channel ~\cite{KingRuskai2001,RuskaiSzarekWerner2002}.  
The choice of this Dicke basis can determine what Gaussian channel will emerge from the same qubit channel, and we provide a complete characterization of all emergent Gaussian channels from a given qubit channel in Section~\ref{sec:basis-choice}.  
Our proposed correspondence enables results for any emergent Gaussian channel (numerics, coding techniques, lower bounds for capacities) to be transferred seamlessly to the original qubit channel \footnote{We omit our companion numerical results due to our second main result described in Sec.~\ref{sec:contributions}.}. 

In our second result, we took inspiration from very recent (AI) ideas reported in \cite{yu_2026_25136214} concerning positive capacity for Gaussian channels.  In Section \ref{sec:positive-CI-for-non-AD-Gaussian-channels}, we provide a detailed code construction based on state discrimination and a proof that the coherent information is positive for any single-mode Gaussian channel that is not antidegradable.  

In Section \ref{sec:channel-results}, we combine these two results, optimizing the emergent Gaussian channels in the first step, to certify positive quantum capacity for many qubit channels. 
To illustrate the much expanded known positive capacity region, we highlight some quantitative improvements of the best known approximate lower bounds for noise thresholds: from 0.2029161 to 0.2196699 for the depolarizing channel, from 0.1180673 to 0.1464466 for the two-Pauli channel, from 0.1183711 to 0.1464466 for the independent XZ channel, and from the range 0.4040-0.4534 to 0.5 for the generalized amplitude-damping channel.  For the last two channel families, the positive capacity region ends at the antidegradable point, thus closing the gap.  

Finally, we extend the Gaussian emergence phenomenon to qubit channels followed by an erasure channel in Section \ref{sec:erasure}.
For example, our correspondence gives improved achievable rates for the dephrasure channel even though its positive capacity zone is known.    

We hope this paper provides useful conceptual and technical ideas for the study of qubit channels and beyond.  In particular, Gaussian-land appears to encapsulate the most relevant features of discrete channels used in asymptotically largely numbers, while being just simple enough to be understood.   



\section {Preliminaries.}


For a Hilbert space $\mathcal{H}$ we denote by $\mathcal{L}(\mathcal{H})$ the algebra of linear operators on $\mathcal{H}$.
We denote the symmetric subspace of $n$ qubits by $\Sym^n(\mathbb{C}^2)$.  
Schur-Weyl duality yields the decomposition
\begin{equation}
(\mathbb{C}^2)^{\otimes n}\cong\bigoplus_{k=0}^{\lfloor n/2\rfloor}\Sym^{n-2k}(\mathbb{C}^2)\otimes\mathcal{P}_{n,k},
\label{eq:conv-sw}
\end{equation}
where $\mathcal{P}_{n,k}$ is an irreducible representation of $S_n$ of dimension $\binom{n}{k}{-}\binom{n}{k-1}$. We refer to $k$ as the spin sector. For every $2\times2$ matrix $B$ we have
\begin{equation}
B^{\otimes n}\cong\bigoplus_{k=0}^{\lfloor n/2\rfloor}(\det B)^k\,S_{n-2k}(B)\otimes\mathbb{I}_{n,k},
\label{eq:conv-iid}
\end{equation}
where $S_N(B)$ is the restriction of $B^{\otimes N}$ to $\Sym^N(\mathbb{C}^2)$ and $\mathbb{I}_{n,k}$ is the identity on $\mathcal{P}_{n,k}$.

A qubit channel $\mathcal{N}$ is a completely positive, trace-preserving, linear map from $\mathcal{L}(\mathbb{C}^2)$ to itself.  We will use several representations of $\mathcal{N}$.  
\begin{itemize}
\item The Kraus representation: For $\rho \in \mathcal{L}(\mathbb{C}^2)$, 
\begin{equation}
\mathcal{N}(\rho) = \sum_k A_k \rho A_k^\dagger
\end{equation}
where $A_k \in \mathcal{L}(\mathbb{C}^2)$ for all $k$ and $\sum_k A_k^\dagger A_k = \mathbb{I}_2$.  

\item The Choi representation: 
Let $\Phi = \sum_{i,j=0}^1 \ketbra{i}{j}\otimes \ketbra{i}{j}$ be the unnormalized maximally entangled state on $RA$.  The Choi matrix of $\mathcal{N}$ is given by \begin{equation} 
J(\mathcal{N}) = (\mathrm{id}_R \otimes \mathcal{N}) (\Phi),
\label{eq:kraus}
\end{equation}
while the Choi state is the normalized $J(\mathcal{N}) / 2$.  

\item The linear representation:
Every qubit channel $\mathcal{N}$ can be written in a canonical
form~\cite{KingRuskai2001,RuskaiSzarekWerner2002}
\begin{equation}
    \mathcal{N}(\rho)
    = U \mathcal{N}_{\vec t,A}
    (V \rho V^\dagger) U^\dagger,
\end{equation}
for some unitaries $U,V \in U(2)$. Writing a qubit state in its Bloch
representation,
\begin{equation}
    \rho = \frac{1}{2}
    \left(I + \vec r \cdot \vec \sigma \right),
\label{eq:bloch}
\end{equation}
the channel $\mathcal{N}_{t,A}$ acts on the
Bloch vector $r$ as
\begin{equation}
    \vec r \longmapsto A\vec r + \vec t,
\label{eq:channel-lin-rep}
\end{equation}
where $A$ is a $(3\times 3)$-matrix and $\vec t$ is a $3$-vector.
Since the choice of bases for the input and output does not affect the coherent information or the capacity of $\mathcal{N}$, without loss of generality, we can take $U=V=\mathbb{I}_2$ in the above.  Therefore throughout the paper, our qubit channel $\mathcal{N}$ is specified by $A,\vec t$ as in \eqref{eq:channel-lin-rep}. 
\end{itemize}

For any basis $\{|0\rangle, |1\rangle\}$ on $\mathbb{C}^2$, we can define a corresponding Dicke basis for the $n+1$ dimensional symmetric subspace $\Sym^n(\mathbb{C}^2)$ as:
\begin{equation}
\dicke{n}{k}=  \frac{1}{\sqrt{ \binom{n}{k} }}   \hspace*{0.5ex}  
\sum_{ x\in W_{n,k} } \ket{x} \,,
\qquad k=0,\dots n,
\label{eq:dicke}
\end{equation}
where $W_{n,k}$ is the set of all $n$-bit strings with Hamming weight $k$. We call $k$ the excitation number of $\dicke{n}{k}$.

The input and output of a (single-mode) Gaussian channel is a single bosonic mode, which is spanned by Fock states $\{\ket{k}: k\in \{0\}\cup\mathbb{N}\}$ where $\mathbb{N}$ is the infinite set of all natural numbers.  

Let $(\an,\an^\dagger)$ be the annihilation and creation operators, defined by $\an \ket{k} = \sqrt{k} \ket{k-1}$.  Note that $[\an,\an^\dagger] = \id$.  
For a quantum state $\rho$ on the bosonic mode, we define 
\begin{eqnarray}
 Q=\an+\an^\dagger,~~ P=(\an-\an^\dagger)/i,~~ R=\begin{pmatrix}Q\\P\end{pmatrix}  \,.
 \label{eqn:quadratures}
\end{eqnarray}
Furthermore, define the mean displacement 
\begin{align}
 m=\begin{pmatrix}\langle Q\rangle \\\langle P\rangle \end{pmatrix},
\end{align}
and the covariance matrix 
\begin{align}
V=\begin{pmatrix}
\operatorname{Var}(Q) & \operatorname{Cov}(Q,P) \\
\operatorname{Cov}(Q,P) & \operatorname{Var}(P)
\end{pmatrix},
\end{align}
where 
$\operatorname{Var}(Q) = \langle Q^2\rangle -\langle Q\rangle^2$, similarly for $\operatorname{Var}(P)$, and 
$\operatorname{Cov}(Q,P)
=\frac{1}{2}\langle QP+PQ\rangle
-\langle Q\rangle\langle P\rangle$.  
Then, a Gaussian channel $\mathcal{G}$ is defined by the transformation on the displacement and covariance matrix: 
\begin{equation}
\mathcal{G}: \quad m \mapsto Km+d, \qquad
V \mapsto KVK^T+M,
\label{eq:gaussian}
\end{equation}
where $K$ is a real matrix, $d$ is a real displacement vector,
and $M$ is a real symmetric positive semidefinite noise matrix
satisfying the complete positivity condition
\begin{align}
M+i(\Omega-K\Omega K^T)\geq 0,
\qquad
\Omega=\begin{pmatrix}0&1\\-1&0\end{pmatrix}.
\end{align}
Note that the above characterization of the Gaussian channel is applicable to all inputs, not just Gaussian states.  Furthermore, the single-mode Gaussian channel is antidegradable if and only if $\sqrt{\det M} \geq \det K$ \cite{lami2019extendibility}, in which case the Gaussian channel has zero quantum capacity.  

The \emph{coherent information} of a state $\rho$ (on the input space $A$) with purification $\ket{\psi}$ on $RA$ through a
channel $\mathcal{N}$ is 
\begin{align} 
I_c(\rho,\mathcal{N})=S(\mathcal{N}(\rho))-S\bigl((\mathrm{id}_R\otimes\mathcal{N})(\dyad{\psi})\bigr).
\end{align}
The \emph{coherent information} of the channel $\mathcal{N}$ is optimized over the input: 
\begin{align} 
I_c(\mathcal{N}) = \max_\rho I_c(\rho,\mathcal{N}).
\end{align}
The quantum capacity of $\mathcal{N}$ is shown to be the \emph{regularized} coherent information \cite{schumacher1996quantum,schumacher1996entanglement,lloyd1997capacity, barnum1998information, barnum2000capacities,shor2002quantum,devetak2005private}: 
\begin{align} 
Q(\mathcal{N})=\lim_{n\to\infty}\frac{1}{n} I_c(\mathcal{N}^{\otimes n}).
\end{align}
In particular, for any $k \in \mathbb{N}$ and input $\rho$ to $\mathcal{N}^{\otimes k}$, the coherent information $\frac{1}{k}I_c(\rho,\mathcal{N}^{\otimes k})$ is an achievable rate for reliable quantum communication, and thus a lower bound on the quantum capacity \cite{lloyd1997capacity,shor2002quantum,devetak2005private}.  

It is thus crucial to understand, for given $\mathcal{N}_1, \mathcal{N}_2$, whether the coherent information is additive:
\begin{align}
I_c(\mathcal{N}_1 \otimes \mathcal{N}_2) \overset{?}{=} I_c(\mathcal{N}_1) + I_c(\mathcal{N}_2) \,.   
\end{align}
While the rate sum on the RHS corresponds to an optimization over tensor product inputs, the optimization on the LHS is over all joint inputs for $\mathcal{N}_1 \otimes \mathcal{N}_2$.
Restricting this optimization to product inputs shows that the RHS always lower-bounds the LHS.
A \emph{strict} inequality resulting from a joint input for $\mathcal{N}_1 \otimes \mathcal{N}_2$ with coherent information exceeding the RHS, called a \emph{superadditive} code, has been observed for some channels, see for example \cite{shor1996quantumerrorcorrectingcodesneed,divincenzo1998capacity,smith2006degenerate,fern2008lower,bausch2020neural,bausch2021errorthresholds,bhalerao2025improvingquantumcommunicationrates,agarwal2026enhanced}.   
Reference \cite{devetak2005simultaneous} shows that if both $\mathcal{N}_1,\mathcal{N}_2$ are \emph{degradable}, the coherent information is additive.  Consequently, if $\mathcal{N}$ is degradable, so is $\mathcal{N}^{\otimes k}$, and $Q(\mathcal{N}) = I_c(\mathcal{N})$.  
Most channels are not degradable, and we do not know their quantum capacities.  In fact it is unknown if $Q(\mathcal{N})$ is positive or zero
for many channels, including those with $I_c(\mathcal{N}^{\otimes k}) = 0$ for arbitrarily large $k$ \cite{cubitt2015unbounded,bhalerao2026singleletter}.  

Having covered the preliminaries, we can now present our two main results.  


\section{Result 1: From qubit-land to Gaussian-land}


\subsection{The correspondence.} 
\label{sec:correspondence}

We first desribe how the emergent Gaussian channel $\mathcal{G}$ depends on the original qubit channel $\mathcal{N}$, or equivalently, on $A, \vec t$ in the linear representation described in \eqref{eq:channel-lin-rep} in the previous section. 
We will discuss the mathematical details of the convergence of $n$ copies of $\mathcal{N}$ on the symmetric subspace to a Gaussian channel $\mathcal{G}$ as $n$ grows in Sec.~\ref{sec:convergence}.

Note that the emergence of a Gaussian channel from many uses of a qubit channel relies on the identification of the Dicke states with the Fock states.  Therefore, the emergent Gaussian channel generally depends on the choice of basis on $\mathbb{C}^2$ that defines the Dicke basis.  We will discuss in Sec.~\ref{sec:basis-choice} how to choose a good Dicke basis to obtain an emergent Gaussian channel giving a good lower bound for the threshold.  


Choose an arbitrary orthonormal basis $\{\ket{0_e},\ket{1_e}\}$ for $\mathbb{C}^2$, and let $e$ be the unit Bloch vector of $\dyad{0_e}{0_e}$ as defined in \eqref{eq:bloch}.  
%
%
%
Note that $\mathcal{N}(\dyad{0_e}{0_e})^{\otimes n}$ should correspond to the output of the Gaussian channel when the input is the vacuum state.  The emergent Gaussian channel $\mathcal{G}$ can be computed in terms of the $K, M, d$ characterization in \eqref{eq:gaussian} in three steps:  

\vspace*{1ex}

{\bf Step (i):} Fix the remaining two input directions, by  
first choosing a unit vector $\vec e_1$ perpendicular to $\vec e$, and set $\vec e_2= \vec e\times \vec e_1$.
Then $(\vec e_1,\vec e_2,\vec e)$ is right-handed. The relative phase of the qubit basis
can be fixed by setting
\begin{equation}
 \ket{1_e}=(\vec e_1\cdot\vec \sigma)\ket{0_e}.
\end{equation}
The Pauli $X,Y,Z$ operators in this basis point along $\vec e_1,\vec e_2,\vec e$,
respectively. 

\vspace*{1ex}

{\bf Step (ii):} Align the output frame with the output reference, by computing 
\begin{equation}\label{eq:reference}
 \vec r_e=A\vec e+\vec t,\qquad s=|\vec r_e|.
\end{equation}
Note that we can always choose $\vec e$ to ensure $s>0$, 
except for the completely depolarizing channel (a special case with known zero quantum capacity which we exclude from our derivations).  
We thus define $\vec f=\vec r_e/s$. Next, we choose a unit vector $\vec f_1\perp \vec f$, and let 
$\vec f_2=\vec f\times \vec f_1$, so that $(\vec f_1,\vec f_2,\vec f)$ is also right-handed. 
As in Step (i), we fix the relative phase of the eigenvectors $\ket{0_f}$ and $\ket{1_f}$ of $\mathcal{N}(\dyad{0_e}{0_e})$, with the larger eigenvalue first, by setting $\ket{1_f}=(\vec f_1\cdot\vec \sigma)\ket{0_f}$. 
%

\vspace*{1ex}

{\bf Step (iii):} The emergent Gaussian channel is given by  
$m\mapsto Km$ and $V\mapsto KVK^T+M$, where 
\begin{equation}\label{eq:emerge}
 \boxed{
 K= \frac{1}{\sqrt{s}} (\vec f_1,\vec f_2)^{T} A \; (\vec e_1,\vec e_2), ~
 M=\frac{1}{s}\mathbb{I}_2 -KK^T \,.}
\end{equation}
Note that the displacement vector $d$ is zero.  To see this, consider $\mathcal{G}(\dyad{0}{0})$, corresponding to $\lim_{n \rightarrow \infty} T_n\bigl(\mathcal{N}(\dyad{0_e}{0_e})^{\otimes n}\bigr)$ with the decoder $T_n$ defined in Sec.~\ref{sec:convergence}, which has zero displacement. Note also that the above equation applies for $s>0$, but the case $s=1$ is special in the convergence proof.  



\subsection{Convergence} 
\label{sec:convergence}

We now show that $n$ uses of $\mathcal{N}$ on the symmetric subspace converge to the Gaussian channel $\mathcal{G}$ as $n$ grows. 
Throughout this part we fix the basis $\{\ket{0_e},\ket{1_e}\}$ from Sec.~\ref{sec:correspondence} and write $\ket0\equiv \ket{0_e}$ and $\ket1\equiv \ket{1_e}$. 
Let $\mathcal{E}_n$ be the encoder that maps the Fock state $\ket{j}$ to the Dicke state $\dicke{n}{j}$ with $j$ excitations for $j\le n$, and resets Fock states with more than $n$ excitations to $\ket{0}^{\otimes n}$. 
At the output we use the decoder $T_n$ that acts on the decomposition \eqref{eq:conv-sw} by tracing out $\mathcal{P}_{n,k}$, mapping the Dicke state $\dicke{n-2k}{\ell}$ to the Fock state $\ket{\ell}$, and forgetting the label $k$. 
Here the Dicke states are defined with respect to the eigenbasis $\{\ket{0_f},\ket{1_f}\}$ of $\mathcal{N}(\ketbra{0}{0})$ from Step (ii), with the larger eigenvalue first. 
This decoder is also used in local asymptotic normality~\cite{Gu__2006}. 
Together, they define the channel
\begin{equation}
\Phi_n(X)=T_n\bigl(\mathcal{N}^{\otimes n}(\mathcal{E}_n(X))\bigr).
\label{eq:conv-phi}
\end{equation}
Since $n$ qubits can only encode up to $n$ excitations, we constrain the mean energy of the input. For the difference $\Delta$ of two channels acting on a bosonic mode $A$ we use the energy-constrained diamond norm \cite{Shirokov_2018,winter2017energy}
\begin{equation}
\norm{\Delta}_{\diamond,E}=\sup_{\rho_{AR}}\norm{(\Delta\otimes\mathrm{id}_R)(\rho_{AR})}_1,
\label{eq:conv-norm}
\end{equation}
where the supremum is over all states $\rho_{AR}$ with an arbitrary reference system $R$ and mean energy ${\Tr(\an^\dagger\an\,\rho_A)\le E}$.

\begin{theorem}\label{thm:convergence-main}
Let $s>0$ be the length of the Bloch vector of $\mathcal{N}(\ketbra{0_e}{0_e})$, and let $\mathcal{G}$ be the Gaussian channel given by \eqref{eq:emerge} for this basis. For every $E\ge0$,
\begin{equation}
\lim_{n\to\infty}\norm{\Phi_n-\mathcal{G}}_{\diamond,E}=0.
\label{eq:conv-main}
\end{equation}
\end{theorem}

Note that the input may have infinite support in the Fock basis, and there is no energy constraint on the reference system or on the output of the channels.

\begin{proof}[Proof sketch]
To describe the action of $\mathcal{N}^{\otimes n}$ on the operators $\ketbra*{D^n_j}{D^n_l}$, we first study the action on product vectors. For $z\in\mathbb{C}$, consider the unnormalized tensor power state
\begin{equation}
\ket{e_n(z)}\coloneqq \Bigl(\ket0+\frac{z}{\sqrt n}\ket1\Bigr)^{\otimes n}=\sum_{j=0}^n c_{n,j}\frac{z^j}{\sqrt{j!}}\dicke{n}{j},
\label{eq:conv-en}
\end{equation}
where $c_{n,j}\to1$ as $n\to\infty$ for fixed $j$. The corresponding vector of the bosonic mode is the unnormalized coherent state $\ket{e(z)}=\sum_j z^j\ket{j}/\sqrt{j!}$.
For $z,w\in\mathbb{C}$ we compare the operators
\begin{equation}
\begin{aligned}
F_n(z,w)&\coloneqq T_n\bigl(\mathcal{N}^{\otimes n}(\ketbra{e_n(z)}{e_n(\conj w)})\bigr),\\
F(z,w)&\coloneqq \mathcal{G}(\ketbra{e(z)}{e(\conj w)}).
\end{aligned}
\label{eq:conv-kernels}
\end{equation}
Consider the normalized coherent state $ \ket{z}=e^{-|z|^2/2}\ket{e(z)} $. Then $ \mathcal{G}(\ketbra{z}{\conj w})=e^{-(|z|^2+|w|^2)/2}F(z,w) $. Since $c_{n,j}\to1$, the same relation holds between $\Phi_n(\ketbra{z}{\conj w})$ and $F_n(z,w)$ up to an error of at most $(|z|^2+|w|^2)/\sqrt{2n}$ in trace norm (see Lemma~\ref{lem:conv-dyads} in the Supplemental Material).

We now reduce the theorem to the convergence of $F_n$ to $F$. The coherent states resolve the identity, and hence any pure state on $A$ and $R$ can be written as
\begin{equation}
\ket{\psi}=\int_{\mathbb{C}}\frac{d^2z}{\pi}\,\ket{z}\otimes\ket{u_z},\qquad\ket{u_z}=(\bra{z}\otimes\mathbb{I}_R)\ket{\psi}.
\label{eq:conv-cohint}
\end{equation}
The energy constraint implies that restricting the integral to $|z|\le r$ changes $\ket\psi$ by at most $\sqrt{E+1}/r$ in norm, independently of $R$. On this disk, the output of $\Phi_n-\mathcal{G}$ is controlled by the trace norms of the operators $(\Phi_n-\mathcal{G})(\ketbra{z}{\conj w})$ (see Lemma~\ref{lem:conv-disk} in the Supplemental Material). Taking first $n\to\infty$ and then $r\to\infty$, it suffices to show that $F_n(z,w)$ converges to $F(z,w)$ in trace norm for all $z,w\in\mathbb{C}$. Note that $z$ and $w$ are independent here, which is needed to control the off-diagonal operators $\ketbra{z}{\conj w}$.

Next, we compute $F_n$ explicitly. 
From \eqref{eq:conv-kernels}, and using the tensor power definition for $\ket{e_n(z)}$ and $\ket{e_n(\conj w)}$ in \eqref{eq:conv-en}, we have $F_n(z,w)=T_n(B^{\otimes n})$ where $B$ is the $2\times2$ matrix 
\begin{align} 
B \! = \! ~& \mathcal{N} \left( \Bigl( \ket{0_e}+\frac{z}{\sqrt n}\ket{1_e} \Bigr)  \Bigl( \bra{0_e}+\frac{ w}{\sqrt n}\bra{1_e} \Bigr) \right)  \nonumber \\ 
= ~& \mathcal{N}(\ketbra{0_e}{0_e}) + \frac{z\mathcal{N}(\ketbra{1_e}{0_e}) +  w\mathcal{N}(\ketbra{0_e}{1_e})}{\sqrt n} \notag \\
&~ + \frac{z  w}{n}\mathcal{N}(\ketbra{1_e}{1_e}). 
\label{eq:conv-B}
\end{align}
We factor $B$ into a lower triangular, a diagonal and an upper triangular matrix (see \eqref{eq:conv-ldu} in the Supplementary Material), where the entries $a_n$ and $b_n$ of the diagonal matrix converge to the eigenvalues $p_\pm=(1\pm s)/2$ of $\mathcal{N}(\ketbra{0_e}{0_e})$. Using \eqref{eq:conv-iid} we obtain
\begin{equation}
F_n(z,w)=\sum_{k=0}^{\lfloor n/2\rfloor}\pi_k\,G_k,\qquad \pi_k=\binom nk a_n^{n-k}b_n^k,
\label{eq:conv-exact}
\end{equation}
where $G_k$ is, up to a scalar, the product of a raising, a damping and a lowering operator on the symmetric subspace of $n-2k$ qubits.

It remains to take two limits in \eqref{eq:conv-exact}. The first one concerns the weights $\pi_k$, which we consider for all $0\le k\le n$ by setting $G_k=0$ for $k>n/2$. For $z=w=0$ they form a binomial distribution with success probability $p_-$, so that $k/n$ concentrates around $p_-$. For general $z$ and $w$ the weights are complex, and $a_n$ and $b_n$ deviate from $p_\pm$ by terms of order $n^{-1/2}$. However, these terms cancel in the sum $a_n+b_n=1+O(1/n)$ because $\mathcal{N}$ is trace-preserving, and their imaginary parts change $|a_n|$ and $|b_n|$ only by terms of order $1/n$. It follows that $|a_n|+|b_n|=1+O(1/n)$, so that $\sum_k|\pi_k|=(|a_n|+|b_n|)^n$ remains bounded and the concentration around $p_-$ persists.

The second limit concerns the operators $G_k$. In the typical sectors, the number of qubits $n-2k\approx sn$ grows with $n$. The collective raising and lowering operators on $N$ qubits, divided by $\sqrt N$, act on the low excitation levels like $\an^\dagger$ and $\an$ up to an error of order $1/N$, and the high excitation levels are suppressed by the damping factor $(p_-/p_+)^\ell$.

Finally, we combine the two limits and find that $F_n(z,w)$ converges in trace norm to
\begin{equation}
\frac{s}{p_+}\,e^{zw-\frac{xy}{p_+}}\,e^{\frac{y\sqrt s}{p_+}\an^\dagger}\left(\frac{p_-}{p_+}\right)^{\an^\dagger \an}e^{\frac{x\sqrt s}{p_+}\an},
\label{eq:conv-limit-main}
\end{equation}
where $x$ and $y$ are the limits of the upper right and the lower left entry of $\sqrt n\,B$, respectively. For $w=\conj z$ this operator is a multiple of a displaced thermal operator (see \eqref{eqn:tempDef} in the Supplemental Material). It is equal to $F(z,w)$ for all $z,w\in\mathbb{C}$ by \eqref{eqn:temp_equality} and \eqref{eqn:tempEq}.
\end{proof}


\subsection{Importance of basis choice}  
\label{sec:basis-choice}



The choice of input basis $\ket{0_e}, \ket{1_e}$ determines the channel output $\mathcal N\left(\ketbra{0_e}{0_e} \right)$, which in turn is used to identify the emergent Gaussian channel for large $n$.
The input basis choice, which we call the channel \emph{probe}, thus controls the behavior of the Gaussian limit.
Our goal in this section is to identify good choices for this probe.

For example, the probe must be chosen to not output a maximally mixed state, so $s > 0$. Moreover, the off-diagonal elements $\mu, \nu$ of $\mathcal N(\ketbra{1_e}{0_e})$ determine the ``sensitivity'' to perturbations of the input. More specifically, \eqref{eqn:Kdef} in the Supplementary Material shows that the covariance transfer matrix is completely described by the three parameters $s, \mu, \nu$, which depend on the choice of probe $\ket{0_e}$. 
In particular, antidegradability of the emergent Gaussian channel is determined only by the off-diagonal elements, as shown in the following lemma, which is based on \cite{lami2019extendibility} and proved in the Supplementary Material.

\begin{restatable}[Emergent Gaussian Antidegradability]{lemma}{gaussianAD}
    The emergent Gaussian channel $\G$ is antidegradable if and only if
    \begin{equation}
        \abs{\nu}^2 + \abs{\mu}^2 \leq \frac{1}{2}
    \end{equation}
\end{restatable}

Define the antidegradable (AD) quantity $S \coloneqq \abs{\nu}^2 + \abs{\mu}^2$, which determines the channel as antidegradable when $S \leq 1/2$. This quantity $S$ can be visualized using the Bloch representation: 
pick a probe $\ket{0_e}$ and consider the equator of the input Bloch sphere being mapped to an ellipse on the output Bloch ellipsoid; rotate the output Bloch ellipsoid so that $\mathcal N(\ketbra{0_e}{0_e})$ lies on the Z-axis; project the equator ellipse onto the XY plane, and draw the \emph{director circle} of this shadow (defined in the Supplmentary Material and visualized in Fig.~\ref{fig:directorCircle}). This director circle determines antidegradability of the emergent Gaussian channel.
That is, the quantity $S$ can be visualized as being proportional to the area of the director circle of the Bloch ellipsoid onto the XY plane. 
The specific visualization method is described in Section~\ref{sec:visualizeAD}.
\begin{figure}[htbp]
    \centering
    
    \includegraphics[width=0.8\linewidth]{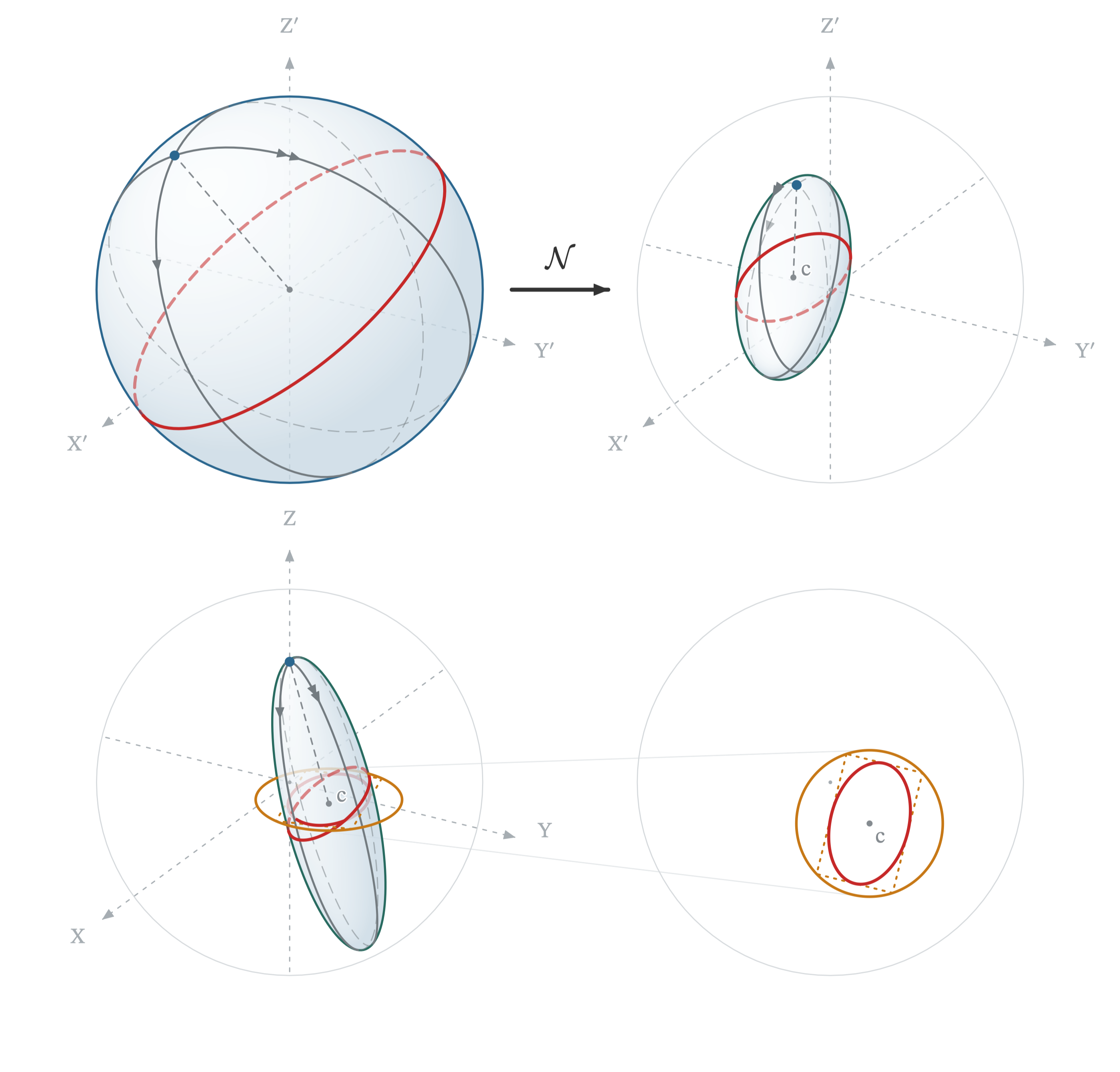}

    \caption{Visualization of the director circle for a random probe choice. First two plots are in input basis; third rotates to fix output point on the $Z$ axis. Director circle of $XY$-projected ellipse shown in orange.}
    \label{}
\end{figure}

Intuitively, the choice of probe that maximizes $S$ is a choice that rotates the ellipsoid to be ``very flat.'' We can gain the following insight guiding the probe choice from this observation: a good figure of merit for a probe and its emergent Gaussian channel is how sensitive the output displacements are to input perturbations. 
Intuitively, a wider director circle separates the perturbations more, so the perturbations can be conveyed and communicated more efficiently. 
Moreover, the maximum attainable $S$ can be calculated by considering $B = AA^T - \vec t \,{\vec t}\,^T$ for the Bloch transformation $(A,\vec t)$ defined as \eqref{eq:channel-lin-rep}.
In the following statement, $\aug{A}{\vec t}$ represents the augmented matrix of $A$ and $\vec t$.
\begin{restatable}[$S_{\max}$ from the eigenvalues of $B$]{theorem}{thmSmax}
    Let $\lambda_1 \geq \lambda_2 \geq \lambda_3$ be the eigenvalues of $B$, and let $k$ be the rank of $\aug{A}{\vec t}$. Then the maximum AD quantity achievable over all valid probes is given by
    \begin{equation}\label{eq:smax}
        S_{\max} = \frac{1}{2}\sum_{i=1}^{k-1} \lambda_i,
    \end{equation}
    where $S_{\max} = 0$ when $k=0,1$. 
    Moreover, let $\vec v_i$ be the associated orthogonal eigenvectors of $\lambda_i$. Then the maximum value of $S$ is attained by the valid input probe outputting in the direction orthogonal to $\vec v_i$ for $i = 1,\dots k-1$. 
\end{restatable}

In Sec.~\ref{sec:positive-CI-for-non-AD-Gaussian-channels}, we show how antidegradability of the emergent Gaussian channel determines the capacity threshold of the qubit channel. 


\subsection{Composition with erasure channel}  

\label{sec:erasure}



Even though our analysis so far has been restricted to qubit-to-qubit channels, a specific class of qubit-to-qutrit channels is also of considerable interest: an arbitrary qubit channel followed by an erasure channel. We call such a channel a Qurasure channel. It is also known as an erasure pipeline~\cite{Pirandola_2019} or a generalized erasure channel~\cite{Siddhu_2021}.
A well-known example in this class is the dephrasure channel, a dephasing channel followed by an erasure channel, whose coherent information is superadditive~\cite{leditzky2018dephrasure,yu2020experimental}.

Qurasure channels also arise from channels on higher-dimensional systems. If the input of the qudit depolarizing channel is restricted to a two-dimensional subspace, then the channel acts as a qubit depolarizing channel followed by an erasure channel that erases the input into the part of the output outside this subspace. Lower bounds on the quantum capacity of this Qurasure channel are therefore lower bounds on the quantum capacity of the qudit depolarizing channel. More generally, orthogonally covariant channels~\cite{mendl2009unital,Nechita_2025,bhalerao2026capacities} restricted to a suitable two-dimensional subspace act as a Pauli channel followed by an erasure channel.

We show that these channels also lead to an emergent Gaussian channel in the asymptotic limit. Specifically, we have the following result.
\begin{theorem}
    For any qubit channel, $\mathcal{A}$, and an erasure channel, $\mathcal{J}_q$ with erasure probability $0<q<1$, define $\mathcal{N}_{\mathcal{A},q}= \mathcal{J}_q\circ \mathcal{A}$. For the encoder, $\mathcal{E}_n$, in Theorem~\ref{thm:convergence-main}, there exists a decoder $\mathcal{T}_n$ such that for every $E\geq 0$
    \begin{align}
        \lim_{n\to \infty}\norm{\mathcal{T}_n\circ \mathcal{N}^{\otimes n}_{\mathcal{A},q}\circ\mathcal{E}_n - \mathcal{G}\circ \mathcal{L}_{1-q}}_{\diamond,E} =0. 
    \end{align}
\end{theorem}
\begin{proof}[Proof sketch]
    As shown in Lemma~\ref{lem:qurasure-commute} of the Supplemental Material, for every qubit channel $\mathcal{A}$ it is straightforward to construct a qutrit channel $\tilde{\mathcal{A}}$ such that $\mathcal{N}_{\mathcal{A},q}= \mathcal{J}_q\circ \mathcal{A} = \tilde{\mathcal{A}}\circ \mathcal{J}_q$. In this construction, $\tilde{\mathcal{A}}$ acts as $\mathcal{A}$ on the non-erased subspace and trivially on an erasure flag.

    To see the emergence of the Gaussian channel, we note that the i.i.d.~erasure channel maps the symmetric subspace of $n$ qubits to the symmetric subspace of $n-j$ qubits where $j$ is distributed according to a binomial distribution with mean $nq$. As $n$ approaches infinity, due to concentration of $j/n$, we roughly lose a $q$-fraction of the input excitation. As proven in Theorem IV.2 of~\cite{choir2026}, this leads to the emergence of the pure-loss attenuation channel, $\mathcal{L}_{1-q}$.

    Furthermore, the non-erased output is fully supported on the symmetric subspace of roughly $n(1-q)$ qubits. It is now input to $n$ copies of $\tilde{\mathcal{A}}$, which by construction acts as $n(1-q)$ copies of $\mathcal{A}$ on the non-erased qubits. Then, using the decoder $\mathcal{T}'_n$ from Theorem~\ref{thm:convergence-main}, we can construct a slightly modified decoder $\mathcal{T}_n$ such that we obtain $\mathcal{G}$ as the emergent channel in the limit $n\to \infty$.

    Finally, combining these two convergence results and noting that neither erasure nor pure-loss attenuation can increase the excitation, we can conclude the claimed emergence of a Gaussian channel $\mathcal{G}\circ \mathcal{L}_{1-q}$.
\end{proof}



\section{Result 2: Positive coherent information coding for non-antidegradable Gaussian channels.}
\label{sec:positive-CI-for-non-AD-Gaussian-channels}


So far we have established that restricting asymptotically many uses of a qubit channel to the symmetric subspace with bounded mean excitation leads to the emergence of a single-mode Gaussian channel. Furthermore, we have seen that even for a fixed qubit channel, different choices of encoding basis for the Dicke states converge to different emergent Gaussian channels. We now show that a single-mode Gaussian channel, $\mathcal{G}$, has positive quantum capacity whenever it is not antidegradable. In contrast to the recently found proofs of this statement~\cite{yu_2026_25136214,Goel-2026,mele2026bosonicthermal}, we construct a family of input states that achieve positive coherent information for all such channels.
\begin{theorem}\label{thm:positive-cap-gaussian}
    The quantum capacity of a single-mode Gaussian channel vanishes if and only if it is antidegradable.
\end{theorem}
\begin{proof}[Proof sketch]
    All single-mode Gaussian channel can be reduced to their canonical forms~\cite{Caruso_2006}. Both non-antidegradability and complete positivity require $\abs{\det K - 1}\leq \sqrt{\det M} < \det K$. The only non-trivial channels we need to analyze are the ones in class $B_2$ and $C$, having the canonical form $M=y\;\mathbb{I}_2$ and $K = \sqrt{\tau}\;\mathbb{I}_2$. 

    We take the pure state ensemble $\rho_{LA} = \frac{1}{2}\ketbra{+}{+}_L\otimes \ketbra{\psi_+}{\psi_+}_A + \frac{1}{2}\ketbra{-}{-}_L\otimes \ketbra{\psi_-}{\psi_-}_A$ with the input to the channel being $\rho_A$. Considering the isometric extension of the channel, $\mathcal{U}_{\mathcal{G}}:A\to BE$, we can express the coherent information of the channel as
    \begin{align}
        I_c(\rho_{A},\mathcal{G}) = S(L|E)_{\rho} - S(L|B)_{\rho}.
    \end{align}

    We choose $\ket{\psi_{+}}$ and $\ket{\psi_{-}}$ as mirror reflections of each other in their position space wavefunction representation, having support only on the positive $X$-axis and the negative $X$-axis, respectively. For the wavefunction we choose the specific form $f(x)=e^{x^2/4}R(b^2x)$, up to a normalization factor, $Z$, with $R(s)=e^{-s^2\ln s}\sin((s\ln s)^2)$ and $b=(\tau-y)/(8\tau)>0$. 

    The core idea of the proof is to show that for this input state, Bob (the receiver) has less uncertainty about the label $L$ than Eve (the environment), i.e., $S(L|B)_{\rho}<S(L|E)_{\rho}$. We show this by establishing that $S(L|B)_{\rho}<\frac{1}{32Z}$, while $S(L|E)_{\rho}>\frac{1}{25Z}$.

    For the upper bound on $S(L|B)$, consider performing an $x$-homodyne measurement on $B$, which can only increase the conditional entropy due to data processing. The output joint distribution with $L$ can be easily calculated in terms of $f(x)$. We can further use non-negativity of the relative entropy to give a simpler upper bound estimate as presented in the paper.

    To show the lower bound on $S(L|E)$, assume that Bob performs a binary measurement with a squeezed vacuum state ($K_0$) and its complement ($K_1$), with $E$ having access to one copy of the measurement outcome, $F$. On either of the outcomes, $LE$ is a separable state. By data processing, $S(L|E)\geq S(L|EF)\geq p_0 [1-h_2((1+r)/2)]$. Here, $p_0$ is the probability of the outcome $K_0$.
    Conditioned on this outcome, $r$ is the overlap between the pure states on $E$ corresponding to $L=\pm$. Then, both $p_0$ and $r$ can be expressed in terms of $f(x)$ using standard techniques from Gaussian quantum information~\cite{Genoni_2016}. A further simplification leads to the stated lower bound. Intuitively, this lower bound on Eve's uncertainty tells us that even with some side-information from Bob, the distinguishability for $L=\pm$ on Eve's side cannot be sufficiently reduced.  

    Finally, these two bounds together imply $I_c(\rho_A,\mathcal{G})>0$, proving the claim.
\end{proof}

Consider a qubit channel, $\mathcal{N}$ such that it asymptotically converges to a non-antidegradable Gaussian channel, $\mathcal{G}$, in the sense of Theorem~\ref{thm:convergence-main}. From Theorem~\ref{thm:positive-cap-gaussian}, an input state $\rho$ exists with bounded energy, such that $I_c(\rho,\mathcal{G})>0$. Then the energy-constrained
Alicki--Fannes--Winter inequality~\cite[Lemma~18]{Winter_2016} and Theorem~\ref{thm:convergence-main}
imply that $I_c(\rho, T_n\circ\mathcal{N}^{\otimes n}\circ \mathcal{E}_n)>0$ for sufficiently large $n$. Therefore, data processing implies that $\mathcal{Q}(\mathcal{N})>0$. 

\section{Improvement in the positive capacity threshold of several qubit channel families.}
\label{sec:channel-results}

Combining all these results we therefore get a new sufficient single-letter characterization for the positive quantum capacity of qubit channels. In particular, given a qubit channel, $\mathcal{N}$, one can compute $S_{\mathrm{max}}(\mathcal{N})$ from its Bloch transformation as prescribed in Eq.~\eqref{eq:smax}. 

Our method characterizes the positivity of the quantum capacity of $\mathcal{N}$ as follows:
\begin{enumerate}
    \item If $\mathcal{N}$ is not antidegradable and $S_{\mathrm{max}}(\mathcal{N})>\frac{1}{2}$, then $\mathcal{Q}(\mathcal{N})>0$.
    \item  If $\mathcal{N}$ is not antidegradable and $S_{\mathrm{max}}(\mathcal{N})\leq\frac{1}{2}$, the positivity of $\mathcal{Q}(\mathcal{N})$ is inconclusive. In Fig.~\ref{fig:PauliGap1} and~\ref{fig:PauliGap2}, we call these regions ``Gap".
    \item If $\mathcal{N}$ is antidegradable, then $\mathcal{Q}(\mathcal{N})=0$.
\end{enumerate}
\vspace{0.3mm}

We use these observations to improve the threshold for depolarizing, two-Pauli, independent-XZ, and generalized amplitude-damping (GAD) channels, and close the antidegradability gap for the latter two.
This is summarized in Table~\ref{tab:pauli-gad-dd-thresholds}. 

\begin{table}[b]
  \centering  
  \caption{Noise thresholds for qubit channels.}
  \label{tab:pauli-gad-dd-thresholds}
  \smallskip
  \footnotesize
  \setlength{\tabcolsep}{2.8pt}
  \renewcommand{\arraystretch}{1.13}
  \newcommand{\approxval}[1]{{\scriptsize$\approx\!#1$}}
  \newcommand{\dittoMark}{\raisebox{-0.45ex}{\normalsize\textquotedblright}}
  \newcommand{\lightrow}{%
    \noalign{\vskip .55ex
      {\color[gray]{0.78}\hrule height .3pt}%
      \vskip .55ex}}
  \resizebox{\linewidth}{!}{%
    \begin{tabular}{@{}l@{\enspace}lllll@{}}
      \toprule
      \multicolumn{2}{@{}l}{\textbf{Channel}} & \textbf{Prev.~best}
        & \textbf{AD point} & $S_{\max}>1/2$ & \textbf{AD gap} \\
      \midrule
      \multicolumn{2}{@{}l}{Depolarizing}
        & 0.2029161\textsuperscript{$\dagger$}
        & $\frac{1}{4}$ & $\frac{3(2-\sqrt{2})}{8}$ & $\frac{3\sqrt{2}-4}{8}$ \\
      & & & & \approxval{0.2196699} & \approxval{0.0303301} \\
      \lightrow
      \multicolumn{2}{@{}l}{Independent XZ}
        & 0.1183711\textsuperscript{$\ddagger$}
        & $\frac{2-\sqrt{2}}{4}$ & $\frac{2-\sqrt{2}}{4}$ & $0$ \\
      & & & \approxval{0.1464466} & \approxval{0.1464466} & \\
      \lightrow
      \multicolumn{2}{@{}l}{Two-Pauli}
        & 0.1180673\textsuperscript{$\ddagger$}
        & $\frac{1}{6}$ & $\frac{2-\sqrt{2}}{4}$ & $\frac{3\sqrt{2}-4}{12}$ \\
      & & & & \approxval{0.1464466} & \approxval{0.0202201} \\
      \midrule
      GAD & $N=0.1$ & $\approx 0.4534$\textsuperscript{$\S$}
        & $\frac{1}{2}$ & $\frac{1}{2}$ & $0$ \\
      \lightrow
        & $N=0.2$ & $\approx 0.4299$\textsuperscript{$\S$} & \dittoMark & \dittoMark & \dittoMark \\
      \lightrow
        & $N=0.3$ & $\approx 0.4155$\textsuperscript{$\S$} & \dittoMark & \dittoMark & \dittoMark \\
      \lightrow
        & $N=0.4$ & $\approx 0.4073$\textsuperscript{$\S$} & \dittoMark & \dittoMark & \dittoMark \\
      \lightrow
        & $N=0.5$ & $\approx 0.4040$\textsuperscript{$\S$} & \dittoMark & \dittoMark & \dittoMark \\
      \bottomrule
    \end{tabular}%
  }
  \par\smallskip
  \raggedright
  
  \textit{Prev.~best} refers to the cited coding studies.\\
  \textsuperscript{$\dagger$}\,Ahmed et al.~(2026)~\cite{choir2026}.\\
  \textsuperscript{$\ddagger$}\,Agarwal et al.~(2026)~\cite{agarwal2026enhanced}.\\
  \textsuperscript{$\S$}\,Bhalerao \& Leditzky~(2025)~\cite{bhalerao2025improvingquantumcommunicationrates}.
\end{table}

For a mixed Pauli channel 
\begin{align} 
    {\cal N}(\rho) =  p_I \rho + p_x X \rho X + p_y Y \rho Y + p_z Z \rho Z,
\end{align}
with probability distribution $(p_I,p_x,p_y,p_z)$, our findings are summarized in Figures~\ref{fig:PauliGap1} and \ref{fig:PauliGap2}.  
We use the following naming conventions for Pauli channels: the depolarizing channel is given by $(1-p, p/3, p/3, p/3)$ for $p \in [0, 3/4]$; the independent-XZ channel by $((1-p)^2, p(1-p), p^2, p(1-p))$ for $p\in[0,1]$; and the two-Pauli channel by $(1-2p, p, 0, p)$ for $p \in[0, 1/2]$.

\begin{figure}[h]
    \centering
    
    \includegraphics[width=0.8\linewidth]{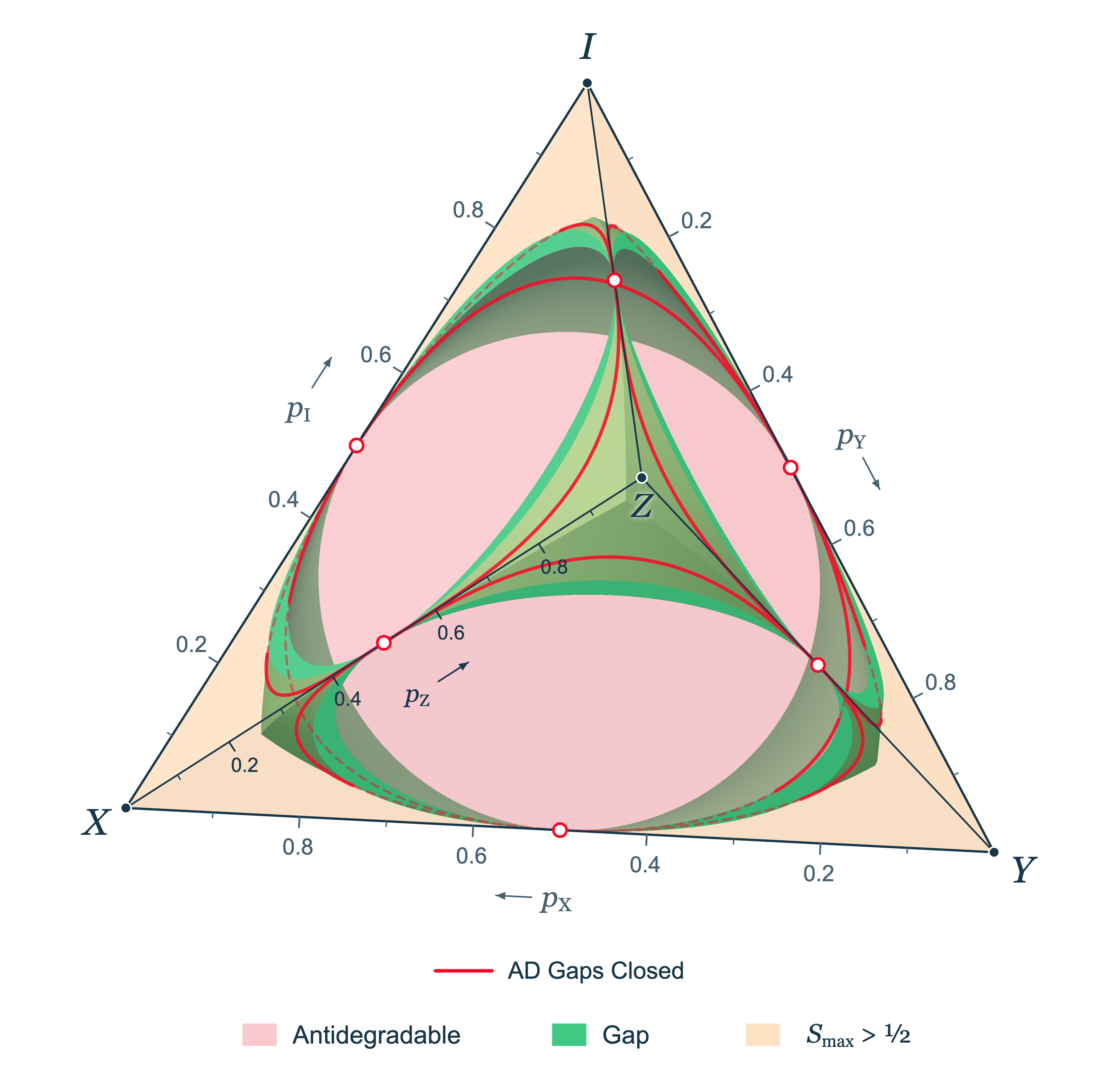}
    \caption{
    We map each mixed Pauli channel to a point in the tetrahedron, with the component along each corner representing the probability of applying the corresponding Pauli error. 
    The transparent regions in red and orange respectively represent the AD region of the qubit Pauli channels and where the emergent Gaussian channels are non-AD.  The gap remaining is given by the green region. 
    Red lines mark the boundary where the AD and non-AD regions touch.
    White dots represent discontinuity in the emergent Gaussian; these are AD.}
    \label{fig:PauliGap1}
\end{figure}

\begin{figure}[h]
    \centering
    
    \includegraphics[width=0.8\linewidth]{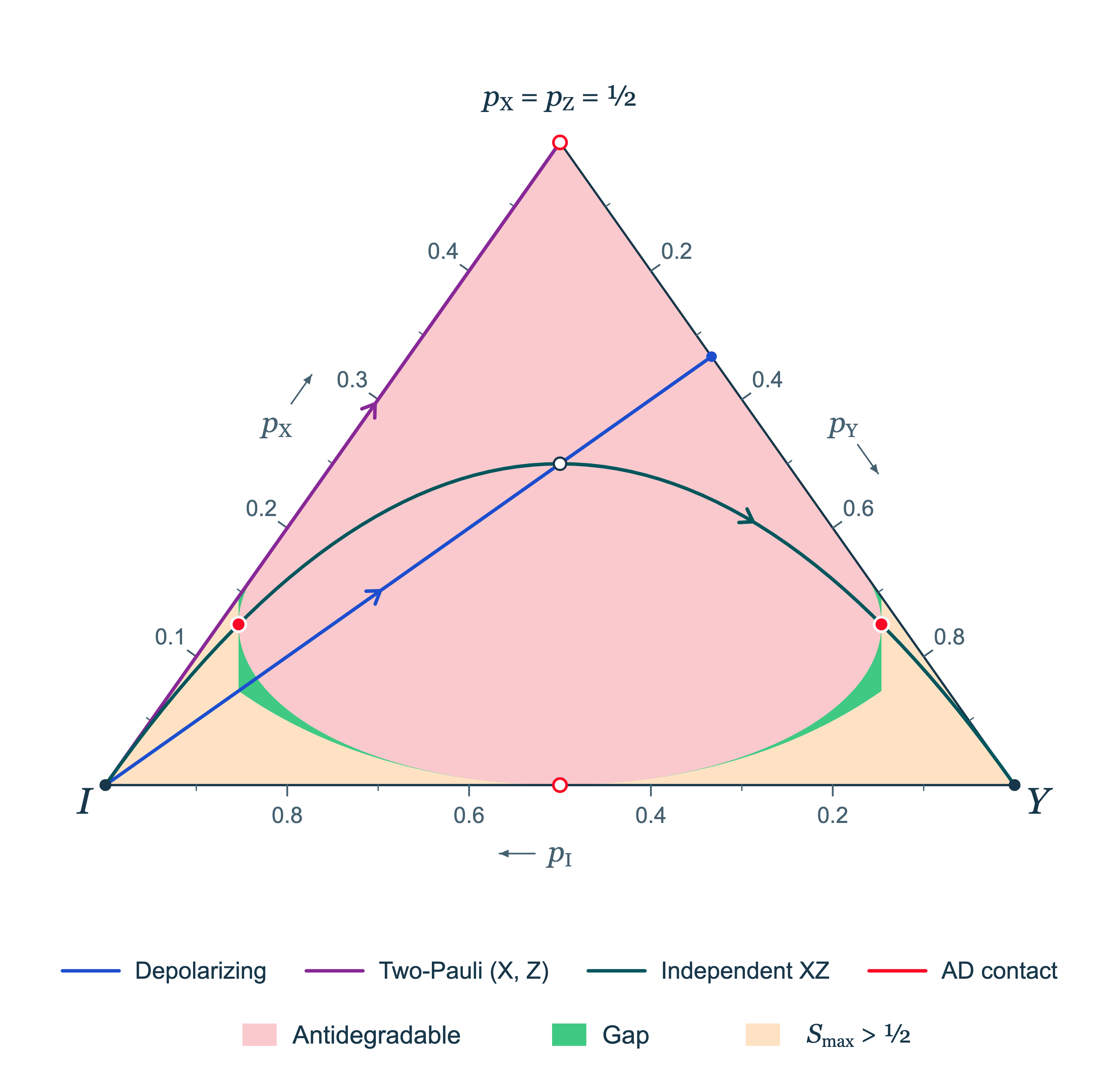}
    \caption{Slice of the tetrahedron showing the locations of the depolarizing, two-Pauli, and independent-XZ channels. Note that the antidegradability gap is only closed for the independent-XZ channel.}
    \label{fig:PauliGap2}
\end{figure}

\clearpage 

\paragraph*{AI Statement.} 
The emergence results for mixed Pauli channels were first hinted at by LLMs in late August of 2026. %
A more concrete emergence mechanism of a Gaussian channel for every mixed Pauli channel was known to the authors on October 16, 2026, partially assisted by AI, along with some numerical improvements of lower bounds for the thresholds.  
The convergence result for the most general qubit channel in its Bloch representation was obtained using AI on December 7, 2026.  
Identifying the director circle of the Bloch ellipsoid to AD condition via $S$ was majorly assisted by AI. 
Furthermore, AI was used in finding explicit states achieving positive coherent information for non-antidegradable Gaussian channels after the authors became aware of~\cite{Goel-2026,yu_2026_25136214} on December 14, 2026. 
In all of the above, ideas from AI were carefully scrutinized, re-established, and written-up by the authors.  
Several LLMs were used to assist in checking correctness and producing the figures. 
The Qurasure results were conceived and proven completely independently by the authors without any AI assistance.

\vspace*{2ex}

\paragraph*{Acknowledgments.} SB and FL are supported by National Science Foundation Grant No.~2442410. 
GS, RGA, and SL are supported under NSERC-NSF alliance grant ALLRP-586858-2023 and NSERC Discovery grant RGPIN-2025-02094.
DL is supported under NSERC RGPIN-2024-03823, and DL and SL are supported by an NSERC Alliance Consortia Quantum grants (ALLRP 578455-22). 
LS is supported under NSERC RGPIN-2025-04875.  
RGA acknowledges the support of the Institute for Quantum Computing and the Mike and Ophelia Lazaridis Graduate Fellowship.

} 

\bibliography{prl}

@misc{shor1996quantumerrorcorrectingcodesneed,
      title={Quantum Error-Correcting Codes Need Not Completely Reveal the Error Syndrome}, 
      author={Peter W. Shor and John A. Smolin},
      year={1996},
      eprint={quant-ph/9604006},
      archivePrefix={arXiv},
      primaryClass={quant-ph},
      url={https://arxiv.org/abs/quant-ph/9604006}, 
}

@misc{bhalerao2025improvingquantumcommunicationrates,
      title={Improving quantum communication rates with permutation-invariant codes}, 
      author={Sujeet Bhalerao and Felix Leditzky},
      year={2025},
      eprint={2508.09978},
      archivePrefix={arXiv},
      primaryClass={quant-ph},
      url={https://arxiv.org/abs/2508.09978}, 
}

@article{devetak2005private,
  title={The private classical capacity and quantum capacity of a quantum channel},
  author={Devetak, Igor},
  journal={IEEE Transactions on Information Theory},
  volume={51},
  number={1},
  pages={44--55},
  year={2005},
  publisher={IEEE}
}

@article{lloyd1997capacity,
  title={Capacity of the noisy quantum channel},
  author={Lloyd, Seth},
  journal={Physical Review A},
  volume={55},
  number={3},
  pages={1613},
  year={1997},
  publisher={APS}
}

@inproceedings{shor2002quantum,
  title={The quantum channel capacity and coherent information},
  author={Shor, Peter W},
  booktitle={lecture notes, MSRI Workshop on Quantum Computation},
  volume={5},
  year={2002}
}

@article{cubitt2015unbounded,
  title={Unbounded number of channel uses may be required to detect quantum capacity},
  author={Cubitt, Toby and Elkouss, David and Matthews, William and Ozols, Maris and P{\'e}rez-Garc{\'\i}a, David and Strelchuk, Sergii},
  journal={Nature communications},
  volume={6},
  number={1},
  pages={6739},
  year={2015},
  publisher={Nature Publishing Group UK London}
}

@article{leditzky2018dephrasure,
  title={Dephrasure channel and superadditivity of coherent information},
  author={Leditzky, Felix and Leung, Debbie and Smith, Graeme},
  journal={Physical review letters},
  volume={121},
  number={16},
  pages={160501},
  year={2018},
  publisher={APS}
}

@misc{choir2026,
      title={A depolarizing choir sings in {Gaussian} harmony}, 
      author={Rabsan Galib Ahmed and Sujeet Bhalerao and Sungjai Lee and Felix Leditzky and Debbie Leung and Luke Schaeffer and Graeme Smith},
      year={2026},
      eprint={2609.39747},
      archivePrefix={arXiv},
      primaryClass={quant-ph},
      url={https://arxiv.org/abs/2609.39747}, 
}

@Article{bhalerao2026singleletter,
  author        = {Bhalerao, Sujeet and Lami, Ludovico and Leditzky, Felix and Leung, Debbie and Mele, Francesco Anna and Smith, Graeme and Tomamichel, Marco},
  title         = {Single-letter quantum capacity of low-noise channels},
  journal       = {arXiv preprint},
  year          = {2026},
  month         = {12},
  eprint        = {2612.22841},
  archiveprefix = {arXiv},
  primaryclass  = {quant-ph},
}

@article{KingRuskai2001,
  author  = {King, Christopher and Ruskai, Mary Beth},
  title   = {Minimal Entropy of States Emerging from Noisy Quantum Channels},
  journal = {IEEE Transactions on Information Theory},
  volume  = {47},
  number  = {1},
  pages   = {192--209},
  year    = {2001},
  doi     = {10.1109/18.904522},
  eprint  = {quant-ph/9911079},
  archivePrefix = {arXiv}
}

@article{RuskaiSzarekWerner2002,
  author  = {Ruskai, Mary Beth and Szarek, Stanislaw and Werner, Elisabeth},
  title   = {An Analysis of Completely-Positive Trace-Preserving
             Maps on {$M_2$}},
  journal = {Linear Algebra and its Applications},
  volume  = {347},
  number  = {1--3},
  pages   = {159--187},
  year    = {2002},
  doi     = {10.1016/S0024-3795(01)00547-X},
  eprint  = {quant-ph/0101003},
  archivePrefix = {arXiv}
}

@article{lami2019extendibility,
  title={Extendibility of Bosonic {Gaussian} States},
  author={Lami, Ludovico and Khatri, Sumeet and
          Adesso, Gerardo and Wilde, Mark M.},
  journal={Physical Review Letters},
  volume={123},
  number={5},
  pages={050501},
  year={2019},
  doi={10.1103/PhysRevLett.123.050501},
  eprint={1904.02692},
  archivePrefix={arXiv},
  primaryClass={quant-ph}
}

@misc{mele2026bosonicthermal,
      title={Bosonic quantum communication beyond the thermal threshold}, 
      author={Francesco Anna Mele and Giuseppe Catalano and Marco Fanizza and Vittorio Giovannetti and Ludovico Lami},
      year={2026},
      eprint={2607.27449},
      archivePrefix={arXiv},
      primaryClass={quant-ph},
      url={https://arxiv.org/abs/2607.27449}, 
}

@article{Winter_2016,
  author        = {Andreas Winter},
  title         = {Tight uniform continuity bounds for quantum entropies: conditional entropy, relative entropy distance and energy constraints},
  journal       = {Communications in Mathematical Physics},
  year          = {2016},
  volume        = {347},
  number        = {1},
  pages         = {291--313},
  eprint        = {1507.07775},
  primaryclass  = {quant-ph},
  archiveprefix = {arXiv},
  doi           = {10.1007/s00220-016-2609-8},
}

@article{agarwal2026enhanced,
  title   = {Enhanced quantum capacity thresholds from symmetry},
  author  = {Avantika Agarwal and Amolak Ratan Kalra and Sungjai Lee and Debbie Leung and Luke Schaeffer and Pulkit Sinha and Graeme Smith},
  year    = {2026},
  journal = {arXiv preprint},
  eprint = {2605.09138},
  archiveprefix = {arXiv},
  primaryclass = {quant-ph}
}

@article{Nechita_2025,
   title={Random Covariant Quantum Channels},
   ISSN={1424-0661},
   url={http://dx.doi.org/10.1007/s00023-025-01558-y},
   DOI={10.1007/s00023-025-01558-y},
   journal={Annales Henri Poincaré},
   publisher={Springer Science and Business Media LLC},
   author={Nechita, Ion and Park, Sang-Jun},
   year={2025},
   month=mar }

@Article{barnum2000capacities,
  author        = {Barnum, Howard and Knill, Emanuel and Nielsen, Michael A.},
  title         = {On quantum fidelities and channel capacities},
  journal       = {IEEE Transactions on Information Theory},
  year          = {2000},
  volume        = {46},
  number        = {4},
  pages         = {1317--1329},
  archiveprefix = {arXiv},
  doi           = {10.1109/18.850671},
  eprint        = {quant-ph/9809010},
  publisher     = {IEEE},
}

@Article{leditzky2018low,
  author        = {Leditzky, Felix and Leung, Debbie and Smith, Graeme},
  title         = {Quantum and Private Capacities of Low-Noise Channels},
  journal       = {Physical Review Letters},
  year          = {2018},
  volume        = {120},
  pages         = {160503},
  month         = {4},
  archiveprefix = {arXiv},
  author+an     = {1=highlight},
  doi           = {10.1103/PhysRevLett.120.160503},
  eprint        = {1705.04335},
  issue         = {16},
  numpages      = {5},
  primaryclass  = {quant-ph},
  publisher     = {American Physical Society},
}

@Article{schumacher1996entanglement,
  author        = {Schumacher, Benjamin},
  title         = {Sending entanglement through noisy quantum channels},
  journal       = {Phys. Rev. A},
  year          = {1996},
  volume        = {54},
  number        = {4},
  pages         = {2614},
  archiveprefix = {arXiv},
  doi           = {10.1103/PhysRevA.54.2614},
  eprint        = {quant-ph/9604023},
  publisher     = {APS},
}

@Article{schumacher1996quantum,
  author        = {Schumacher, Benjamin and Nielsen, Michael A.},
  title         = {Quantum data processing and error correction},
  journal       = {Phys. Rev. A},
  year          = {1996},
  volume        = {54},
  number        = {4},
  pages         = {2629},
  archiveprefix = {arXiv},
  doi           = {10.1103/PhysRevA.54.2629},
  eprint        = {quant-ph/9604022},
  publisher     = {APS},
}

@Article{horodecki2000binding,
  author        = {Horodecki, Pawe\l{} and Horodecki, Micha\l{} and Horodecki, Ryszard},
  title         = {Binding entanglement channels},
  journal       = {Journal of Modern Optics},
  year          = {2000},
  volume        = {47},
  number        = {2-3},
  pages         = {347--354},
  archiveprefix = {arXiv},
  doi           = {10.1080/09500340008244047},
  eprint        = {quant-ph/9904092},
}

@Article{barnum1998information,
  author        = {Barnum, Howard and Nielsen, Michael A. and Schumacher, Benjamin},
  title         = {Information transmission through a noisy quantum channel},
  journal       = {Phys. Rev. A},
  year          = {1998},
  volume        = {57},
  number        = {6},
  pages         = {4153--4175},
  month         = {6},
  archiveprefix = {arXiv},
  doi           = {10.1103/PhysRevA.57.4153},
  eprint        = {quant-ph/9702049},
  numpages      = {0},
  publisher     = {American Physical Society},
}

@Article{bausch2020neural,
  author        = {Johannes Bausch and Felix Leditzky},
  title         = {Quantum codes from neural networks},
  journal       = {New Journal of Physics},
  year          = {2020},
  volume        = {22},
  number        = {2},
  month         = {2},
  archiveprefix = {arXiv},
  doi           = {10.1088/1367-2630/ab6cdd},
  eid           = {023005},
  eprint        = {1806.08781},
  primaryclass  = {quant-ph},
  publisher     = {{IOP} Publishing},
}

@Article{bausch2021errorthresholds,
  author        = {Johannes Bausch and Felix Leditzky},
  title         = {Error Thresholds for Arbitrary {Pauli} Noise},
  journal       = {SIAM Journal on Computing},
  year          = {2021},
  volume        = {50},
  number        = {4},
  pages         = {1410-1460},
  archiveprefix = {arXiv},
  author+an     = {2=highlight},
  doi           = {10.1137/20M1337375},
  eprint        = {1910.00471},
  primaryclass  = {quant-ph},
}

@Article{fern2008lower,
  author        = {Fern, Jesse and Whaley, K Birgitta},
  title         = {Lower bounds on the nonzero capacity of {Pauli} channels},
  journal       = {Phys. Rev. A},
  year          = {2008},
  volume        = {78},
  pages         = {062335},
  archiveprefix = {arXiv},
  doi           = {10.1103/PhysRevA.78.062335},
  eprint        = {0708.1597},
  issue         = {6},
  primaryclass  = {quant-ph},
  publisher     = {APS},
}

@article{mao2026quantumcapacitylownoisechannels,
      title={Quantum capacity of all low-noise channels: exact solution and high orders}, 
      author={Hongyu Mao and Kun Fang},
      year={2026},
      eprint={2612.20522},
      archivePrefix={arXiv},
      primaryClass={quant-ph},
      journal = {arXiv preprint},
      url={https://arxiv.org/abs/2612.20522}, 
}

@Article{smith2006degenerate,
  author        = {Smith, Graeme and Smolin, John A},
  title         = {Degenerate quantum codes for {Pauli} channels},
  journal       = {Phys. Rev. Lett.},
  year          = {2007},
  volume        = {98},
  pages         = {030501},
  archiveprefix = {arXiv},
  doi           = {10.1103/PhysRevLett.98.030501},
  eprint        = {quant-ph/0604107},
  issue         = {3},
  publisher     = {APS},
}

@article{mendl2009unital,
  title={Unital quantum channels--convex structure and revivals of {Birkhoff}’s theorem},
  author={Mendl, Christian B and Wolf, Michael M},
  journal={Communications in Mathematical Physics},
  volume={289},
  number={3},
  pages={1057--1086},
  year={2009},
  publisher={Springer}
}

@Article{divincenzo1998capacity,
  author        = {DiVincenzo, David P. and Shor, Peter W. and Smolin, John A.},
  title         = {Quantum-channel capacity of very noisy channels},
  journal       = {Phys. Rev. A},
  year          = {1998},
  volume        = {57},
  pages         = {830},
  archiveprefix = {arXiv},
  doi           = {10.1103/PhysRevA.57.830},
  eprint        = {quant-ph/9706061},
  issue         = {2},
  publisher     = {APS},
}

@Article{yu2020experimental,
  author        = {Yu, Shang and Meng, Yu and Patel, Raj B. and Wang, Yi-Tao and Ke, Zhi-Jin and Liu, Wei and Li, Zhi-Peng and Yang, Yuan-Ze and Zhang, Wen-Hao and Tang, Jian-Shun and Li, Chuan-Feng and Guo, Guang-Can},
  title         = {Experimental Observation of Coherent-Information Superadditivity in a Dephrasure Channel},
  journal       = {Phys. Rev. Lett.},
  year          = {2020},
  volume        = {125},
  pages         = {060502},
  month         = {8},
  archiveprefix = {arXiv},
  doi           = {10.1103/PhysRevLett.125.060502},
  eprint        = {2003.13000},
  issue         = {6},
  numpages      = {7},
  primaryclass  = {quant-ph},
  publisher     = {American Physical Society},
  url           = {https://link.aps.org/doi/10.1103/PhysRevLett.125.060502},
}

@Article{paddock2017characterization,
  author        = {Paddock, Connor and Chen, Jianxin},
  title         = {A characterization of antidegradable qubit channels},
  journal       = {arXiv preprint},
  year          = {2017},
  archiveprefix = {arXiv},
  eprint        = {1712.03399},
  primaryclass  = {quant-ph},
}

@Article{devetak2005simultaneous,
  author        = {Devetak, Igor and Shor, Peter W.},
  title         = {The capacity of a quantum channel for simultaneous transmission of classical and quantum information},
  journal       = {Communications in Mathematical Physics},
  year          = {2005},
  volume        = {256},
  number        = {2},
  pages         = {287--303},
  eprint        = {quant-ph/0311131},
  primaryclass  = {quant-ph},
  archiveprefix = {arXiv},
  doi           = {10.1007/s00220-005-1317-6},
  publisher     = {Springer},
}

@INPROCEEDINGS{smith2008additive,
  author={Smith, Graeme and Smolin, John A.},
  booktitle={2008 IEEE Information Theory Workshop}, 
  title={Additive extensions of a quantum channel}, 
  year={2008},
  volume={},
  number={},
  pages={368-372},
  doi={10.1109/ITW.2008.4578688},
  eprint = {0712.2471},
  archiveprefix = {arXiv},
  primaryclass = {quant-ph}}

@Article{leung2009continuity,
  author        = {Leung, Debbie and Smith, Graeme},
  title         = {Continuity of Quantum Channel Capacities},
  journal       = {Communications in Mathematical Physics},
  year          = {2009},
  volume        = {292},
  number        = {1},
  pages         = {201--215},
  archiveprefix = {arXiv},
  doi           = {10.1007/s00220-009-0833-1},
  eprint        = {0810.4931},
  primaryclass  = {quant-ph},
}

@Article{ouyang2014bounds,
  author        = {Yingkai Ouyang},
  title         = {Channel covariance, twirling, contraction, and some upper bounds on the quantum capacity},
  journal       = {Quantum Information and Computation},
  year          = {2014},
  volume        = {14},
  number        = {11\&12},
  pages         = {0917--0936},
  month         = {9},
  archiveprefix = {arXiv},
  eprint        = {1106.2337},
  primaryclass  = {quant-ph},
}

@Article{smith2008symmetric,
  author        = {Smith, Graeme and Smolin, John and Winter, Andreas},
  title         = {The quantum capacity with symmetric side channels},
  journal       = {IEEE Transactions on Information Theory},
  year          = {2008},
  volume        = {54},
  number        = {9},
  pages         = {4208--4217},
  archiveprefix = {arXiv},
  eprint        = {quant-ph/0607039},
  publisher     = {IEEE},
}

@Article{sutter2017approximate,
  author        = {Sutter, David and Scholz, Volkher B. and Winter, Andreas and Renner, Renato},
  title         = {Approximate degradable quantum channels},
  journal       = {IEEE Transactions on Information Theory},
  year          = {2017},
  volume        = {63},
  number        = {12},
  pages         = {7832-7844},
  archiveprefix = {arXiv},
  doi           = {10.1109/TIT.2017.2754268},
  eprint        = {1412.0980},
  primaryclass  = {quant-ph},
}

@Article{tomamichel2017strong,
  author        = {Tomamichel, Marco and Wilde, Mark M. and Winter, Andreas},
  title         = {Strong converse rates for quantum communication},
  journal       = {IEEE Transactions on Information Theory},
  year          = {2017},
  volume        = {63},
  number        = {1},
  pages         = {715--727},
  archiveprefix = {arXiv},
  doi           = {10.1109/TIT.2016.2615847},
  eprint        = {1406.2946},
  primaryclass  = {quant-ph},
}

@Article{wang2018semidefinitequantum,
  author        = {Wang, Xin and Fang, Kun and Duan, Runyao},
  title         = {Semidefinite programming converse bounds for quantum communication},
  journal       = {IEEE Transactions on Information Theory},
  year          = {2018},
  volume        = {65},
  number        = {4},
  pages         = {2583--2592},
  archiveprefix = {arXiv},
  doi           = {10.1109/TIT.2018.2874031},
  eprint        = {1709.00200},
  primaryclass  = {quant-ph},
  publisher     = {IEEE},
}

@Article{wang2021pursuing,
  author        = {Wang, Xin},
  title         = {Pursuing the Fundamental Limits for Quantum Communication},
  journal       = {IEEE Transactions on Information Theory},
  year          = {2021},
  volume        = {67},
  number        = {7},
  pages         = {4524-4532},
  archiveprefix = {arXiv},
  doi           = {10.1109/TIT.2021.3068818},
  eprint        = {1912.00931},
  primaryclass  = {quant-ph},
}

@article{leditzky2017useful,
  title     = {Useful states and entanglement distillation},
  author    = {Leditzky, Felix and Datta, Nilanjana and Smith, Graeme},
  journal   = {IEEE Transactions on Information Theory},
  volume    = {64},
  number    = {7},
  pages     = {4689-4708},
  year      = {2017},
  publisher = {IEEE}
}

@article{kianvash2022bounding,
  title     = {Bounding the quantum capacity with flagged extensions},
  author    = {Kianvash, Farzad and Fanizza, Marco and Giovannetti, Vittorio},
  journal   = {Quantum},
  volume    = {6},
  pages     = {647},
  year      = {2022},
  publisher = {Verein zur F{\"o}rderung des Open Access Publizierens in den Quantenwissenschaften}
}

@Article{bhalerao2026capacities,
  author         = {Bhalerao, Sujeet and Bhatia, Mayank and Leditzky, Felix},
  title          = {On the capacities of orthogonally covariant quantum channels},
  journal        = {arXiv preprint},
  year           = {2026},
  month          = {12},
  eprint         = {2612.25015},
  archiveprefix  = {arXiv},
  primaryclass   = {quant-ph},
}

@article{Gu__2006,
  title = {Local asymptotic normality for qubit states},
  author = {Gu{\ifmmode \mbox{\c{t}}\else \c{t}\fi{}}{\ifmmode \u{a}\else \u{a}\fi{}}, M{\ifmmode \u{a}\else \u{a}\fi{}}d{\ifmmode \u{a}\else \u{a}\fi{}}lin and Kahn, Jonas},
  journal = {Phys. Rev. A},
  volume = {73},
  issue = {5},
  pages = {052108},
  numpages = {15},
  year = {2006},
  month = {May},
  publisher = {American Physical Society},
  doi = {10.1103/PhysRevA.73.052108},
  url = {https://link.aps.org/doi/10.1103/PhysRevA.73.052108},
   eprint = {quant-ph/0512075},
   archiveprefix = {arXiv}
   }

@article{Shirokov_2018,
  title = {On the Energy-Constrained Diamond Norm and Its Application in Quantum Information Theory},
  author = {Shirokov, M. E.},
  journal = {Problems of Information Transmission},
  volume = {54},
  number = {1},
  pages = {20--33},
  year = {2018},
  doi = {10.1134/S0032946018010027},
  eprint = {1706.00361},
  archiveprefix = {arXiv},
  primaryclass = {quant-ph}
}

@misc{winter2017energy,
  title = {Energy-constrained diamond norm with applications to the uniform continuity of continuous variable channel capacities},
  author = {Winter, Andreas},
  year = {2017},
  eprint = {1712.10267},
  archiveprefix = {arXiv},
  primaryclass = {quant-ph}
}

@article{Lami_2025,
   title={A Solution of the Generalized Quantum Stein’s Lemma},
   volume={71},
   ISSN={1557-9654},
   url={http://dx.doi.org/10.1109/TIT.2025.3543610},
   DOI={10.1109/tit.2025.3543610},
   number={6},
   journal={IEEE Transactions on Information Theory},
   publisher={Institute of Electrical and Electronics Engineers (IEEE)},
   author={Lami, Ludovico},
   year={2025},
   month={Jun}, pages={4454–4484} }

@misc{grinko2026samplecomplexityquantumresource,
      title={Sample complexity of quantum resource testing via one-shot quantum blurring}, 
      author={Dmitry Grinko and Ludovico Lami},
      year={2026},
      eprint={2607.24712},
      archivePrefix={arXiv},
      primaryClass={quant-ph},
      url={https://arxiv.org/abs/2607.24712}, 
}

@misc{yu_2026_25136214,
  author       = {Yu, Yi},
  title        = {The qubit depolarizing channel has positive
                   quantum capacity whenever its {Bloch} contraction
                   exceeds 1/sqrt(2)
                  },
  month        = dec,
  year         = 2026,
  publisher    = {Zenodo},
  version      = {1.0},
  doi          = {10.5281/zenodo.25136214},
  url          = {https://doi.org/10.5281/zenodo.25136214},
}

@misc{Goel-2026,
  author       = {Goel, Dave},
  title        = {A Universal Quadratic Criterion and Three-Use
                   Witness Prove Positive Depolarizing Capacity and
                   Dimension-Free Distillation
                  },
  month        = dec,
  year         = 2026,
  publisher    = {Zenodo},
  version      = {1.04},
  doi          = {10.5281/zenodo.25162753},
  url          = {https://doi.org/10.5281/zenodo.25162753},
}

@article{Caruso_2006,
doi = {10.1088/1367-2630/8/12/310},
url = {https://doi.org/10.1088/1367-2630/8/12/310},
year = {2006},
month = {dec},
publisher = {},
volume = {8},
number = {12},
pages = {310},
author = {Caruso, F and Giovannetti, V and Holevo, A S},
title = {One-mode bosonic {Gaussian} channels: a full weak-degradability classification},
journal = {New Journal of Physics}
}

@ARTICLE{Holevo2007-tb,
  title     = "One-mode quantum {Gaussian} channels: Structure and quantum
               capacity",
  author    = "Holevo, A S",
  journal   = "Probl. Inf. Transm.",
  publisher = "Pleiades Publishing Ltd",
  address   = "New York, NY",
  volume    =  43,
  number    =  1,
  pages     = "1--11",
  month     =  mar,
  year      =  2007
}

@article{Dariano01111997,
author = {D'ariano, Giacomo Mauro and Sterpi, Nicoletta},
title = {Robustness of homodyne tomography to phase-insensitive noise},
journal = {Journal of Modern Optics},
volume = {44},
number = {11-12},
pages = {2227--2232},
year = {1997},
publisher = {Taylor \& Francis},
doi = {10.1080/09500349708231880},
URL ={https://www.tandfonline.com/doi/abs/10.1080/09500349708231880}
}

@article{AMOSOV2018165,
title = {Tomographic Portrait of Quantum Channels},
journal = {Reports on Mathematical Physics},
volume = {81},
number = {2},
pages = {165-176},
year = {2018},
issn = {0034-4877},
doi = {https://doi.org/10.1016/S0034-4877(18)30034-X},
url = {https://www.sciencedirect.com/science/article/pii/S003448771830034X},
author = {G.G. Amosov and S. Mancini and V.I. Manko}
}

@article{Genoni_2016,
   title={Conditional and unconditional Gaussian quantum dynamics},
   volume={57},
   ISSN={1366-5812},
   url={http://dx.doi.org/10.1080/00107514.2015.1125624},
   DOI={10.1080/00107514.2015.1125624},
   number={3},
   journal={Contemporary Physics},
   publisher={Informa UK Limited},
   author={Genoni, Marco G. and Lami, Ludovico and Serafini, Alessio},
   year={2016},
   month=Jan, pages={331–349} }

@article{Pirandola_2019,
   title={Conditional channel simulation},
   volume={400},
   ISSN={0003-4916},
   url={http://dx.doi.org/10.1016/j.aop.2018.11.014},
   DOI={10.1016/j.aop.2018.11.014},
   journal={Annals of Physics},
   publisher={Elsevier BV},
   author={Pirandola, Stefano and Laurenza, Riccardo and Banchi, Leonardo},
   year={2019},
   month=Jan, pages={289–302} }

@article{Siddhu_2021,
   title={Positivity and Nonadditivity of Quantum Capacities Using Generalized Erasure Channels},
   volume={67},
   ISSN={1557-9654},
   url={http://dx.doi.org/10.1109/TIT.2021.3080819},
   DOI={10.1109/tit.2021.3080819},
   number={7},
   journal={IEEE Transactions on Information Theory},
   publisher={Institute of Electrical and Electronics Engineers (IEEE)},
   author={Siddhu, Vikesh and Griffiths, Robert B.},
   year={2021},
   month=jul, pages={4533–4545} }

@book{golub1996matrix,
  author    = {Golub, Gene H. and Van Loan, Charles F.},
  title     = {Matrix Computations},
  edition   = {3},
  series    = {Johns Hopkins Studies in the Mathematical Sciences},
  publisher = {Johns Hopkins University Press},
  location  = {Baltimore, MD},
  year      = {1996},
  pagetotal = {694},
  isbn      = {978-0-8018-5414-9},
  langid    = {english}
}

@misc{eppstein2008director,
    author       = {Eppstein, David},
    title        = {{Fermat--Apollonius Circle}},
    year         = {2008},
    howpublished = {Wikimedia Commons},
    url          = {https://commons.wikimedia.org/wiki/File:Fermat-Apollonius_circle.svg},
    note         = {Public domain}
}

\clearpage
\onecolumngrid
\begingroup

\let\theorem\supptheorem
\let\endtheorem\endsupptheorem
\let\lemma\supplemma
\let\endlemma\endsupplemma
\let\prop\suppproposition
\let\endprop\endsuppproposition
\let\corollary\suppcorollary
\let\endcorollary\endsuppcorollary
\let\definition\suppdefinition
\let\enddefinition\endsuppdefinition

\setcounter{secnumdepth}{3}
\renewcommand{\thesection}{\Roman{section}}
\setcounter{section}{0}
\renewcommand{\theHsection}{supp.\arabic{section}}
\numberwithin{equation}{section}
\setcounter{equation}{0}

\begin{center}
    {\large\bfseries Supplemental Material}
\end{center}

\section{Convergence to the Gaussian channel}\label{sec:conv-supp}

In this section we prove Theorem~\ref{thm:convergence-main} from the main text. Let $P_n=\sum_{j=0}^n\ketbra{j}{j}$ be the projection onto the Fock states with at most $n$ excitations, and let $V_n$ be the isometry that maps $\ket{j}$ to $\dicke{n}{j}$ for $j\le n$. The encoder acts on an operator $X$ as
\begin{equation}
\mathcal{E}_n(X)=V_nP_nXP_nV_n^\dagger+\Tr\bigl[(\mathbb{I}-P_n)X\bigr]\,\ketbra{0}{0}^{\otimes n}.
\label{eq:conv-encoder}
\end{equation}

The proof has the following structure. We first reduce the statement to the convergence of the operators $F_n(z,w)$ defined in \eqref{eq:conv-kernels}. We then derive the exact formula \eqref{eq:conv-exact} for $F_n(z,w)$, and bound the weights $\pi_k$ and the operators $G_k$ separately. Finally, we combine these bounds and identify the limit with $F(z,w)$.

\subsection{Reduction to product vectors}

We first determine the coefficients in \eqref{eq:conv-en}. Expanding the tensor product, the $\binom nj$ strings of weight $j$ each come with the factor $(z/\sqrt n)^j$, and hence
\begin{equation}
c_{n,j}=\sqrt{\frac{j!}{n^j}\binom nj}=\prod_{i=0}^{j-1}\sqrt{1-\frac in}.
\label{eq:conv-cnj}
\end{equation}

We set $c_{n,j}=0$ for $j>n$. The next lemma compares the operators $F_n$ and $F$ with the action of the channels on normalized coherent states.

\begin{lemma}\label{lem:conv-dyads}
For all $z,w\in\mathbb{C}$ we have
\begin{equation}
\norm{(\Phi_n-\mathcal{G})(\ketbra{z}{\conj w})}_1\le e^{-(|z|^2+|w|^2)/2}\,\norm{F_n(z,w)-F(z,w)}_1+\frac{|z|^2+|w|^2}{\sqrt{2n}}.
\end{equation}
\end{lemma}
\begin{proof}
Let $D$ be the diagonal operator with $D\ket{j}=c_{n,j}\ket{j}$. By \eqref{eq:conv-en} we have $V_nD\ket{z}=e^{-|z|^2/2}\ket{e_n(z)}$. Since the range of $D$ is contained in the range of $P_n$, the second term in \eqref{eq:conv-encoder} vanishes for $X=D\ketbra{z}{\conj w}D$, and hence
\begin{equation}
\Phi_n(D\ketbra{z}{\conj w}D)=e^{-(|z|^2+|w|^2)/2}F_n(z,w),\qquad\mathcal{G}(\ketbra{z}{\conj w})=e^{-(|z|^2+|w|^2)/2}F(z,w).
\end{equation}
It remains to bound the trace norm of $\Phi_n(\ketbra{z}{\conj w}-D\ketbra{z}{\conj w}D)$. Since $\Phi_n$ is a channel and $\norm{D}\le1$, it is at most $\norm{(\mathbb{I}-D)\ket z}+\norm{(\mathbb{I}-D)\ket{\conj w}}$. For all $j$ we have
\begin{equation}
(1-c_{n,j})^2\le1-c_{n,j}^2\le\frac{j(j-1)}{2n}.
\end{equation}
For $j\le n$ the second inequality follows from \eqref{eq:conv-cnj} and $\prod_i(1-x_i)\ge1-\sum_ix_i$ for $x_i\in[0,1]$, and for $j>n$ the right-hand side is at least $1$. Therefore
\begin{equation}
\norm{(\mathbb{I}-D)\ket z}^2\le\frac{1}{2n}\,e^{-|z|^2}\sum_{j=0}^\infty\frac{|z|^{2j}}{j!}\,j(j-1)=\frac{|z|^4}{2n},
\end{equation}
and the same bound holds for $\bar w$.
\end{proof}

\begin{lemma}\label{lem:conv-disk}
Let $\Delta$ be the difference of two channels acting on a bosonic mode $A$. For every $E\ge0$ and every $r>0$,
\begin{equation}
\norm{\Delta}_{\diamond,E}\le\frac{4\sqrt{E+1}}{r}+\left(\int_{|z|\le r}\int_{|w|\le r}\norm{\Delta(\ketbra{z}{\bar w})}_1^2\,\frac{d^2z}{\pi}\frac{d^2w}{\pi}\right)^{1/2}.
\label{eq:conv-disk}
\end{equation}
\end{lemma}
\begin{proof}
By purifying the input and enlarging $R$ it suffices to consider pure states $\ket\psi$ on $A$ and $R$ with mean energy at most $E$. We use the identities
\begin{equation}
\int_{\mathbb{C}}\ketbra{z}{z}\,\frac{d^2z}{\pi}=\mathbb{I},\qquad\int_{\mathbb{C}}|z|^2\ketbra{z}{z}\,\frac{d^2z}{\pi}=\an\an^\dagger=\an^\dagger\an+\mathbb{I}.
\end{equation}
For the vectors $\ket{u_z}$ in \eqref{eq:conv-cohint} they give
\begin{equation}
\int_{\mathbb{C}}\norm{u_z}^2\,\frac{d^2z}{\pi}=1,\qquad\int_{\mathbb{C}}|z|^2\norm{u_z}^2\,\frac{d^2z}{\pi}\le E+1.
\label{eq:conv-moments}
\end{equation}

Let $\ket{\psi_r}$ be the vector obtained by restricting the integral in \eqref{eq:conv-cohint} to $|z|\le r$. Then $\ket{\psi_r}=(K\otimes\mathbb{I}_R)\ket\psi$ with $K=\int_{|z|\le r}\ketbra{z}{z}\,d^2z/\pi$. Since $0\le K\le\mathbb{I}$, we have $(\mathbb{I}-K)^2\le\mathbb{I}-K$, and \eqref{eq:conv-moments} yields
\begin{equation}
\norm{\psi-\psi_r}^2\le\int_{|z|>r}\norm{u_z}^2\,\frac{d^2z}{\pi}\le\frac{E+1}{r^2}.
\end{equation}
Both vectors have norm at most one, so that $\norm{\ketbra{\psi}{\psi}-\ketbra{\psi_r}{\psi_r}}_1\le2\sqrt{E+1}/r$. Applying $\Delta\otimes\mathrm{id}_R$ increases the trace norm by at most a factor of $2$, which gives the first term in \eqref{eq:conv-disk}.

For the remaining term we expand $\ketbra{\psi_r}{\psi_r}$ in coherent states and use the triangle inequality and the Cauchy-Schwarz inequality to obtain
\begin{align}
\norm{(\Delta\otimes\mathrm{id}_R)(\ketbra{\psi_r}{\psi_r})}_1&\le\int_{|z|\le r}\int_{|w|\le r}\norm{\Delta(\ketbra{z}{\bar w})}_1\,\norm{u_z}\norm{u_{\bar w}}\,\frac{d^2z}{\pi}\frac{d^2w}{\pi}\nonumber\\
&\le\left(\int_{|z|\le r}\int_{|w|\le r}\norm{\Delta(\ketbra{z}{\bar w})}_1^2\,\frac{d^2z}{\pi}\frac{d^2w}{\pi}\right)^{1/2}\int_{|z|\le r}\norm{u_z}^2\,\frac{d^2z}{\pi}.
\end{align}
The last integral is at most one by \eqref{eq:conv-moments}, which proves the claim.
\end{proof}

Suppose now that $F_n(z,w)$ converges to $F(z,w)$ in trace norm for all $z,w\in\mathbb{C}$. Then $\norm{(\Phi_n-\mathcal{G})(\ketbra{z}{\bar w})}_1$ converges to zero for all $z,w$ by Lemma~\ref{lem:conv-dyads}. Since it is bounded by $2$, the integral in \eqref{eq:conv-disk} with $\Delta=\Phi_n-\mathcal{G}$ converges to zero for every fixed $r$ by dominated convergence, and hence
\begin{equation}
\limsup_{n\to\infty}\norm{\Phi_n-\mathcal{G}}_{\diamond,E}\le\frac{4\sqrt{E+1}}{r}.
\end{equation}
Taking $r\to\infty$ proves Theorem~\ref{thm:convergence-main} under this assumption.

It remains to show that $\norm{F_n(z,w)-F(z,w)}_1$ converges to zero for all $z,w\in\mathbb{C}$.

\subsection{Decomposition into spin sectors}

{
\condColor{blue}

Let us fix the input basis by $\ket{0_e}, \ket{1_e}$ and fix the output basis such that $\mathcal N \left( \ketbra{0_e}{0_e} \right)$ is diagonalized. We denote the output basis by $\ket{0_f},\ket{1_f}$, where $\ket{0_f}$ is the eigenvector with the larger eigenvalue $p_+=(1+s)/2$ and $\ket{1_f}$ the one with the eigenvalue $p_-=(1-s)/2$. Their relative phase is fixed by $\ket{1_f}=(\vec f_1\cdot\sigma)\ket{0_f}$ with the vector $\vec f_1$ from Step (ii) in the main text. As in the main text we write $\ket0$ and $\ket1$ for $\ket{0_e}$ and $\ket{1_e}$. In that eigenbasis, channel outputs are described by
\begin{align}
    \mathcal{N}\left(\ketbra{0}{0} \right) &= \begin{bmatrix}
        p_+ \\
        & p_-
    \end{bmatrix}, &
    \mathcal{N}\left(\ketbra{1}{0} \right) &= \begin{bmatrix}
        d & \mu \\
        \nu & -d
    \end{bmatrix}, &
    \mathcal{N}\left(\ketbra{1}{1} \right) &= \begin{bmatrix}
        q & \kappa \\
        \conj{\kappa} & 1-q
    \end{bmatrix} 
    \label{eqn:channelParam}
\end{align}
These we call the channel parameters for probe $\ket{0_e}$. 

We fix $z,w \in \C$ and recall that $F_n(z,w) := T_n(B^{\otimes n})$ with $B$ defined in \eqref{eq:conv-B}. Explicitly,
\begin{equation}
    B = \begin{bmatrix}
        a_n & x_n / \sqrt{n} \\
        y_n / \sqrt{n} & b_n + \frac{x_n y_n}{n a_n}
    \end{bmatrix}
    \label{eqn:channelBdef}
\end{equation}
with
\begin{equation}
\begin{aligned}
     a_n &= p_+ + \frac{dz + \conj{d} w }{\sqrt{n}} + \frac{q zw}{n} &x_n &= \mu z + \conj{\nu}w + \frac{\kappa z w}{\sqrt{n}} \\
     b_n &= p_- - \frac{dz + \conj{d} w }{\sqrt{n}} + \frac{(1-q)zw}{n} - \frac{B_{01}B_{10}}{a_n} &  \hspace{10mm} y_n &= \nu z + \conj{\mu}w + \frac{\conj{\kappa} zw}{\sqrt{n}}
\end{aligned}
\label{eqn:termDef}
\end{equation}

By LDU decomposition, we have further that
\begin{equation}
    B =
    \begin{bmatrix}
        1 & 0\\
        \frac{y_n}{\sqrt n\,a_n} & 1
    \end{bmatrix}
    \begin{bmatrix}
        a_n & 0 \\
        0 & b_n
    \end{bmatrix}
    \begin{bmatrix}
        1 & \frac{x_n}{\sqrt n\,a_n}\\
        0 & 1
    \end{bmatrix}.
    \label{eq:conv-ldu}
\end{equation}

This decomposition holds whenever $a_n$ is non-zero. This is the case for all sufficiently large $n$, since $a_n$ converges to $p_+>0$.
It follows from \eqref{eqn:termDef} that as $n \to \infty$
\begin{equation}
\begin{aligned}
     a_n &\to p_+  &x_n &\to x := \mu z + \conj{\nu}w  \\
     b_n &\to p_- &  \hspace{10mm} y_n &\to y :=  \nu z + \conj{\mu}w 
\end{aligned}
\label{eq:conv-xy}
\end{equation}
}

We now apply \eqref{eq:conv-iid} and set $N=n-2k$. On the spin sector $k$ the operator $B^{\otimes n}$ is equal to $(a_nb_n)^k\, S_N(B)\otimes\mathbb{I}_{n,k}$, and tracing out $\mathcal{P}_{n,k}$ gives the factor $\dim \mathcal{P}_{n,k} = \binom nk-\binom n{k-1}=\binom nk\frac{n-2k+1}{n-k+1}$. Since $S_N$ is multiplicative, it can be applied to each factor in \eqref{eq:conv-ldu} separately. The diagonal matrix maps $\dicke{N}{\ell}$ to $a_n^{N-\ell}b_n^\ell\,\dicke{N}{\ell}$. The lower triangular matrix becomes $\exp\bigl(y_nJ_-/(\sqrt n\,a_n)\bigr)$, where $J_-$ is the sum of the operators $\ketbra{1_f}{0_f}$ on each of the $N$ qubits and acts on the Dicke states as
\begin{equation}
J_-\dicke{N}{\ell}=\sqrt{(\ell+1)(N-\ell)}\,\dicke{N}{\ell+1}.
\label{eq:conv-J}
\end{equation}
Similarly, the upper triangular matrix becomes $\exp\bigl(x_nJ_+/(\sqrt n\,a_n)\bigr)$ with $J_+=J_-^\dagger$. The scalar factors combine to $\binom nk(a_nb_n)^ka_n^{n-2k}=\pi_k$, and we obtain \eqref{eq:conv-exact} with
\begin{equation}
G_k:=\frac{n-2k+1}{n-k+1}\,W_N\exp\left(\frac{y_nJ_-}{\sqrt n\,a_n}\right)\left(\frac{b_n}{a_n}\right)^{\widehat N}\exp\left(\frac{x_nJ_+}{\sqrt n\,a_n}\right)W_N^\dagger.
\label{eq:conv-Gk}
\end{equation}
Here $\widehat N\dicke{N}{\ell}=\ell\,\dicke{N}{\ell}$, and $W_N$ is the isometry that maps $\dicke{N}{\ell}$ to the Fock state $\ket\ell$.

The limit of $F_n(z,w)$ is expressed in terms of the following operators. For $U,V,\tau\in\mathbb{C}$ with $|\tau|<1$ we define
\begin{equation}
\Gamma(U,V,\tau) := e^{U\an^\dagger}\,\tau^{\an^\dagger\an}\,e^{V\an}.
\label{eq:conv-Gamma}
\end{equation}
This expression is understood as the product of the Hilbert-Schmidt operators $e^{U\an^\dagger}\theta^{\an^\dagger\an}$ and $\theta^{\an^\dagger\an}e^{V\an}$, where $\theta^2=\tau$, and hence it is a trace-class operator. 

Let
\begin{equation}
G_{\lim}:=\frac{s}{p_+}\,\Gamma\left(\frac{y\sqrt s}{p_+},\frac{x\sqrt s}{p_+},\frac{p_-}{p_+}\right),
\label{eq:conv-Glim}
\end{equation}
where $s=p_+-p_-$, and $x$ and $y$ are defined in \eqref{eq:conv-xy}. 

In the remainder of the proof we show that $\sum_k\pi_k$ converges to a number $\gamma_1$. We also define a set $\Typ$ of typical sectors below and show that the operators $G_k$ converge to $G_{\lim}$ uniformly for $k\in\Typ$. The remaining sectors have small total weight. This implies that $F_n(z,w)$ converges to $\gamma_1G_{\lim}$ in trace norm. Throughout we set $G_k=0$ for $k>n/2$, so that all sums over $k$ run from $0$ to $n$.

{\condColor{blue}

The convergence argument is the following estimate, in which $\gamma_1$ is the limit of $\sum_k\pi_k$ computed in \eqref{eqn:gammaOne} below.
\begin{align*}
    \norm{ \sum_k \pi_k G_k - \gamma_1 G_{\lim} }_1 &\leq \norm{\sum_k \pi_k \left( G_k - G_{\lim} \right)}_1 + \norm{ \left( \sum_k \pi_k - \gamma_1 \right) G_{\lim} }_1 \\
    &\leq \underbrace{\norm{\sum_{k \in \Typ} \pi_k \left( G_k - G_{\lim} \right)}_1}_{\mathclap{\text{typical concentration}}} + \underbrace{\sum_{k \notin \Typ} \abs{\pi_k}}_{\mathclap{\text{vanishing of atypical}}} \sup_k \norm{ G_k - G_{\lim} }_1 + \underbrace{\abs{ \sum_k \pi_k - \gamma_1 }}_{\mathclap{\text{concentration of weights}}} \norm{ G_{\lim} }_1 
\end{align*}

The weights $\pi_k$ do not form a distribution as they can be complex. However, its magnitude is akin to a binomial distribution. 

From \eqref{eqn:termDef} it follows $\sum_k \pi_k = \sum_k \binom{n}{k} a_n^{n-k} b_n^k = \left( a_n + b_n \right)^n = (1 + O(1/n))^n$. Next, because
\begin{align*}
    a_n + b_n &= 1 + \frac{1}{n} \left(  zw - \frac{x_n y_n}{a_n} \right) \\
    \lim_{n\to\infty} \frac{ x_n y_n}{a_n}  &= \frac{\left(\mu z + \conj{\nu}w \right)\left( \nu z + \conj{\mu}w \right)}{p_+} = \frac{xy}{p_+}
\end{align*}
where the second limit comes from observing $x_n = \mu z + \conj{\nu}w + O(1/\sqrt{n})$ and $y_n = \nu z + \conj{\mu}w + O(1/\sqrt{n})$, and also that $a_n \to p_+ > 0$ and hence is sufficiently bounded away from $0$ for large enough $n$.
Then the limit is given by
\begin{align}
    \lim_{n\to \infty} \left(a_n + b_n \right)^n &= \exp\left( zw  - \frac{\left(\mu z + \conj{\nu}w \right)\left( \nu z + \conj{\mu}w \right)}{p_+}\right) =: \gamma_1 
    \label{eqn:gammaOne}
\end{align}
This handles the third term.  

Moreover, we can show $\abs{\pi_k}$ is similar to binomial distribution. More precisely, because $\abs{\pi_k} = \binom{n}{k} \abs{a_n}^{n-k} \abs{b_n}^{k}$
\begin{align*}
    \sum_k \abs{\pi_k} &= \left(\abs{a_n} + \abs{b_n} \right)^n
\end{align*}

If $p_- = 0$, then $d = \mu = 0$ is forced. Indeed, the second diagonal entry of the Choi matrix vanishes, so positivity forces its entire second row and column to vanish. Then it immediately follows that $a_n = 1 + O(1/n)$ and $b_n = O(1/n)$, and immediately follows that $(\abs{a_n} + \abs{b_n})^n = O(1)$.
For the following expansion only, assume $p_- > 0$.

Due to the identity $\abs{x} = \Re x + (\Im x)^2 / (\abs{x} + \Re x)$, we have that
\begin{align*}
    \abs{a_n} + \abs{b_n} &= \Re(a_n + b_n) + \frac{\left(\Im a_n \right)^2}{\abs{a_n} + \Re a_n} + \frac{\left(\Im b_n \right)^2}{\abs{b_n} + \Re b_n} \\
    &= \Re(a_n + b_n) + \frac{1}{n} \left(\frac{\left(\sqrt{n}\Im a_n \right)^2}{\abs{a_n} + \Re a_n} + \frac{\left(\sqrt{n}\Im b_n \right)^2}{\abs{b_n} + \Re b_n} \right) 
\end{align*}

Now noticing that
\begin{align*}
    \sqrt{n} \Im a_n = \Im (dz + \conj{d}w) + O(1/\sqrt{n}) \\
    \sqrt{n} \Im b_n = -\Im (dz + \conj{d}w) + O(1/\sqrt{n}) 
\end{align*}
for the numerators and 
\begin{align*}
    \abs{a_n} + \Re a_n &= 2p_+  + O(1/\sqrt{n}) \\
    \abs{b_n} + \Re b_n &= 2p_-  + O(1/\sqrt{n}) 
\end{align*}
for the denominator, we see that

\begin{align*}
    \abs{a_n} + \abs{b_n} &= \Re(a_n + b_n) + \frac{\left(\Im a_n \right)^2}{\abs{a_n} + \Re a_n} + \frac{\left(\Im b_n \right)^2}{\abs{b_n} + \Re b_n} \\
    &= \Re(a_n + b_n) + \frac{1}{n} \left( \frac{\bigl(\Im(dz + \conj{d}w)\bigr)^2}{2p_- p_+} \right) + O\left(\frac{1}{n\sqrt{n}}\right) \\
    \left(   \abs{a_n} + \abs{b_n}\right)^n &= \abs{\gamma_1} \exp \left( \frac{\bigl(\Im(dz + \conj{d}w)\bigr)^2}{2p_- p_+} + O(1/\sqrt{n}) \right)
\end{align*}

In both cases $\abs{\pi_k} = \left(   \abs{a_n} + \abs{b_n}\right)^n  \binom{n}{k} \tilde p ^{k}(1-\tilde p)^{n-k} $ is proportional to a binomial distribution of
$$\tilde p = \frac{\abs{b_n}}{\abs{a_n} + \abs{b_n}}.$$ 
Motivated by Hoeffding's inequality for the binomial distribution, we define 
\begin{equation}
    \Typ = \left\{ k : \abs{\frac{k}{n} - \tilde p} \leq n^{-1/3}  \right\}
\end{equation}
The choice of $n^{-1/3}$ ensures that the window shrinks to zero while remaining wider than the natural $O(n^{-1/2})$ fluctuations of the binomial proportion. Then by Hoeffding's inequality,
\begin{align*}
    \sum_{k \notin \Typ} \abs{\pi_k} &\leq  \left(   \abs{a_n} + \abs{b_n}\right)^n 2 e^{-2n^{1/3}}
\end{align*}
Hence, contributions of the atypical sectors decay as $O(e^{-2n^{1/3}})$. 
Finally for the atypical indices we show $\sup_{k \notin \Typ} \norm{G_k - G_{\lim}}_1$ is bounded. Since $\norm{G_k - G_{\lim}}_1 \leq \norm{G_k}_1 + \norm{G_{\lim}}_1$ and $G_{\lim}$ is a trace-class operator that does not depend on $n$ or $k$, it is sufficient to show that $\sup_{k \notin \Typ}\norm{G_k}_1 = O(1)$.

Observe from \eqref{eq:conv-Gk} that 
\begin{align*}
    \norm{G_k}_1 &= \frac{n-2k + 1}{n-k+1} \norm{W_N S_N\left( \frac{B}{a_n} \right) W_N^\dagger }_1\\
    &= \frac{n-2k + 1}{n-k+1} \norm{S_N\left( \frac{B}{a_n} \right) }_1 \\
    &\leq \norm{S_N\left( \frac{B}{a_n} \right) }_1
\end{align*}
Furthermore, note that $B/a_n$ fixes the top-left entry to be one, $B/a_n = \begin{bmatrix}
    1 & * \\ * & *
\end{bmatrix}$. This forces the largest singular value of $\norm{B/a_n}_{\infty} \geq 1$. As $S_N$ raises the input to tensor power of $N$, we upper bound it by largest $N$ which is when $k=0$. Consequently, the final inequality becomes tight for $k=0$ and hence we have the upper bound for all $k \leq n/2$.
$$ \norm{G_k}_1 \leq \norm{G_0}_1 $$

Let $\sigma_1 \geq \sigma_2$ be singular values of $B/a_n$. Because, as noted in \cite{agarwal2026enhanced}, the singular values of $S_N(B/a_n)$ now corresponds to $\sigma_1^j \sigma_2^{N - j}$, the trace norm becomes
\begin{align*}
    \norm{ S_N(B/a_n) }_1 &= \sum_{j=0}^N \sigma_1^j \sigma_2^{N - j} \\
    &= \sigma_1^N \sum_{j=0}^N \left( \frac{\sigma_2}{\sigma_1}\right)^j \\
    &= \frac{\sigma_1^{N+1} - \sigma_2^{N+1}}{\sigma_1 - \sigma_2} \\
    &\leq \frac{\sigma_1^{N+1}}{\sigma_1 - \sigma_2}
\end{align*}
Since $B/a_n \to \diag(1, p_-/p_+)$, we find that $\sigma_1- \sigma_2 = 1 - p_-/p_+ + o(1)$ bounded away from zero for $p_-,p_+ \neq 1/2$.

Final task is to bound $\sigma_1 = 1 + O(1/n)$. Note
\begin{align*}
    \sigma_1 &= \norm{B/a_n}_\infty \\
    &= \norm{ \begin{bmatrix}
        1 & B_{01}/a_n \\
        B_{10}/a_n & B_{11}/a_n
    \end{bmatrix} }_\infty \\
    &\leq \norm{ \begin{bmatrix}
        r & 0 \\
        0 & B_{11}/a_n
    \end{bmatrix} }_\infty  + \norm{ \begin{bmatrix}
        1-r & B_{01}/a_n \\
        B_{10}/a_n & 0
    \end{bmatrix} }_\infty \\
    &\leq \max \left( r, \abs{\frac{B_{11}}{a_n}} \right) + \sqrt{ (1-r)^2 + \frac{\abs{\frac{x_n}{\sqrt{n}}}^2 + \abs{\frac{y_n}{\sqrt{n}}}^2}{\abs{a_n}^2} } \\
    &\leq \max \left( r, \abs{\frac{B_{11}}{a_n}} \right) + (1-r) + \frac{\abs{B_{01}}^2 + \abs{B_{10}}^2}{2(1-r)\abs{a_n}^2} \\
\end{align*}
where we recall from \eqref{eqn:channelBdef} that $B_{01} = x_n / \sqrt{n}, B_{10} = y_n / \sqrt{n}, B_{11} = b_n + x_n y_n / (n a_n)$.
The last inequality follows from $\sqrt{x^2 + y} \leq x + y/(2x)$. Such holds for all $0 \leq r < 1$, in particular for $r = \abs{B_{11} / a_n}$. In such case
\begin{align*}
    \sigma_1 &\leq 1 + \frac{\abs{B_{01}}^2 + \abs{B_{10}}^2 }{2(1-r)\abs{a_n}^2}
\end{align*}
where $r \to p_-/p_+$. Finally because $\abs{B_{01}}^2 + \abs{B_{10}}^2 = (\abs{x_n}^2 + \abs{y_n}^2)/n = O(1/n)$ and $(1-r)\abs{a_n}^2 \to p_+ (p_+ - p_-) > 0$ is bounded away from zero,
$$ 1 \leq \sigma_1 \leq 1 + O(1/n) $$
Hence $\sigma_1^n = O(1)$ as well. Therefore
\begin{align*}
    \sum_{k \notin \Typ} \abs{\pi_k} \norm{ G_k - G_{\lim} }_1 &\leq \left(\sum_{k \notin \Typ} \abs{\pi_k} \right) \left(\sup_k \norm{G_k}_1 + \norm{G_{\lim}}_1 \right) \\
    &\leq 2 \left( \abs{a_n} + \abs{b_n} \right)^n e^{-2n^{1/3}} \left(\norm{G_0}_1 + \norm{G_{\lim}}_1 \right).
\end{align*}
}

\subsection{Typical sectors}

It remains to bound the first term in the decomposition above, which is the contribution of the typical sectors $k\in\Typ$. The following lemma compares the three factors of $G_k$ in \eqref{eq:conv-Gk} with their counterparts on the oscillator.

\begin{lemma}\label{lem:conv-spin}
Let $\varrho>0$ and $0\le\vartheta<1$. There is a constant $C$ such that
\begin{equation}
\norm{W_N\exp\left(\frac{UJ_-}{\sqrt N}\right)\tau^{\widehat N}\exp\left(\frac{VJ_+}{\sqrt N}\right)W_N^\dagger-\Gamma(U,V,\tau)}_1\le\frac{C}{\sqrt N}
\label{eq:conv-spin}
\end{equation}
for all $N\ge1$ and all $U,V,\tau\in\mathbb{C}$ with $|U|,|V|\le\varrho$ and $|\tau|\le\vartheta$. Moreover, $\Gamma(U,V,\tau)$ is continuous in $(U,V,\tau)$ with respect to the trace norm.
\end{lemma}
\begin{proof}
Fix $\theta$ with $\theta^2=\tau$, and let $L=e^{U\an^\dagger}\theta^{\an^\dagger \an}$ and $L_N=W_N\exp(UJ_-/\sqrt N)\,\theta^{\widehat N}W_N^\dagger$. By \eqref{eq:conv-J} the nonzero matrix entries of these operators in the Fock basis are
\begin{equation}
\bra{\ell+j}L\ket{\ell}=\theta^\ell\,\frac{U^j}{j!}\sqrt{\frac{(\ell+j)!}{\ell!}},\qquad\bra{\ell+j}L_N\ket{\ell}=\kappa_{\ell,j}\,\bra{\ell+j}L\ket{\ell},
\label{eq:conv-entries}
\end{equation}
where $\kappa_{\ell,j}=\prod_{i=0}^{j-1}\sqrt{1-(\ell+i)/N}$ for $\ell+j\le N$ and $\kappa_{\ell,j}=0$ otherwise. Using $\sum_{\ell\ge0}\binom{\ell+j}{j}q^\ell=(1-q)^{-j-1}$ for $0\le q<1$ we obtain
\begin{equation}
\norm{L}_2^2=\sum_{\ell,j\ge0}|\tau|^\ell\,\frac{|U|^{2j}}{j!}\binom{\ell+j}{j}=\frac{1}{1-|\tau|}\exp\left(\frac{|U|^2}{1-|\tau|}\right).
\label{eq:conv-hs}
\end{equation}
As in the proof of Lemma~\ref{lem:conv-dyads}, we have $(1-\kappa_{\ell,j})^2\le1-\kappa_{\ell,j}^2\le(\ell+j)^2/N$ for all $\ell$ and $j$. Therefore
\begin{equation}
\norm{L_N-L}_2^2\le\frac1N\sum_{\ell,j\ge0}(\ell+j)^2\,|\tau|^\ell\,\frac{|U|^{2j}}{j!}\binom{\ell+j}{j}.
\label{eq:conv-hs-diff}
\end{equation}
The series is obtained by applying $(q\,\partial_q+X\partial_X)^2$ to the right-hand side of \eqref{eq:conv-hs}, viewed as a function of $q=|\tau|$ and $X=|U|^2$, and hence it is bounded for $|\tau|\le\vartheta$ and $|U|\le\varrho$. The operators $R=\theta^{\an^\dagger \an}e^{V\an}$ and $R_N=W_N\theta^{\widehat N}\exp(VJ_+/\sqrt N)W_N^\dagger$ are the transposes of $L$ and $L_N$ with $V$ in place of $U$, so that the same bounds hold for them. Since $0\le\kappa_{\ell,j}\le1$, we also have $\norm{R_N}_2\le\norm{R}_2$. The operator in \eqref{eq:conv-spin} is equal to $L_NR_N-LR$, and the bound follows from
\begin{equation}
\norm{L_NR_N-LR}_1\le\norm{L_N-L}_2\norm{R_N}_2+\norm{L}_2\norm{R_N-R}_2.
\end{equation}
For the continuity we write $\Gamma(U,V,\tau)=\sum_{\ell\ge0}\tau^\ell\,e^{U\an^\dagger}\ketbra{\ell}{\ell}e^{V\an}$. Each term is continuous in trace norm and by the Cauchy-Schwarz inequality and \eqref{eq:conv-hs} the series converges in trace norm uniformly for $|U|,|V|\le\varrho$ and $|\tau|\le\vartheta$, which implies the claim.
\end{proof}

For $N\ge1$ the operator $G_k$ in \eqref{eq:conv-Gk} is equal to $\frac{n-2k+1}{n-k+1}$ times the first operator in \eqref{eq:conv-spin} with
\begin{equation}
U=\frac{y_n}{a_n}\sqrt{\frac Nn},\qquad V=\frac{x_n}{a_n}\sqrt{\frac Nn},\qquad\tau=\frac{b_n}{a_n}.
\label{eq:conv-params}
\end{equation}
By \eqref{eq:conv-xy} we have $\tilde p\to p_-$, and hence $k/n\to p_-$ uniformly in $k\in\Typ$. It follows that $N/n\to1-2p_-=s$ and $\frac{n-2k+1}{n-k+1}\to s/p_+$ uniformly in $k\in\Typ$. Since $s>0$, every typical sector satisfies $N\ge sn/2$ for sufficiently large $n$. Moreover, the parameters in \eqref{eq:conv-params} converge to those in \eqref{eq:conv-Glim} uniformly in $k\in\Typ$, and $p_-/p_+<1$. The first part of Lemma~\ref{lem:conv-spin} replaces the spin operators by $\Gamma$ at the parameters \eqref{eq:conv-params} with an error of order $1/\sqrt n$, and the continuity of $\Gamma$ allows us to replace these parameters by their limits. We obtain
\begin{equation}
\lim_{n\to\infty}\,\sup_{k\in\Typ}\norm{G_k-G_{\lim}}_1=0.
\label{eq:conv-typical}
\end{equation}

The first term in the decomposition is at most $\sup_{k\in\Typ}\norm{G_k-G_{\lim}}_1\sum_k\abs{\pi_k}$, and $\sum_k\abs{\pi_k}=(\abs{a_n}+\abs{b_n})^n$ is bounded as shown above. Together with the bounds on the other two terms and $\gamma_1=e^{zw-xy/p_+}$ we conclude that
\begin{equation}
\lim_{n\to\infty}\norm{F_n(z,w)-\underbrace{\frac{s}{p_+}\,e^{zw-\frac{xy}{p_+}}\,\Gamma\left(\frac{y\sqrt s}{p_+},\frac{x\sqrt s}{p_+},\frac{p_-}{p_+}\right)}_{\gamma_1 G_{\lim}}}_1=0
\label{eq:conv-limit}
\end{equation}
for all $z,w\in\mathbb{C}$. 
It remains to identify $\gamma_1 G_{\lim}$ in \eqref{eq:conv-limit} with $F(z,w)$. 

\subsection{Identification of the limit}
\label{sec:id_of_lim}

{\condColor{blue}

First, observe that for $0\leq \tau < 1$ the operator $\Gamma(U,V,\tau)$ admits the following factorization in terms of a thermal state and two displacement operators,
\begin{equation}
    \Gamma(U, V, \tau) = \frac{1}{1-\tau} \exp\left(\frac{\abs{U}^2 + \abs{V}^2 + 2\tau UV}{2(1-\tau^2)} \right) \Dis\left( \frac{U + \tau \conj{V}}{1-\tau^2} \right) \psi_\tau \Dis\left( - \frac{\conj{V}  + \tau U}{1 - \tau^2}\right)
    \label{eqn:gammaDisp}
\end{equation}
which follows from algebraic substitution in \eqref{eq:conv-Gamma} using the Baker-Campbell-Hausdorff formula. Here $\psi_\tau:=(1-\tau)\tau^{\an^\dagger\an}$ is a thermal state and $\Dis(\xi):=e^{\xi\an^\dagger-\conj\xi\an}$ is the displacement operator.

\begin{prop}\label{prop:conv-coherent}
Let $z,w\in\mathbb{C}$, let $x = \mu z + \conj{\nu}w$ and $y=\nu z + \conj{\mu}w$ be defined as \eqref{eq:conv-xy}. And let $\tau = p_-/p_+$. Then
\begin{equation}
    \underbrace{e^{-(\abs{z}^2 + \abs{w}^2)/2}}_{\text{normalization}} \gamma_1 G_{\lim} =\gamma \Dis (z_{\out}) \,(1-\tau)\tau^{\an^\dagger \an} \, \Dis(w_{\out}),
\label{eq:conv-coherent}
\end{equation}
\begin{equation}
\begin{aligned}
    z_{\out} &= \phantom{-}\frac{\nu\left(p_+ z + p_- \conj{w}\right) + \conj{\mu}\left(p_+ w + p_- \conj{z}\right)}{\sqrt{s}}, \\
    w_{\out} &= -\frac{\nu\left(p_+ \conj{w} + p_- z\right) + \conj{\mu}\left(p_+ \conj{z} + p_- w\right)}{\sqrt{s}}  \\
    \gamma&=\exp\left(zw-\frac{|z|^2+|w|^2}{2}+\frac{|x|^2+|y|^2}{2}-xy\right).
\end{aligned}
\label{eq:conv-zout}
\end{equation}
\end{prop}

\begin{proof}
    This follows from simple substitutions using \eqref{eq:conv-Gamma}, \eqref{eq:conv-Glim} and \eqref{eqn:gammaDisp}. 
\end{proof}

For $w=\conj z$ we have $x=\conj y$, and hence $\gamma=1$ and $z_{\out}=-w_{\out}=(\nu z+\conj\mu\conj z)/\sqrt s$. In this case \eqref{eq:conv-coherent} becomes
\begin{equation}
e^{-\abs{z}^2}\,\gamma_1G_{\lim}=\Dis(z_{\out})\,\psi_\tau\,\Dis(z_{\out})^\dagger\qquad\text{for }w=\conj z.
\label{eqn:tempDef}
\end{equation}
We now define a Gaussian channel that has this action on coherent states. Let
\begin{equation}
\begin{aligned}
\tilde K&=\frac{1}{\sqrt s}\begin{bmatrix}
\Re\left[\nu+\mu\right] & -\Im\left[\nu+\mu\right]\\
\Im\left[\nu-\mu\right] & \Re\left[\nu-\mu\right]
\end{bmatrix},\\
\tilde M&=\frac1s\id-\tilde K\tilde K^T=\frac1s\begin{bmatrix}
1-\abs{\nu+\mu}^2 & -2\Im\left[\nu\conj\mu\right]\\
-2\Im\left[\nu\conj\mu\right] & 1-\abs{\nu-\mu}^2
\end{bmatrix},
\end{aligned}
\label{eqn:Kdef}
\end{equation}
with the channel parameters defined in \eqref{eqn:channelParam}. These matrices satisfy the complete positivity condition $\tilde M+i(\Omega-\tilde K\Omega\tilde K^T)\ge0$. Indeed, since $\tilde K\Omega\tilde K^T=(\det\tilde K)\,\Omega$, this condition is equivalent to $\tilde M\ge0$ and $\det\tilde M\ge(1-\det\tilde K)^2$. We have $\det\tilde K=(\abs{\nu}^2-\abs{\mu}^2)/s$ and $\det\tilde M=\bigl(1-2(\abs{\nu}^2+\abs{\mu}^2)+(\abs{\nu}^2-\abs{\mu}^2)^2\bigr)/s^2$, and hence
\begin{equation}
\det\tilde M-(1-\det\tilde K)^2=\frac{4}{s^2}\left(p_+p_--p_-\abs{\nu}^2-p_+\abs{\mu}^2\right).
\end{equation}
The right-hand side is nonnegative because the Choi matrix of $\mathcal{N}$ is positive semidefinite. Indeed, for $p_->0$, taking the Schur complement of the block $\mathcal{N}(\ketbra{0}{0})$ and then the trace gives $(\abs{d}^2+\abs{\nu}^2)/p_++(\abs{d}^2+\abs{\mu}^2)/p_-\le1$, and for $p_-=0$ positivity forces $\mu=0$. In both cases we also have $\abs{\nu}^2+\abs{\mu}^2\le1$, which gives $\Tr\tilde M=2(1-\abs{\nu}^2-\abs{\mu}^2)/s\ge0$, so that $\tilde M\ge0$. We define $\Fother$ as the Gaussian channel with matrices $\tilde K$ and $\tilde M$ and zero displacement.

\begin{restatable}[Emergent Gaussian channel on coherent states]{lemma}{emergentGaussianCov}
\label{lemma:covDef}
For every $z\in\mathbb{C}$ we have $\Fother(\ketbra{z}{z})=\Dis(z_{\out})\,\psi_\tau\,\Dis(z_{\out})^\dagger$ with $z_{\out}=(\nu z+\conj\mu\conj z)/\sqrt s$.
\end{restatable}

\begin{proof}
By \eqref{eq:gaussian}, the channel $\Fother$ maps a Gaussian state with mean $m$ and covariance matrix $V$ to the Gaussian state with mean $\tilde Km$ and covariance matrix $\tilde KV\tilde K^T+\tilde M$. With respect to the quadratures in \eqref{eqn:quadratures}, the coherent state $\ket z$ has mean $2(\Re z,\Im z)^T$ and covariance matrix $\id$. The matrix $\tilde K$ maps $(\Re z,\Im z)^T$ to $(\Re z_{\out},\Im z_{\out})^T$, as one checks for $z=1$ and $z=i$. Hence the image of $\ket z$ has mean $2(\Re z_{\out},\Im z_{\out})^T$ and covariance matrix $\tilde K\tilde K^T+\tilde M=\id/s$. These are the mean and the covariance matrix of the displaced thermal state on the right-hand side, since $(1+\tau)/(1-\tau)=1/s$.
\end{proof}

It remains to treat $w \neq \bar z.$ Since $\ketbra{e(z)}{e(\bar w)} = \sum_{j,k} z^j w^k \ketbra{j}{k}/\sqrt{{j! k!}}$ converges in trace norm and $\Fother$ is a channel, the Fock matrix elements of $\Fother(\ketbra{e(z)}{e(\conj w)})$ are entire functions of $(z,w).$ The same holds for $\gamma_1 G_{\lim}$, whose matrix elements are polynomials in $x$ and $y$ multiplied by $\gamma_1$ by \eqref{eq:conv-Gamma} and \eqref{eq:conv-Glim}. By \eqref{eqn:tempDef} and Lemma~\ref{lemma:covDef} the two operators agree for $w = \bar z.$ An entire function of $(z,w)$ that vanishes for $w = \conj z$ also vanishes identically by the identity theorem applied to the variables $u = (z+w)/2$ and $v = (z-w)/(2i)$ since $w = \conj z$ is equivalent to $u, v \in \mathbb{R}.$ Hence 
\begin{equation*}
    \Fother(\ketbra{e(z)}{e(\bar w)}) = \gamma_1G_{\lim} \qquad \text{for all } z,w \in \mathbb{C}.
\end{equation*}

Later in Section~\ref{sec:blochTransfer}, where we begin using Bloch representation, we will notice that $K, M$ defined using \eqref{eq:emerge} coincide with $\tilde K, \tilde M$ of $\Fother$ \eqref{eqn:Kdef}; hence $\G = \Fother$, see \eqref{eqn:tempEq}. 

To bring it all together, we have found that $\G$ defined as \eqref{eq:emerge} via \eqref{eqn:tempEq} is such that
\begin{equation} 
    \G\left(   \ketbra{e(z)}{e(\conj w)} \right) = \gamma_1 G_{\lim}
    \label{eqn:temp_equality}
\end{equation}
with RHS defined in \eqref{eq:conv-Glim}. In \eqref{eq:conv-limit} we have shown $F_n \to \gamma_1 G_{\lim}$. Finally, recalling the definition of $F(z,w) := \G\left( \ketbra{e(z)}{e(\conj w)} \right)$ \eqref{eq:conv-kernels}, we finally have the statement
$$ \lim_{n \to \infty}\norm{F_n(z,w) - F(z,w)}_1 = 0$$

}

\newpage
\section{Visualization of Antidegradability Condition for the Emergent Gaussian}
\label{sec:visualizeAD}

As we will show $\Fother = \G$ in \eqref{eqn:tempEq}, we will use $K, M$ for simpler notations. 
Antidegradability of the Gaussian channel is easily described by the following condition \cite{lami2019extendibility}:
\begin{equation}
    \text{$\G$ is AD} \Leftrightarrow \sqrt{\det M} \geq \abs{\det K}
    \label{eqn:ADcond}
\end{equation}

This yields a very simple characterization for antidegradability dependent solely on $\mu$ and $\nu$.

\gaussianAD*

\begin{proof}
    We can compute that
    \begin{align*}
        \det K &= \frac{\abs{\nu}^2 - \abs{\mu}^2}{s} &
        \det M &= \frac{\left(1 - \abs{\nu+\mu}^2 \right)\left(1 - \abs{\nu - \mu}^2 \right)  - 4 \Im\left[ \nu\conj{\mu}\right]^2}{s^2}
    \end{align*}

    Then antidegradability characterization \eqref{eqn:ADcond} is rephrased as
    \begin{align*}
        0 &\leq \det M -\left( \det K \right)^2  ~= \frac{1 - 2\left( \abs{\nu}^2 + \abs{\mu}^2\right)}{s^2}
    \end{align*}

    With $s > 0$, the sign is determined solely by $\abs{\nu}^2 + \abs{\mu}^2 \leq \frac{1}{2}$.
\end{proof}

Since antidegradable channels have zero quantum capacity, a merit of a good probe $\ket{0_e}$ can be judged by how much it can maximize its associated $\abs{\nu}^2 + \abs{\mu}^2$.

\subsection{Bloch Transfer Representation}
\label{sec:blochTransfer}

Antidegradability can be visually illustrated on the Bloch representation.
Particularly, one can judge the basis choice of the the input, and thereby the emergent Gaussian channel behaviour, from the size of the ellipse drawn around the ellipsoid for choice of output.

We recall that choice of probe $\ket{0_e}$ fixes the basis of the input and output qubit systems; for the input, we consider ONB $\ket{0_e}, \ket{1_e}$, and on output we consider ONB $\ket{0_f}, \ket{1_f}$ such that it diagonalizes $\mathcal N \left( \ketbra{0_e}{0_e} \right)$. 

With this choice of basis, the Choi representation is given by
\begin{align*}
    J_{\mathcal N} &:=  \left( \idMap \otimes \mathcal N \right) \left( \chi \right) \\
    &= \begin{bmatrix}
        p_+ & & \conj{d} & \conj{\nu} \\
         & p_- & \conj{\mu} & -\conj{d} \\
         d & \mu & q & \kappa \\
         \nu & -d & \conj{\kappa} & 1-q
    \end{bmatrix}
\end{align*}
where $\chi = \sum \ketbra{ii}{jj}$ is the unnormalized maximally entangled state.

With respect to these bases, we can define the Pauli matrices on the input and output systems, and thereby define the Bloch transfer matrix $A_{\mathcal N}$ and $\vec t_{\mathcal N}$
\begin{align}
    A_{\mathcal N} &= \begin{bmatrix}
        \Re\left[ \nu+ \mu \right] & -\Im\left[ \nu + \mu \right] & -\Re \kappa \\
        \Im\left[\nu - \mu \right] & \Re\left[ \nu - \mu\right] & \Im \kappa \\
        2\Re d & - 2 \Im d & p_+ - q
    \end{bmatrix} & 
    \vec t_{\mathcal N} &= \begin{bmatrix}
        \Re \kappa \\
        - \Im \kappa \\
        p_+ + q - 1
    \end{bmatrix} \label{eqn:ellipsoidShift}
\end{align}

The probe $\ket{0_e}$ corresponds to the Bloch vector $\vec e  = \begin{bmatrix}
    0 & 0 & 1
\end{bmatrix}^T$ and the output $\mathcal N\left( \ketbra{0_e}{0_e} \right)$ to $\vec f \propto \begin{bmatrix}
    0 & 0 & s
\end{bmatrix}^T$.
The Bloch sphere is mapped to a Bloch ellipsoid.

\begin{remark}
\condColor{blue}
    By the phase conventions $\ket{1_e}=(\vec e_1\cdot\vec\sigma)\ket{0_e}$ and $\ket{1_f}=(\vec f_1\cdot\vec\sigma)\ket{0_f}$, the Pauli $X$ and $Y$ operators with respect to these bases point along $\vec e_1,\vec e_2$ at the input and along $\vec f_1,\vec f_2$ at the output. Hence the matrix $(\vec f_1,\vec f_2)^{T}A\,(\vec e_1,\vec e_2)$ in \eqref{eq:emerge} is the upper left $2\times2$ block of $A_{\mathcal N}$, so that $K$ in \eqref{eq:emerge} is equal to $\tilde K$ in \eqref{eqn:Kdef}. Since $M=\id/s-KK^T$ and $\tilde M=\id/s-\tilde K\tilde K^T$, we also have $M=\tilde M$. Both channels have zero displacement, and hence
    \begin{equation}
        \G = \Fother 
        \label{eqn:tempEq}
    \end{equation}

    This finally concludes convergence identification in Section~\ref{sec:id_of_lim}.
\end{remark}

\begin{figure}[htbp]
    \centering
    \includegraphics[width=0.8\linewidth]{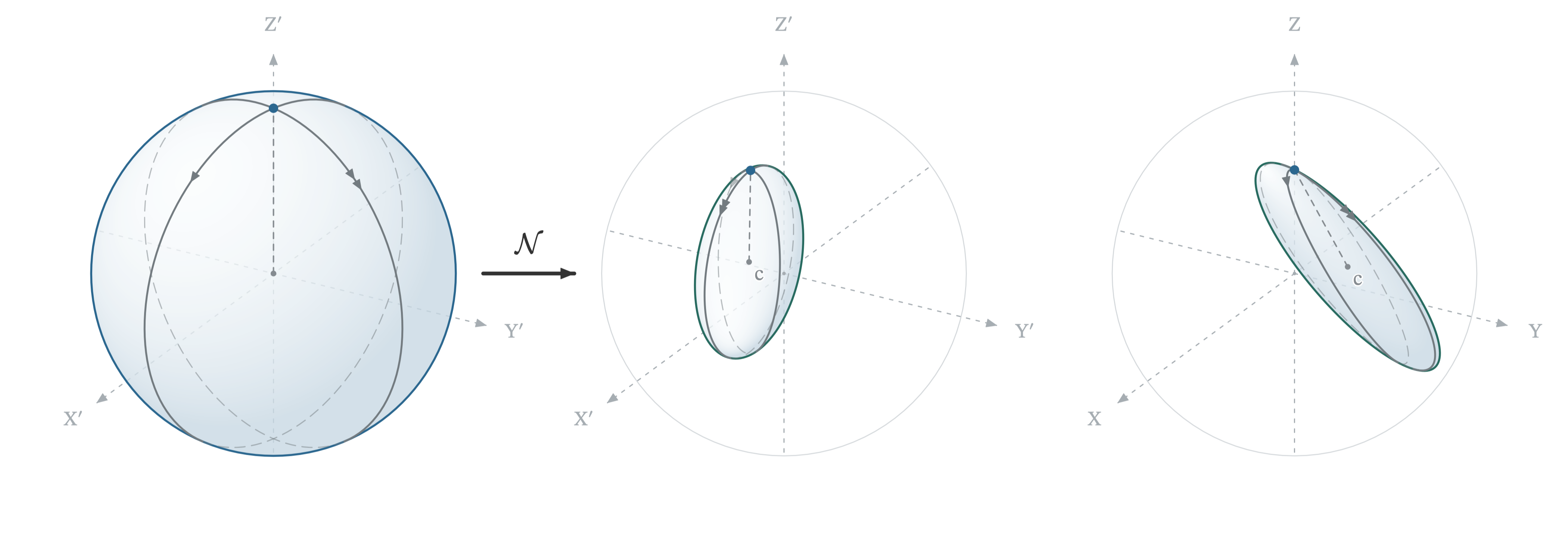}
    
    \caption{Bloch sphere is mapped by the channel to a Bloch ellipsoid. First two plots show Bloch representation with respect to probe basis. The third represents the same Bloch ellipsoid but in output basis orthogonalizing the probe output.}
    \label{fig:blochToEllipsoid}
\end{figure}

Let us define the AD quantity 
\begin{equation}
    S := \abs{\nu}^2 + \abs{\mu}^2
\end{equation}

One will immediately note that these components influence only the $X,Y$ directions of the Bloch representations. We show that $S$ corresponds to geometrical property of the Bloch ellipsoid. 

Consider that we draw a circle on the equator of the input Bloch sphere. 
This gets mapped to the equator cross-section of the ellipsoid which is, as is the nature of an ellipsoid, an ellipse. 

\begin{figure}[htbp]
    \centering
    \includegraphics[width=0.8\linewidth]{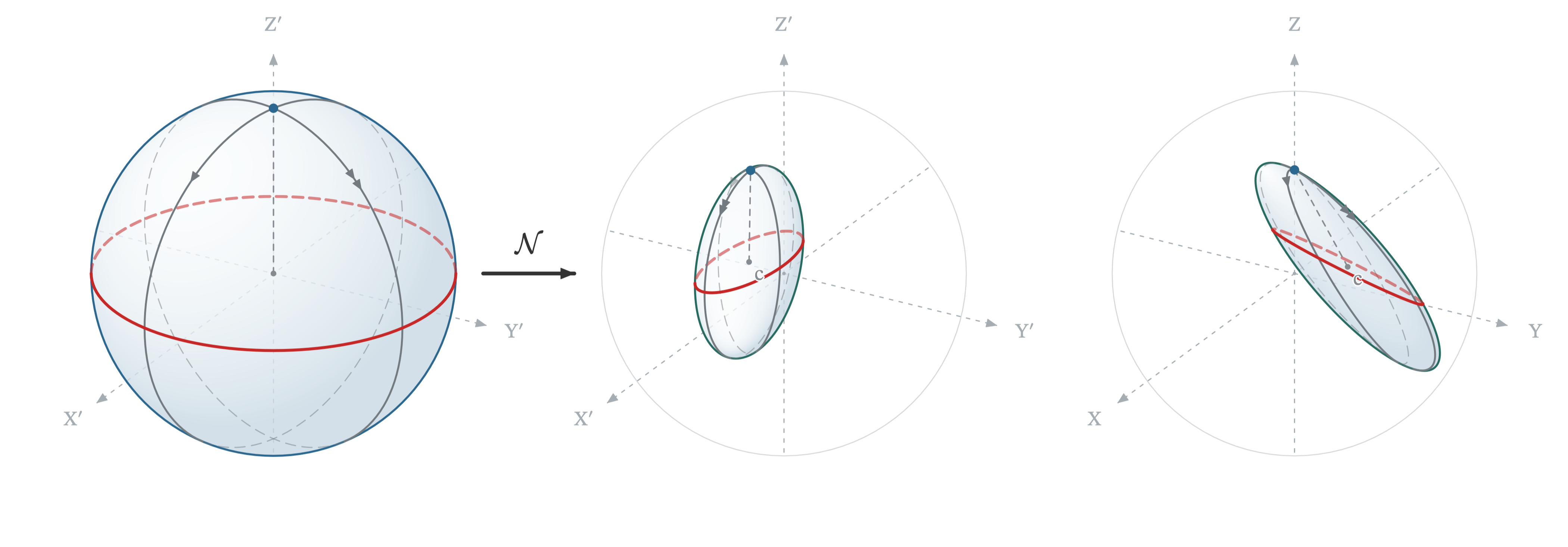}

    \caption{Equator of the input Bloch sphere is mapped to the cross-sectional cut of the output ellipsoid passing through the center. The output cross section is an ellipse.}
    \label{fig:blochToEllipsoidWithEquator}
\end{figure}

More directly, consider the circle on the equator drawn by
\begin{align*}
    \vec c \left(\phi \right) &= \begin{bmatrix}
        \cos(\phi) \\
        \sin(\phi) \\
        0
    \end{bmatrix}
\end{align*}

The drawn ellipse is a cross-sectional cut on a plane tangent to the output point through the center. 
\begin{align*}
    A_{\mathcal N} \vec c \left( \phi\right) &=  \begin{bmatrix}
        \Re\left[\nu e^{i\phi}  + \mu e^{i\phi}\right] \\
        \Im\left[\nu e^{i\phi}  - \mu e^{i\phi}\right] \\
        2\left( \cos\phi  \Re d - \sin \phi \Im d \right) 
    \end{bmatrix}
\end{align*} 

Notice that the ellipse drawn when projected to the XY plane is given by an ellipse with semi-major and semi-minor axes $a := \abs{\nu} + \abs{\mu}$ and $b := \abs{\abs{\nu} - \abs{\mu}}$. Precisely, relative to the projected ellipse center, if we take the X- and Y-axes to be real and imaginary part, it is given by
$$ E(\phi) = \nu e^{i\phi} + \conj{\mu}e^{-i\phi} $$

Hence the AD quantity $S$ can be obtained as half the sum of squared of the semi-axes of the projected ellipse
$$ S= \frac{a^2 + b^2}{2}. $$

The quantity $a^2 + b^2$ has connections to a geometric object known as the \emph{director circle} of an ellipse. The director circle passes through the vertices of every rectangle circumscribing the ellipse. Its radius is given by $\sqrt{a^2 + b^2}$, and hence $S$ is proportional to the area of the director circle, $\text{Director Area} = 2\pi S$. 

\begin{figure}[htbp]
    \centering
    \includegraphics[width=0.4\linewidth]{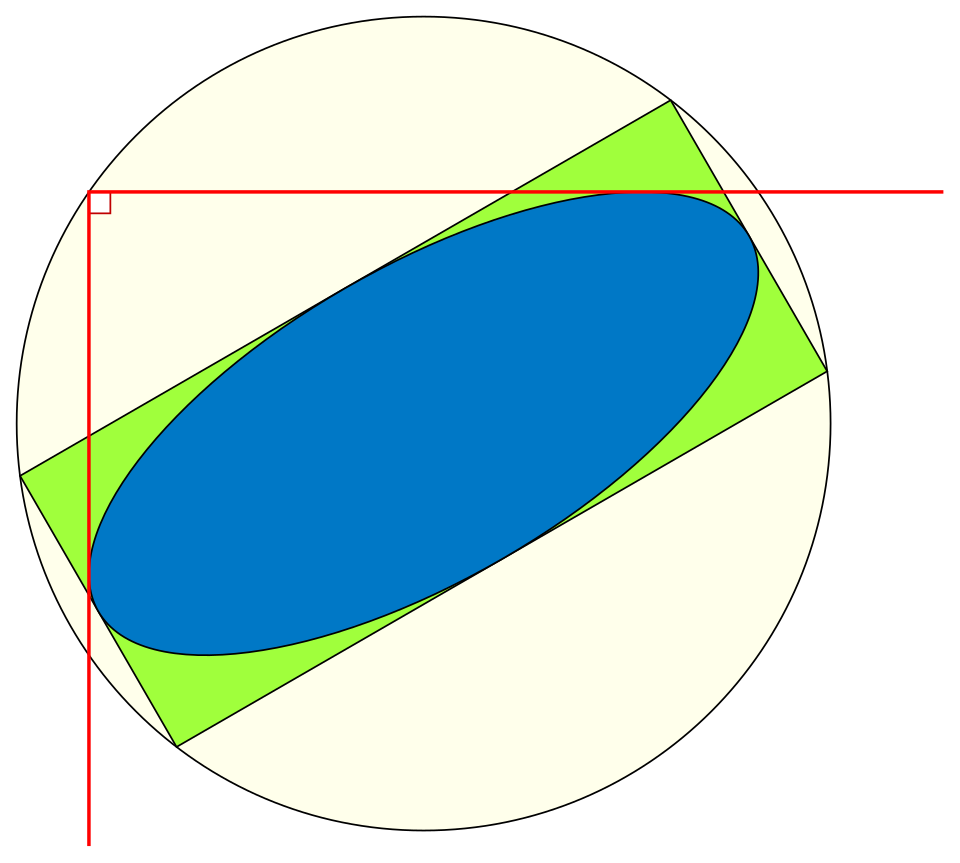}

    \caption{ Director circle of an ellipse. \cite{eppstein2008director}}
    \label{fig:directorCircle}
\end{figure}

Visually, as the \textit{size of the ellipse} grows, the director circle grows with it, and hence to find the best probe, we want to find the point on the Bloch ellipsoid such that the projected equator looks the largest. Visually, we may use the size of the un-projected equator ellipse as a hint for a good choice. However, because the projected ellipse may be much smaller (in layman's terms), the equator ellipses themselves (which will depend on the tilt by $d$) can only be used as an upper bound for $S$. 

In particular, the three axes of the ellipsoid is given by the singular values of $A_{\mathcal N}$ which we call $\sigma_1 \geq \sigma_2 \geq \sigma_3$. The largest un-projected cross-sectional equator ellipse has its major and minor semi-axes of length $\sigma_1, \sigma_2$. Hence $S_{\max} \leq \frac{1}{2}\left( \sigma_1^2 + \sigma_2^2\right)$. In the next section we will show how we can fully compute $S_{\max}$.

\begin{figure}[htbp]
    \centering
    \begin{tabular}{cc}
    a) \includegraphics[width=0.5\linewidth]{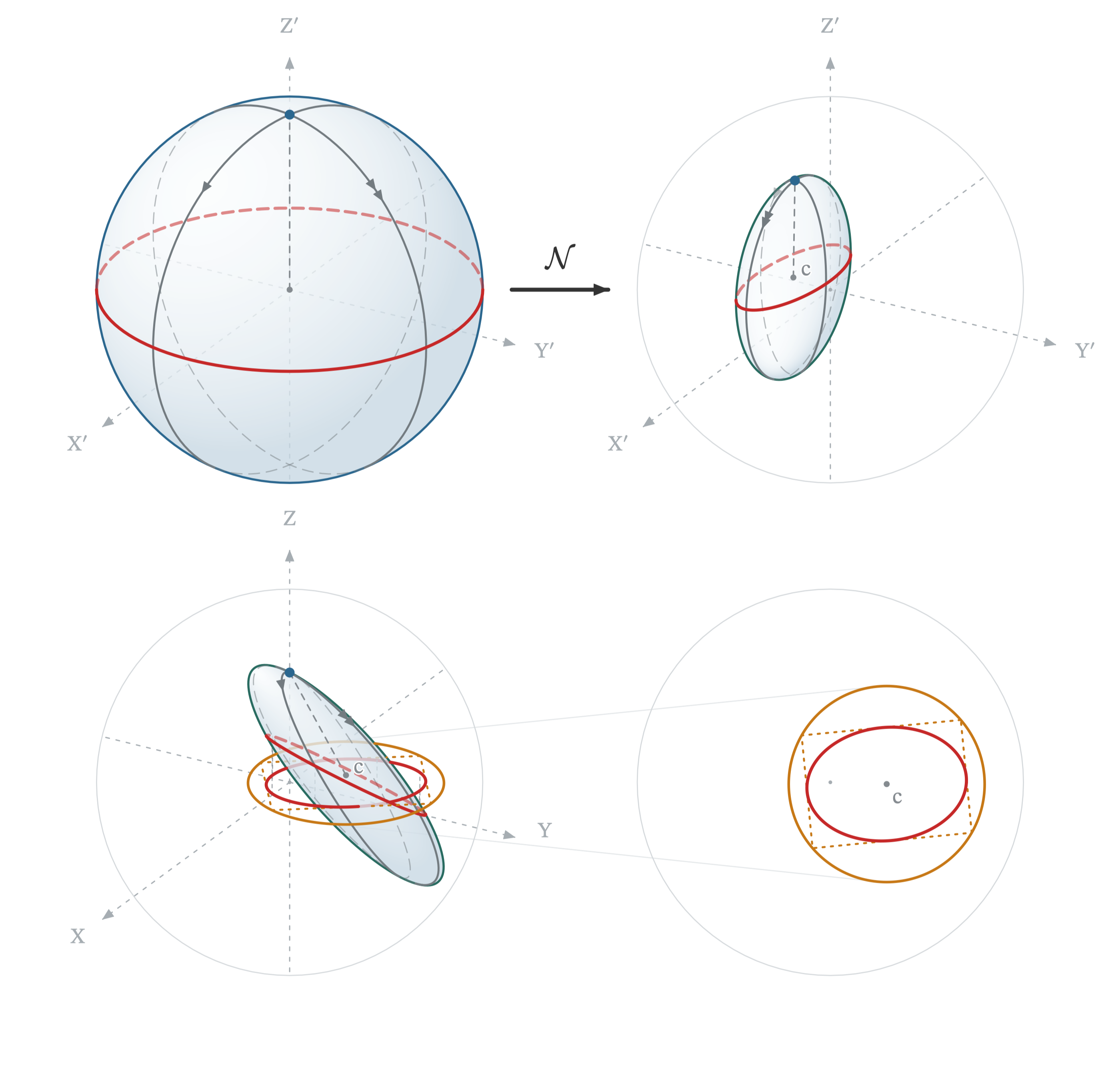}
    &
    
    b)
    \includegraphics[width=0.5\linewidth]{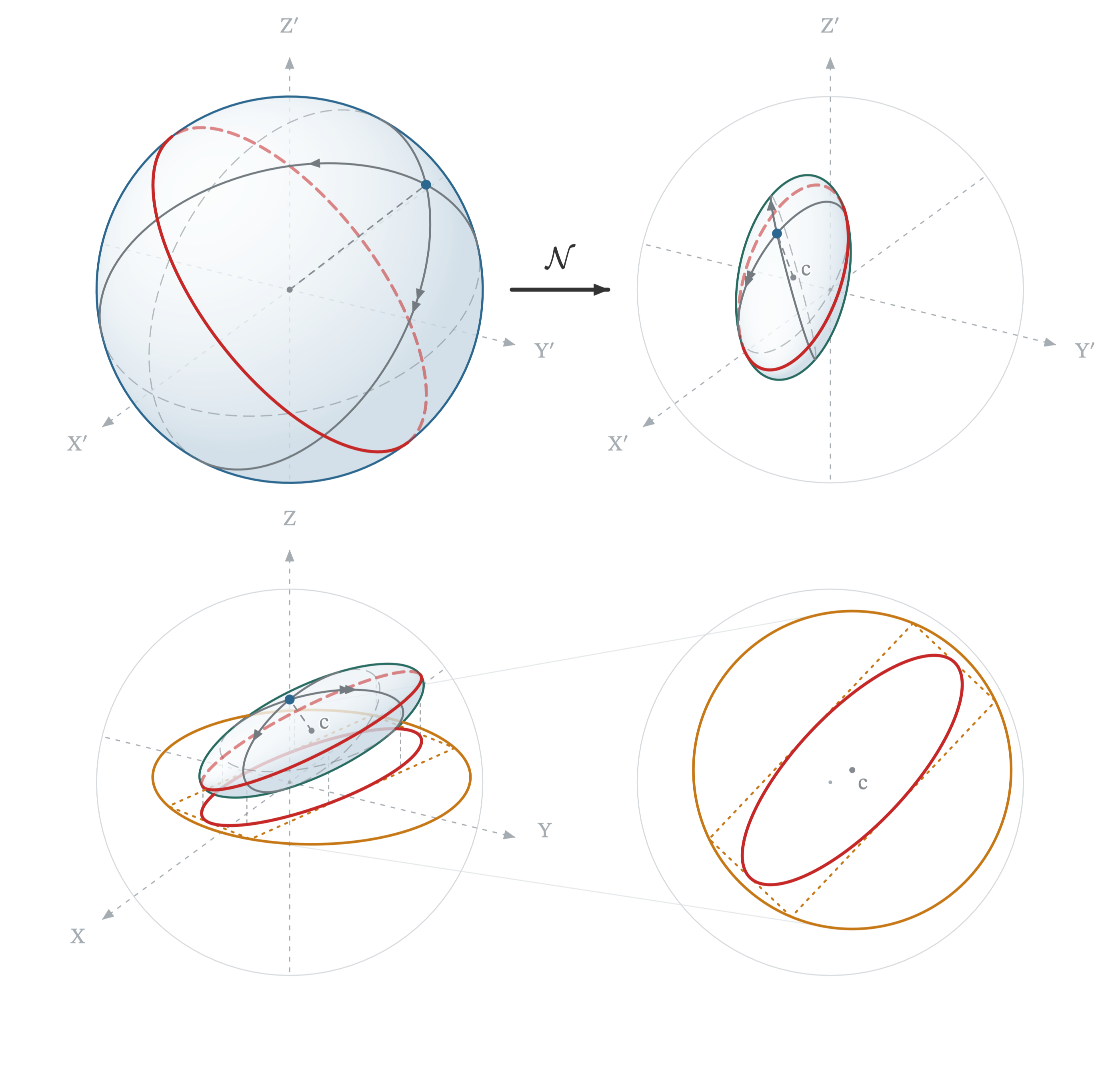}
    
    \end{tabular}

    \caption{Plots displaying director circles of the equator ellipsoid for $\ket{0}$ and a randomly selected probe. Final fourth plots displays the director circle along with the projected equator ellipse on the output XY plane. They are compared against the circle of radius one. Visually, the emergent Gaussian channel is AD if and only if the director circle covers at most the area of the background unit circle. Right plots displays optimal probe choice.}
    \label{fig:blochToEllipsoidAndDirectorCircle}
\end{figure}

\subsection{$S_{\max}$ from Eigenvalues of $B$}

We have seen that $S$ corresponds to half the squared radius of the director circle when projected onto the appropriate XY plane. Though the geometry of the Bloch ellipsoid (its three semi-axes lengths) hints at a good probe choice, it does not sufficiently determine $S$ on its own.

To this end, we introduce 
\begin{equation}
    B_{\mathcal N} := A_{\mathcal N}A_{\mathcal N}^T - \vec t_{\mathcal N} {\vec t_{\mathcal N}}^{\;T}
    \label{eqn:Bdef}
\end{equation}
Intuitively, for a unit vector $\vec v$, the product $\vec v^T B \vec v$ indicates the variation of the ellipsoid when projected onto direction of $\vec v$: $\vec v^T AA^T \vec v$ yields the squared half-width of the projected ellipse, and $(\vec t^T \vec v)^2$ the squared displacement of the ellipsoid center from origin. 

For now, consider we input $\vec r$ and fix the output basis such that $A\vec r + \vec t$ is diagonalized, i.e. on the Z axis. 
Explicitly, we can write out
\begin{align*}
    A_{\mathcal N} A_{\mathcal N}^T &= \begin{bmatrix}
        \abs{\nu+\mu}^2 & 2 \Im\left( \nu \conj{\mu} \right) & 2 \Re\left( \left(\nu + \mu \right) \conj{d} \right) \\
        2 \Im\left( \nu \conj{\mu} \right)  & \abs{\nu - \mu}^2 & 2 \Im \left(\left( \nu - \mu \right) \conj{d} \right) \\
        2 \Re\left( \left(\nu + \mu \right) \conj{d} \right) & 2 \Im \left(\left( \nu - \mu \right) \conj{d} \right) & 4 \abs{d}^2
    \end{bmatrix} + \begin{bmatrix}
        \left( \Re \kappa \right)^2 & - \Re \kappa \Im \kappa & - (p_+ - q) \Re \kappa \\
        - \Re \kappa \Im \kappa & \left( \Im \kappa \right)^2 & (p_+ - q) \Im \kappa \\
        - (p_+ - q) \Re \kappa & (p_+ - q) \Im \kappa  & \left(p_+ - q \right)^2
    \end{bmatrix} \\
    \vec t_{\mathcal N} \vec t_{\mathcal N}^T &= 
    \begin{bmatrix}
        \left(\Re \kappa \right)^2 & -\Re \kappa \Im \kappa
        & (p_++q-1)\Re \kappa \\
        -\Re \kappa  \Im \kappa & (\Im \kappa)^2 & -(p_++q-1)\Im \kappa \\
        \left(p_++q-1 \right)\Re \kappa
        & -(p_++q-1)\Im \kappa
        & (p_++q-1)^2
    \end{bmatrix}
\end{align*}

Then $S$ can be computed by
\begin{align*}
    S &= \frac{\vec x^T B \vec x + \vec y ^T B \vec y}{2} \\
    &= \frac{\tr B - \vec z ^T B \vec z}{2}
\end{align*}

Now we will consider that $B$ was given in an arbitrary basis. If one inputs $\vec r$ and obtains the output point $\vec p = A\vec r + \vec t$, then $S_{\vec r}$ can be obtained by same expression after rotating by an orthogonal matrix $U \in \text{SO(3)}$ such that $U \vec p = \norm{\vec p} \vec z$. Then with $\tilde B = UBU^T$
\begin{align*}
    S_{\vec r} &= \frac{\tr \tilde B - \vec z ^T \tilde B \vec z}{2} \\
    &= \frac{1}{2}\left( \tr B - \frac{\vec p^T B \vec p}{\norm{\vec p}^2} \right)
\end{align*}
We call $\vec v = \frac{1}{\norm{\vec p}}\vec p$ a feasible direction. The set of all feasible direction $F$ is given by radially projecting the ellipsoid onto the Bloch surface from the origin. 
$$ F := \left\{ \frac{\vec p}{\norm{\vec p}} : \vec p = A \vec r + \vec t \text{ for } \norm{\vec r} = 1, \vec p \neq 0 \right\} $$

\begin{figure}[htbp]
    \centering
    \includegraphics[width=0.4\linewidth]{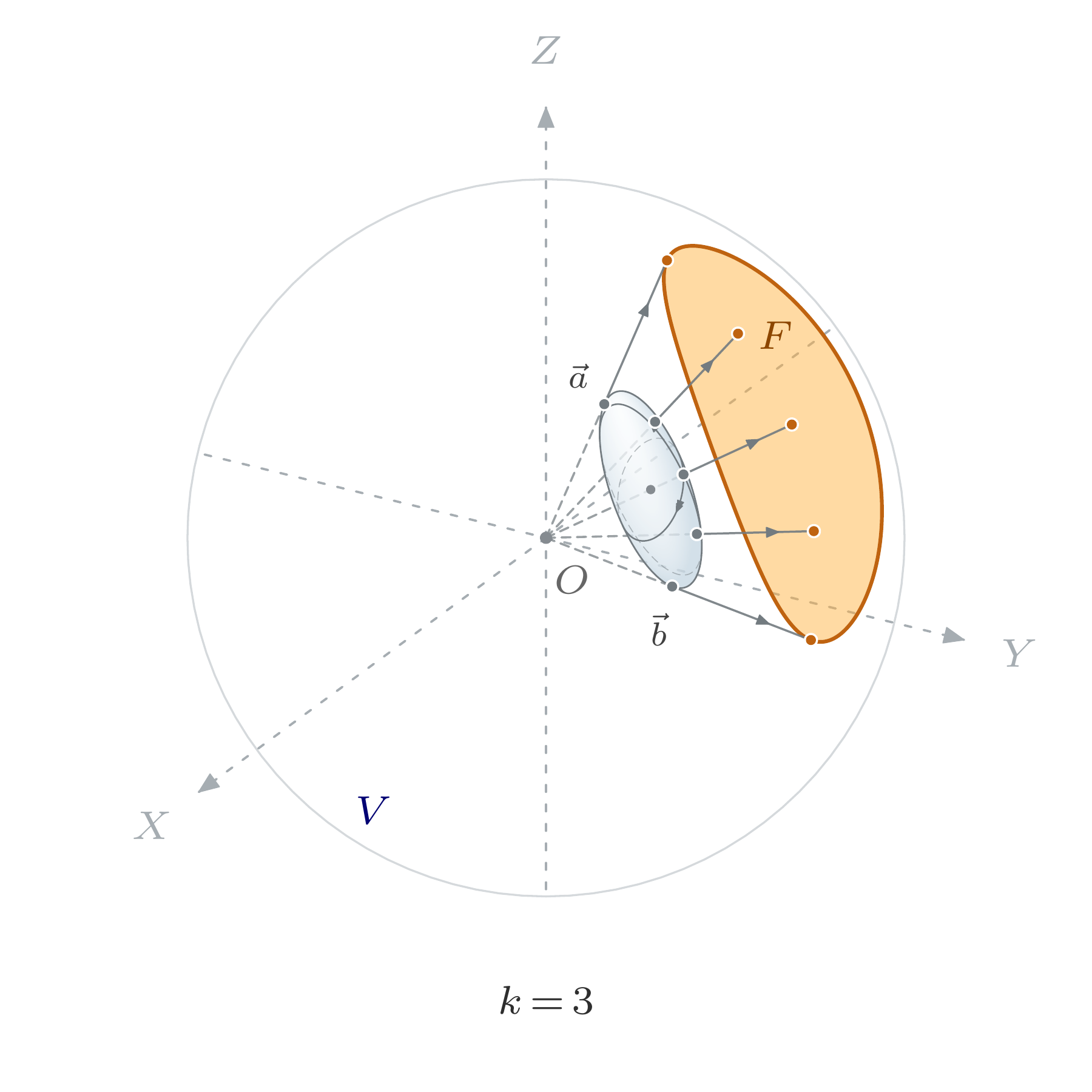}

    \caption{Radial projection of ellipsoid forms the feasible set.}
    \label{fig:blochFeasible}
\end{figure}

The largest obtainable $S$ is then given by optimizing over $\vec v \in F$
\begin{align}
    S_{\max} &:= \frac{\tr B - \min_{\vec v \in F} \vec v^T B \vec v}{2} \\
    &\leq \frac{\tr B - \lambda_{\min}(B)}{2} \notag
\end{align}
where $\lambda_{\min}(B)$ denotes the smallest eigenvalue of $B$. In general, the inequality may not be tight. 

To obtain a simple equality, we define a vector space $V$ containing the feasible set $F \subseteq V$. Namely, we define
\begin{equation}
    V := \im \aug{A_{\mathcal N}}{\vec t_{\mathcal N}}
    \label{eqn:V}
\end{equation}
where $\aug{A_{\mathcal N}}{\vec t_{\mathcal N}}$ is the augmented matrix generated by appending $\vec t_{\mathcal N}$ column to the end.
It is clear that $F \subset V$. Let $\dim V = k$

Further let $P$ be defined as isometry projecting $\R^k \to V$, i.e. $P^T P = \id_k, ~ \im P = V$. Then we have a similar bound
\begin{align*}
    S_{\max} &\leq \frac{\tr B - \min_{\vec v \in V, \norm{\vec v} = 1} \vec v^T B \vec v}{2} \\
    &= \frac{\tr B - \lambda_{\min}\left(P^T B P \right)}{2}
\end{align*}

\begin{restatable}[Eigenvalue description of $S_{\max}$]{lemma}{eigenAD}
    For $B$  defined as \eqref{eqn:Bdef}, and for $P$ defined as projection onto \eqref{eqn:V}, then maximum AD quantity $S$ achievable by any probe is given by
    \begin{equation}
        S_{\max} = \frac{\tr B - \lambda_{\min}\left(P^T B P \right)}{2}
        \label{eqn:Smax_eig}
    \end{equation}

    Moreover, let $\vec w^*$ be a unit eigenvector corresponding to the smallest eigenvalue of $P^TBP$, and let $\vec v^*=P\vec w^*$. Then at least one of $\vec v^*$ and $-\vec v^*$ is a feasible optimal direction.
    \label{lemma:maxS}
\end{restatable}

The approach is to show that $ a \vec v^*$ for non-zero scalar $a \in \R$ will be attained by some input $\vec r$. First we will show the following lemma to be used:
\begin{lemma}
    Let $\vec v^* \in V$ be a unit vector minimize $\vec v^T B \vec v$ for all unit vector $\vec v \in V$. Then for any $0\neq \vec v \in V$ and $\vec v \perp \vec v^*$
    \begin{equation}
        \vec v^T B \vec v > 0
    \end{equation}

    \label{lemma:strictPos}
\end{lemma}
\begin{proof}
    We can set $\vec w^* $ as the minimum eigenvector of $P^T B P$. Then $\vec v^* = P \vec w^*$ with $B \vec v^* = \lambda_{\min}\left(P^T B P \right) \vec v^*$. Then for $\vec v \perp \vec v^*$ we have 
    \begin{equation}
        \vec v^T B \vec v^* = 0
        \label{eqn:VBVortho}
    \end{equation}
    Without loss of generality, we can set $\norm{\vec v} = 1$.

    Now consider $\vec t_{\mathcal N}$. Because $\vec v$ and $\vec v^*$ are orthogonal, we can find $(a, b) \neq (0,0)$ such that $\vec u = a \vec v + b \vec v^* $ is orthogonal $\vec t \perp \vec u$. Moreover, we can set $a^2 + b^2=1$.
    Then it follows that $\vec u^T B \vec u = \norm{A^T \vec u}^2 \geq 0$.

    Furthermore, because equality would imply $\vec u \in \ker A^T = \im A^\perp$ and together with orthogonality with $\vec t$ would imply $\vec u \in V^\perp$, which would contradict with $\norm{\vec u} = 1$ in $V$, we have strict inequality $\vec u^T B \vec u > 0$.

    Then it follows that
    \begin{align*}
        \vec v^T B \vec v &\geq a^2 \left( \vec v^T B \vec v\right) + b^2 \left( \vec v^{*T} B \vec v^*\right) 
        = \vec u^T B \vec u > 0
    \end{align*}
    The first inequality follows from definition of $\vec v^*$ being the minimum; the third equality follows from inserting $2\vec v^T B \vec v^* = 0$ via \eqref{eqn:VBVortho}.
\end{proof}

Using above lemma, we can begin the proof for $S_{\max}$ characterization:

\begin{proof}[Proof of Lemma~\ref{lemma:maxS}]
    Let $\vec v^*$ be defined as Lemma~\ref{lemma:strictPos}. We want to show that there exists a unit vector $\norm{\vec r} = 1$ and a scalar $0\neq a \in \R$ such that
    \begin{equation}
        A \vec r + \vec t = a \vec v^*
        \label{eqn:feasible_cond}
    \end{equation}

    To that end, we reformulate this affine transformation to
    \begin{align*}
        -\vec t &= A\vec r - a\vec v^* \\
        &= \begin{bmatrix}
            A & \vec v^*
        \end{bmatrix} \begin{bmatrix}
            \vec r \\
            -a
        \end{bmatrix} 
    \end{align*}

    We define $M = \aug{A}{\vec v^*}$ as a $3\times 4$ augmented matrix. To show that there exists such suitable choice of $[\vec r^T,  -a]^T$, we will first show that $\vec t \in \im M$. 

    Because $\vec v^* \in V$, it is immediate that $\im M \subseteq V$. Showing $\vec t \in \im M$ now becomes equivalent to showing $\im M = V$.
    Consider for contradiction that $\im M \subsetneq V$, and that there is an excluded $\vec v' \in V$ that is not a member of $\im M$. Being vector spaces, we further specify that $\vec v' \perp \im M$. Therefore $\vec v '\in \ker A^T $ and $\vec v' \perp \vec v^*$.

    Using Lemma~\ref{lemma:strictPos}, we arrive at the contradiction
    \begin{align*}
        0 < \vec v'^T B \vec v' = \norm{A^T \vec v'}^2  - \left(\vec t^T \vec v' \right)^2 &= - \left(\vec t^T \vec v' \right)^2  \leq 0
    \end{align*}
    where second inequality comes from $\vec v' \in \ker A^T$. Hence such excluded $\vec v'$ cannot exists and we conclude $\vec t \in \Im M = V$.

    Now we show that there is $a\neq 0$ and $\norm{\vec r} = 1$ such that
    $$ M \begin{bmatrix}
        \vec r \\ -a
    \end{bmatrix} = -\vec t$$

    We so by showing that there exists a solution with $\norm{\vec r} < 1$ and extend it using the kernel of $M$ to length 1. Because $M$ is $3\times 4$, it has a non-trivial kernel. Let $[\vec h^T, b]^T \in \ker M$ be non-trivial. Because $\vec h = \vec 0$ implies $b\vec v^* = 0$, we can conclude there is at least one non-trivial kernel element with $\vec h \neq \vec 0$.

    Next, let $[\vec r_0^T, -a_0]^T$ be solution that minimizes $\norm{r_0}$. We will show that $\norm{\vec r_0} \leq 1$. Because it minimizes $\norm{\vec r}$ among all solutions, we can know that $\vec r_0 \perp \vec h$ for every $[\vec h^T, b] \in \ker M$; else, we can subtract said component to reduce $\norm{\vec r_0}$.
    Such orthogonality can be stated as 
    $$ \begin{bmatrix}
        \vec r_0 \\
        0
    \end{bmatrix} \in \ker M^\perp = \im M^T$$
    which means there exists $\vec v_0 \in V$ such that $\vec r_0 = A^T \vec v_0 $ and $\vec v^*\perp \vec v_0$.

    Recall that $\vec r_0$ satisfies \eqref{eqn:feasible_cond}, hence $A\vec r_0 + \vec t = a_0 \vec v^*$. Applying dot-product with $\vec v_0$ on both sides and using $A^T \vec v_0 = \vec r_0$ yields 
    \begin{equation}
        \norm{\vec r_0}^2 + (\vec t^T \vec v_0) = 0 
        \label{eqn:vPrimeNorm2}
    \end{equation}

    If $\vec v_0 = 0$, then $\vec r_0 = 0$ and conclusion $\norm{\vec r_0} \leq 1$ follows immediately. Otherwise, Lemma~\ref{lemma:strictPos} yields that
    \begin{align*}
        0 &< \vec v_0^T B \vec v_0 \\
        &= \norm{A^T \vec v_0}^2 - (\vec t^T \vec v_0)^2 \\
        &= \norm{\vec r_0}^2 - \norm{\vec r_0}^4
    \end{align*}
    where last equality utilized \eqref{eqn:vPrimeNorm2} to introduce $\norm{\vec r_0}^4$. Therefore $\norm{\vec r_0}^4 < \norm{\vec r_0}^2$ implies $\norm{\vec r_0} < 1$.

    Finally we utilize non-trivial kernel of $M$ to extend the solution to a unit length $\vec r^*$. Let $[\vec h^T , b] \in \ker M$ such that $A \vec h = -b\vec v^*$. Without loss of generality, let $\norm{ \vec h} = 1$.
    By orthogonality, setting 
    $$ \vec r^* = \vec r_0 \pm \sqrt{1 - \norm{\vec r_0}^2} \vec h $$
    yields a unit vector such that
    \begin{align*}
        A \vec r^* + t &= \left( a_0 \mp b \sqrt{1 - \norm{\vec r_0}^2}\right) \vec v^*
    \end{align*}
    
    If $a_0\neq0 $, at least one choice of sign gives a nonzero coefficient, since the two coefficients sum to $2a_0$..
    
    Otherwise, \(A\vec r_0=-\vec t\), and hence \(V=\operatorname{im}A\). Since \(\vec v^*\in V\), we can choose \(\vec h\) satisfying
    \[
    A\vec h=-\vec v^*.
    \]
    Thus \([\vec h^T,1]^T\in\ker M\), which retains a nonzero last component upon normalization. Since \(\|\vec r_0\|<1\), either choice of sign gives a nonzero coefficient.
    
    Hence
    $$ \min_{\vec v \in F} \vec v^T B \vec v  = \min_{\vec v \in V, \norm{\vec v} = 1} \vec v^T B \vec v = \lambda_{\min}\left( P^T B P\right)$$
    which concludes \eqref{eqn:Smax_eig}.
    
\end{proof}

We can finally give a simplified expression. 

\thmSmax*

\begin{proof}
    When $k=0$, the channel maps every input to the maximally mixed state. Hence $F=\varnothing$, and we set $S_{\max}=0$ by convention.

    For $\vec v \in V^\perp$, we have $A^T\vec v=0$ and
    $\vec t \perp \vec v$, hence $\vec v \in \ker B$.
    Thus, by the invariant subspace decomposition \cite{golub1996matrix}, all the non-zero eigenvalues of $B$ are contained in the spectrum of $P^T B P$.
    \begin{equation}
        \operatorname{spec}(B)
        = \operatorname{spec}(P^T B P)
        \cup \{\underbrace{0,\ldots,0}_{3-k}\}.
    \end{equation}

    Consider an orthonormal eigenbasis of $B$ restricted to $V$.
    By Lemma~\ref{lemma:strictPos}, the $k-1$ eigenvectors
    orthogonal to a minimum eigenvector have strictly positive
    eigenvalues. So these eigenvalues are precisely
    $\lambda_1,\ldots,\lambda_{k-1}$, as the additional zero
    eigenvalues cannot exceed them.

    Therefore, by \eqref{eqn:Smax_eig},
    \begin{align*}
        S_{\max}
        &= \frac{\tr B - \lambda_{\min}(P^T B P)}{2} \\
        &= \frac{\tr(P^T B P) - \lambda_{\min}(P^T B P)}{2} \\
        &= \frac{1}{2}\sum_{i=1}^{k-1}\lambda_i.
    \end{align*}

    Moreover, since $\lambda_i > 0$ for $i=1,\ldots,k-1$,
    we have
    \begin{equation}
        \vec v_i = \frac{1}{\lambda_i} B\vec v_i \in V.
    \end{equation}
    Hence the remaining orthogonal direction in $V$ is a
    minimum eigen-direction of $B$ restricted to $V$.
    By Lemma~\ref{lemma:maxS}, this direction is attainable
    up to sign, and any valid probe whose output lies along
    this direction achieves $S_{\max}$.
\end{proof}

\newpage
\section{Qubit channel followed by an erasure channel}
A Qurasure channel is defined by the composition of any qubit channel, $\mathcal{A}$, and an erasure channel, $\mathcal{J}_q$ (with erasure probability $0<q<1$): 
\begin{align}
    \mathcal{N}_{\mathcal{A},q} = \mathcal{J}_{q}\;\circ\; \mathcal{A}. 
\end{align}
To analyse their Gaussian limit, we find it convenient to express $\mathcal{N}_{\mathcal{A},q}$ as $\tilde{\mathcal{A}}\;\circ\;\mathcal{J}_{q}$. Here, we construct $\tilde{\mathcal{A}}:\mathbb{C}^{2}\oplus\mathbb{C}\to  \mathbb{C}^{2}\oplus\mathbb{C}$ by measuring the output of the erasure channel to check for flags, followed by the application of $\mathcal{A}$ in case of no erasure, while reporting the erasure flag otherwise. Mathematically, for $\rho \in \mathcal{B}(\mathbb{C}^{2}\oplus\mathbb{C})$, we have
\begin{align}
    \tilde{\mathcal{A}}(\rho) = \mathcal{A}(\Pi\rho\Pi) + \bra{e} \rho \ket{e} \ketbra{e}{e},
\end{align}
where $\Pi$ is the projection on the non-erased subspace. 

\begin{lemma}\label{lem:qurasure-commute}
    For all $X \in \mathcal{B}(\mathbb{C}^2)$, we have $\mathcal{J}_{q}\;\circ\; \mathcal{A} = \tilde{\mathcal{A}}\;\circ\;\mathcal{J}_{q}$.
\end{lemma}
\begin{proof}
    Since $\mathcal{A}$ is trace-preserving, both compositions
    map every $X \in \mathcal{B}(\mathbb{C}^2)$ to $(1-q)\mathcal{A}(X)
        + q\Tr(X)\ketbra{e}{e}.$\qedhere
\end{proof}
Consider that for a choice of an encoding axis for the Dicke basis, the emergent Gaussian channel for the qubit channel $\mathcal{A}$ is $\mathcal{G}$. Next we show that for the same encoding axis, the emergent Gaussian channel for $\mathcal{N}_{\mathcal{A},q}$ is given by $\mathcal{G}\;\circ\;\mathcal{L}_{1-q}$.

\begin{theorem}
    There exists encoding, $\tilde{\mathcal{E}}_n$ and decoding, $\tilde{\mathcal{T}}_n$, such that for every $E\geq 0$
    \begin{align}
        \lim_{n\to \infty}\norm{\tilde{\mathcal{T}}_n\circ \mathcal{N}^{\otimes n}_{\mathcal{A},q}\circ \tilde{\mathcal{E}}_n - \mathcal{G}\;\circ\;\mathcal{L}_{1-q}}_{\diamond, E} = 0,
    \end{align}
    whenever for $\mathcal{E}_n$ and $T_n$ in Eq.~\eqref{eq:conv-phi}, $\lim_{n\to \infty}\norm{T_n\circ \mathcal{A}^{\otimes n}\circ \mathcal{E}_n - \mathcal{G}}_{\diamond, E} = 0$.
\end{theorem}
\begin{proof}
    Take $\tilde{\mathcal{E}}_n = \mathcal{E}_n$ for every $n$. For every, $n$ and $\rho_{RA}$ with $\Tr{\hat{n}\rho_A}\leq E$. First, for any fixed $M$, we define the truncation channel $\mathcal{F}_M$, on $A$ as $$\rho\mapsto \mathcal{F}_M(\rho) =\Pi_M\rho\Pi_M + \Tr{(\mathbb{I}-\Pi_M)\rho}\ketbra{0}{0}.$$ Here, $\Pi_M = \sum_{k=0}^M\ketbra{k}{k}$. 
    
    Let us denote $\hat{\rho}^{M}_{RA} = \mathrm{id}_R\otimes \mathcal{F}_M(\rho_{RA})$. Then
    \begin{align}\label{eq:fock-cutoff-approx}
        \lim_{M\to \infty} \norm{\hat{\rho}^{M}_{RA}-\rho_{RA}}_1=0.
    \end{align}
This is because, $\epsilon_M=\Tr{\mathbb{I}_{R}\otimes(\mathbb{I}-\Pi_M)\rho_{RA}} \leq \frac{1}{M+1}\Tr{\sum_{k=M+1}^{\infty}k\ketbra{k}{k}\rho_A}\leq \frac{E}{M+1}$. Hence, using the gentle measurement lemma and the triangle inequality,
\begin{align}
    \norm{\hat{\rho}^{M}_{RA}-\rho_{RA}}_1 &\leq \norm{\Pi_M\rho_{RA}\Pi_M-\rho_{RA}} + \epsilon_M\nonumber\\
    &\leq 2\sqrt{\epsilon_M} + \epsilon_M \to 0,\label{eq:single_M}
\end{align}
as $M\to \infty$.
    
    Expanding~\footnote{We are suppressing the explicit dependence of $\sigma^{k,l}_R$ on $M$ in our notation} , $\hat{\rho}^{M}_{RA} = \sum_{k,l=0}^{M}\sigma^{k,l}_{R}\otimes \ketbra{k}{l}_A$, we can write $\mathrm{id}_R\otimes \mathcal{E}_n(\rho^M_{RA}) = \sum_{k,l=0}^{M}\sigma^{k,l}_{R}\otimes \ketbra{D^k_n}{D^l_n} + \tau_n\otimes \ketbra{D^0_n}{D^0_n}$. For every fixed $\rho_{RA}$ and $M$, $\tau_n=0$ for $n>M$. As $\mathrm{id}_R\otimes \mathcal{E}_n(\rho_{RA}) \in \mathcal{B}(\mathcal{H}_R\otimes \mathrm{Sym}^n(\mathbb{C}^2))$, for $n>M$, we can write
    \begin{align}
        \mathrm{id}_R\otimes (\mathcal{J}_q^{\otimes n}\circ\mathcal{E}_n)(\hat{\rho}^{M}_{RA}) =   \sum_{k,l=0}^{M}\sigma^{k,l}_{R}\otimes \sum_{\Vec{x}\in {0,1}^n} q^{\abs{\Vec{x}}}(1-q)^{n-\abs{\Vec{x}}} \Tr_{\Vec{x}}(\ketbra{D^k_n}{D^l_n})\otimes \ketbra{e}{e}^{\otimes \Vec{x}}        
        \end{align}
Thereafter, we have
\begin{align}
    \mathrm{id}_R\otimes (\tilde{\mathcal{A}}^{\otimes n}\circ\mathcal{J}_q^{\otimes n}\circ\mathcal{E}_n)(\hat{\rho}^M_{RA})=\sum_{k,l=0}^{M}\sigma^{k,l}_{R}\otimes \sum_{\Vec{x}\in {0,1}^n} q^{\abs{\Vec{x}}}(1-q)^{n-\abs{\Vec{x}}} {\mathcal{A}}^{\otimes \Vec{x}^c}\;(\Tr_{\Vec{x}}(\ketbra{D^k_n}{D^l_n}))\otimes \ketbra{e}{e}^{\otimes \Vec{x}}. 
\end{align}           
Now we choose the decoder $\tilde{\mathcal{T}}_n(\rho) = \sum_{j=0}^nT_{n-j}\left(\sum_{\abs{\Vec{x}}=j} (\bra{e}^{\otimes j}\otimes \bra{\Vec{x}})\;W(\rho)W^{\dagger}\;(\ket{e}^{\otimes j}\otimes \ket{\Vec{x}})\right) $. Here $W$ permutes the erasure flags to the end of the qubit arrays and keeps a record of the erasure pattern $\Vec{x}$. In particular, using the symmetry of the Dicke states and the permutation covariance of the IID channels, its action can be given as the following
\begin{align}
    W\;{\mathcal{A}}^{\otimes \Vec{x}^c}\;(\Tr_{\Vec{x}}(\ketbra{D^k_n}{D^l_n}))\otimes \ketbra{e}{e}^{\otimes \Vec{x}}\;W^{\dagger} = {\mathcal{A}}^{\otimes (n-j)}\;(\Tr_{j}(\ketbra{D^k_n}{D^l_n}))\otimes \ketbra{e}{e}^{\otimes j}\otimes \ketbra{\Vec{x}}{\Vec{x}}_X.
\end{align}
Therefore, we have
\begin{align}
     \mathrm{id}_R\otimes (\tilde{\mathcal{T}}_n\circ \mathcal{N}^{\otimes n}_{\mathcal{A},q}\circ \tilde{\mathcal{E}}_n)(\hat{\rho}^M_{RA}) = \sum_{j=0}^n \binom{n}{j}q^j(1-q)^{n-j}\; \mathrm{id}_R\otimes\left[T_{n-j}\circ {\mathcal{A}}^{\otimes (n-j)}\circ L_{n\to(n-j)}\circ \tilde{\mathcal{E}}_n\right](\hat{\rho}^M_{RA}).
\end{align}
Here we have adopted the notation from~\cite{choir2026} for the Loss channel between symmetric subspaces, $L_{n\to r}:=\Tr_{n-r}$. Furthermore, for every $n$, we define, $\mathcal{U}_n$, the conjugation by the Dicke-to-Fock isometry, $U_n=\sum_{k=0}^n\ketbra{k}{D^k_n}$. 

Therefore, using the triangle inequality and cutoff-diamond norm property for composition of channels involving the Loss channel followed by an arbitrary channel~(\cite{choir2026}, Equation IV.5), we can write
\begin{align}
   &\norm{\tilde{\mathcal{T}}_n\circ \mathcal{N}^{\otimes n}_{\mathcal{A},q}\circ \tilde{\mathcal{E}}_n-\mathcal{G}\circ \mathcal{L}_{1-q}}^{\mathrm{cut}}_{\diamond,M}\nonumber\\ \leq &\;\sum_{j=0}^n {n\choose j}q^j(1-q)^{n-j}\; \norm{T_{n-j}\circ {\mathcal{A}}^{\otimes (n-j)}\circ L_{n\to(n-j)}\circ \tilde{\mathcal{E}}_n - \mathcal{G}\circ \mathcal{L}_{1-q}}^{\mathrm{cut}}_{\diamond,M}\nonumber\\
   =&\;\sum_{j=0}^n {n\choose j}q^j(1-q)^{n-j}\; \norm{T_{n-j}\circ {\mathcal{A}}^{\otimes (n-j)}\circ \mathcal{U}^\dagger_{n-j}\circ \mathcal{U}_{n-j}\circ L_{n\to(n-j)}\circ \tilde{\mathcal{E}}_n - \mathcal{G}\circ \mathcal{L}_{1-q}}^{\mathrm{cut}}_{\diamond,M}\nonumber\\
   \leq&\;\sum_{j=0}^n {n\choose j}q^j(1-q)^{n-j} \norm{T_{n-j}\circ {\mathcal{A}}^{\otimes (n-j)}\circ \mathcal{E}_{n-j}-\mathcal{G}}^{\mathrm{cut}}_{\diamond,M} + \sum_{j=0}^n {n\choose j}q^j(1-q)^{n-j} \norm{\mathcal{U}_{n-j}\circ L_{n\to(n-j)}\circ \tilde{\mathcal{E}}_n-\mathcal{L}_{1-q}}^{\mathrm{cut}}_{\diamond,M}\label{eq:cutoffdiamond}
\end{align}
Now, using Hoeffding's inequality for the binomial random variable, $\{J\sim{n\choose j}q^j(1-q)^{n-j}\}$, denoting $\mathrm{Typ}_n^\delta:= [nq-n\delta,nq+n\delta]$, we have that
\begin{align}
    \mathbb{P}(J\notin \mathrm{Typ}_n^\delta) \leq 2\exp\left(-2n\delta^2\right).
\end{align}
Then the second term in Eq.~\eqref{eq:cutoffdiamond}, can be written as
\begin{align}
    &\sum_{j=0}^n {n\choose j}q^j(1-q)^{n-j} \norm{\mathcal{U}_{n-j}\circ L_{n\to(n-j)}\circ \tilde{\mathcal{E}}_n-\mathcal{L}_{1-q}}^{\mathrm{cut}}_{\diamond,M}\nonumber\\
    = &\;\sum_{j\in \mathrm{Typ}_n^\delta}{n\choose j}q^j(1-q)^{n-j} \norm{\mathcal{U}_{n-j}\circ L_{n\to(n-j)}\circ \tilde{\mathcal{E}}_n-\mathcal{L}_{1-q}}^{\mathrm{cut}}_{\diamond,M} + \sum_{j\notin \mathrm{Typ}_n^\delta}{n\choose j}q^j(1-q)^{n-j} \norm{\mathcal{U}_{n-j}\circ L_{n\to(n-j)}\circ \tilde{\mathcal{E}}_n-\mathcal{L}_{1-q}}^{\mathrm{cut}}_{\diamond,M}\nonumber\\
    \leq & \;\norm{\mathcal{U}_{n-j_*}\circ L_{n\to(n-j_*)}\circ \tilde{\mathcal{E}}_n-\mathcal{L}_{1-q}}^{\mathrm{cut}}_{\diamond,M} + 4\exp\left(-2n\delta^2\right),
\end{align}
where $j_* = \mathrm{argmax}_{j\in \mathrm{Typ}_n^\delta} \norm{\mathcal{U}_{n-j}\circ L_{n\to(n-j)}\circ \tilde{\mathcal{E}}_n-\mathcal{L}_{1-q}}^{\mathrm{cut}}_{\diamond,M}$. If we choose $\delta = \sqrt{\frac{\ln n}{n}}$, we have $4\exp\left(-2n\delta^2\right)\to 0$ as $n\to \infty$. Furthermore, we have $j/n\to q$ for all $j\in \mathrm{Typ}_n^\delta$ as $n\to \infty$. Then from Ref~\cite{choir2026}'s proof of Theorem IV.2, we conclude that under every fixed cut-off $M$, 
\begin{align}
    \norm{\mathcal{U}_{n-j_*}\circ L_{n\to(n-j_*)}\circ \tilde{\mathcal{E}}_n-\mathcal{L}_{1-q}}^{\mathrm{cut}}_{\diamond,M} \to 0
\end{align}
as $n\to \infty$. 

For the first term we again similarly write
\begin{align}
    &\sum_{j=0}^n {n\choose j}q^j(1-q)^{n-j} \norm{T_{n-j}\circ {\mathcal{A}}^{\otimes (n-j)}\circ \mathcal{E}_{n-j}-\mathcal{G}}^{\mathrm{cut}}_{\diamond,M}\nonumber\\
    \leq &\; \sum_{j\in \mathrm{Typ}_n^\delta}{n\choose j}q^j(1-q)^{n-j} \norm{T_{n-j}\circ {\mathcal{A}}^{\otimes (n-j)}\circ \mathcal{E}_{n-j}-\mathcal{G}}^{\mathrm{cut}}_{\diamond,M} + 4\exp\left(-2n\delta^2\right).
\end{align}
Again with the choice, $\delta = \sqrt{\frac{\ln n}{n}}$, for sufficiently large $n$, all $j\in \mathrm{Typ}_n^\delta$ satisfy $j\leq n\sqrt{q}\implies (n-j)\geq (1-\sqrt{q})n$. Therefore, we see that for all $j\in \mathrm{Typ}_n^\delta$, $(n-j)\to \infty$ as $n\to \infty$. Therefore, using Theorem 1, we conclude that the first term also asymptotically vanishes.

Therefore, we conclude that for every fixed Fock cutoff $M$,
    \begin{align}\label{eq:fixed-cutoff-convergence}
       \lim_{n\to\infty} \norm{\tilde{\mathcal{T}}_n\circ \mathcal{N}^{\otimes n}_{\mathcal{A},q}\circ \tilde{\mathcal{E}}_n-\mathcal{G}\circ \mathcal{L}_{1-q}}^{\mathrm{cut}}_{\diamond,M} =0. 
    \end{align}
To transfer it to the energy-constrained diamond norm, we note from Eq~\eqref{eq:fock-cutoff-approx} that any arbitrary faithful approximation of a state $\rho_{RA}$, satisfying the energy constraint, can be done by a state with finite Fock support, $M$, for sufficiently large $M$. In fact a fixed target error, $\epsilon$, and energy, $E$, it is sufficient to choose $M=9E/\epsilon^2$ (from Eq~\eqref{eq:single_M}). Then we take the limit $n\to \infty$ on this fixed Fock cutoff and apply Eq~\eqref{eq:fixed-cutoff-convergence}. We can do this procedure for every $\epsilon>0$. Explicitly we can write that for every $M$ and $n\geq M$,
\begin{align}
    \norm{\tilde{\mathcal{T}}_n\circ \mathcal{N}^{\otimes n}_{\mathcal{A},q}\circ \tilde{\mathcal{E}}_n-\mathcal{G}\circ \mathcal{L}_{1-q}}_{\diamond,E} \leq \norm{\tilde{\mathcal{T}}_n\circ \mathcal{N}^{\otimes n}_{\mathcal{A},q}\circ \tilde{\mathcal{E}}_n-\mathcal{G}\circ \mathcal{L}_{1-q}}^{\mathrm{cut}}_{\diamond,M} + 4\sqrt{\frac{E}{M+1}}+\frac{2E}{M+1}.
\end{align}
Then fixing an $M$ and taking $n\to \infty$, followed by $M\to \infty$, we conclude that for every fixed energy $E\geq 0$,
\begin{align}
    \boxed{\lim_{n\to\infty} \norm{\tilde{\mathcal{T}}_n\circ \mathcal{N}^{\otimes n}_{\mathcal{A},q}\circ \tilde{\mathcal{E}}_n-\mathcal{G}\circ \mathcal{L}_{1-q}}_{\diamond,E} =0}.
\end{align}
This completes the proof.
\end{proof}

\newpage
\section{Quantum capacity of a single-mode Gaussian channel is zero iff antidegradable}
In this section, we include the complete proof that a single-mode Gaussian channel has positive capacity if and only if it is not antidegradable. In contrast to the proofs of the same statement recently found in~\cite{mele2026bosonicthermal,yu_2026_25136214,Goel-2026}, we provide an explicit construction of the input state that achieves positive coherent information over such Gaussian channels.
\vspace{3mm}

For, $\mathcal{G}$, a single-mode Gaussian channel, given by the pair of $2\times 2$ real matrices $(K,M)$, we denote $y= \sqrt{\det M}$ and $\tau=\det K$. We know that the complete positivity and antidegradability conditions are given by~\cite{lami2019extendibility},
\begin{align}
    y &\geq \abs{\tau-1};\\
    y &\geq \frac{1}{2} + \abs{\tau -\frac{1}{2}}.
\end{align}
Therefore the Gaussian channels that are not antidegradable must satisfy $\tau>\frac{1}{2}$ and $\abs{\tau-1} \leq y < \tau$. 
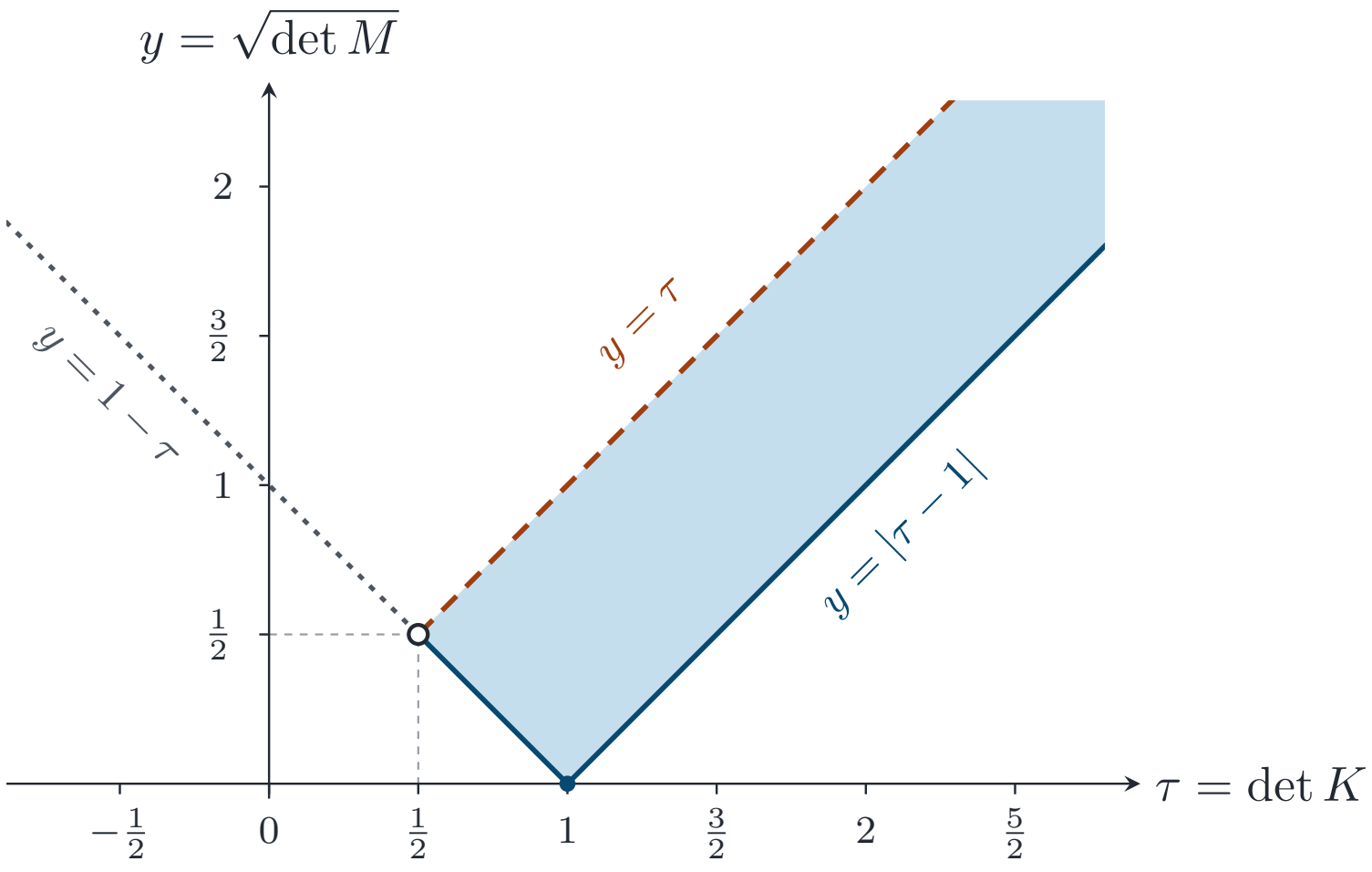
\begin{figure}[H]
  \centering
  \definecolor{axisink}{HTML}{222932}
  \definecolor{loweredge}{HTML}{074971}
  \definecolor{upperedge}{HTML}{9F3F10}
  \definecolor{coincident}{HTML}{4D5660}
  \definecolor{area}{HTML}{C4DEED}
  \definecolor{guide}{HTML}{929CA4}
  \resizebox{0.5\columnwidth}{!}{%
    \begin{tikzpicture}[
      x=21.5mm,y=21.5mm,
      every node/.style={inner sep=0pt,text=axisink,font=\fontsize{9}{11}\selectfont},
      tick/.style={font=\fontsize{8}{10}\selectfont},
      axis/.style={draw=axisink,line width=.45pt},
      project/.style={draw=guide,line width=.4pt,dash pattern=on 1.6pt off 1.55pt},
      bound/.style={line width=1.05pt,line join=round},
      openedge/.style={bound,dash pattern=on 4.2pt off 2.7pt}
    ]
      \path[use as bounding box] ([xshift=-21mm,yshift=-7mm]0,0)
        rectangle ([xshift=68mm,yshift=56mm]0,0);
      \begin{scope}
        \clip (-.88,0) rectangle (2.8,2.287);
        \fill[area] (.5,.5) -- (1,0) -- (3,2) -- (3,3) -- cycle;
        \draw[project] (0,.5) -- (.5,.5) -- (.5,0);
        \draw[coincident,line width=.95pt,dash pattern=on 1.3pt off 1.9pt]
          (.5,.5) -- (-1,2);
        \draw[loweredge,bound] (.5,.5) -- (1,0) -- (3,2);
        \draw[upperedge,openedge] (.5,.5) -- (3,3);
      \end{scope}
      \draw[axis,-stealth] (-.88,0) -- (2.92,0);
      \draw[axis,-stealth] (0,-.05) -- (0,2.35);
      \foreach \posn/\tickval in {-.5/{-\frac12},0/0,.5/{\frac12},1/1,1.5/{\frac32},2/2,2.5/{\frac52}}{
        \draw[axis] (\posn,0) -- ++(0,-2.15pt);
        \node[tick,anchor=base] at (\posn,-.198) {$\tickval$};
      }
      \foreach \posn/\tickval in {.5/{\frac12},1/1,1.5/{\frac32},2/2}{
        \draw[axis] (0,\posn) -- ++(-2pt,0);
        \node[tick,anchor=east] at (-.117,\posn) {$\tickval$};
      }
      \node[font=\fontsize{10}{12}\selectfont,anchor=west] at (2.965,0) {$\tau=\det K$};
      \node[font=\fontsize{10}{12}\selectfont,anchor=south] at (0,2.41) {$y=\sqrt{\det M}$};
      \node[text=coincident,rotate=-45] at (-.539,1.298) {$y=1-\tau$};
      \node[text=upperedge,rotate=45] at (1.26,1.54) {$y=\tau$};
      \node[text=loweredge,rotate=45] at (2.12,.835) {$y=|\tau-1|$};
      \draw[axisink,fill=white,line width=.8pt] (.5,.5) circle[radius=1.95pt];
      \fill[loweredge] (1,0) circle[radius=1.65pt];
    \end{tikzpicture}%
  }
  \caption{The shaded region denotes all the single-mode Gaussian channels that are not antidegradable. It satisfies $|\tau-1|\le y<\tau$ for
    $\tau>\frac12$.}
  \label{fig:tau-region}
\end{figure}

Now, we note that applying suitable input and output unitary, all single-mode Gaussian channels can be reduced either of the six canonical forms as given in~\cite{Caruso_2006}. Only channels in class $B_1,B_2,C$ belong to the shaded region. From~\cite{Holevo2007-tb}, we know that $B_1$ channels have unbounded quantum capacity. Hence, we only focus on $B_2$ and $C$ class of channels. Without loss of generality we can take their canonical form, $K = \sqrt{\tau}\;\mathbb{I}_2, M = y\;\mathbb{I}_2$. Therefore, the channel transforms the covariance matrix, $V$ and the first moment, $m$ as $V\mapsto KVK^T+M$ and $m\mapsto Km$ respectively.

\subsection{Input state for the coherent information}
We define two states $\ket{\psi_+}$ and $\ket{\psi_-}$ in the position basis, given by their wavefunctions 
\begin{align}
    \psi_+(x) = \langle x|\psi_+\rangle = \begin{cases}
        f(x), & x>0 \\
        0. & x\leq 0
    \end{cases}
\end{align}
and $\psi_-(x) = \psi_+(-x)$. Therefore, $\psi_+(x)$ has support only on $x>0$ while $\psi_-(x)$ has support only on $x<0$ and they are mirror reflection of each other. We take $f(x)$ real, continuous, differentiable and square integrable for now and fully specify the function later on.

Consider the isometric extension, $\mathcal{U}_\mathcal{G}:A\to BE$ of the Gaussian channel, $\mathcal{G}$. We take the pure state ensemble $\rho_{LA} = \frac{1}{2}\ketbra{+}{+}_L\otimes \ketbra{\psi_+}{\psi_+}_A + \frac{1}{2}\ketbra{-}{-}_L\otimes \ketbra{\psi_-}{\psi_-}_A$ with the input to the channel being $\rho_A$. Furthermore, denote $\rho_{LBE} = (\mathbb{I}_L\otimes \mathcal{U}_\mathcal{G}) \;\rho_{LA}\;(\mathbb{I}_L\otimes \mathcal{U}^\dagger_\mathcal{G})$. We can write the coherent information of the channel on input $\rho_A$ as
\begin{align}
    I_c(\rho_{A},\mathcal{G}) = S(L|E)_{\rho} - S(L|B)_{\rho},
\end{align}
where $S(A|B)=S(AB)-S(B)$ denotes the conditional entropy. To show that $I_c(\rho_A,\mathcal{G})>0$ with some choice of states $\ket{\psi_\pm}$, we upper bound $S(L|B)$ and lower bound $S(L|E)$ respectively in the next two subsections.

\subsection{Upper bound on $S(L|B)$}
Bob can perform an $x$-homodyne measurement on his output and obtain a random variable $Q'$. For convenience, we work with the random variable $Q:=Q'/\sqrt{\tau}$. For the joint probability distribution $P(L,Q)$ we can therefore write, using the strong subadditivity of von Neumann entropy, $S(L|B)_\rho \leq H(L|Q)_P$. For any other conditional probability distribution, $\hat{P}(L|Q)$, using the non-negativity of the relative entropy, it follows that
\begin{align}
   S(L|B)_\rho \leq H(L|Q)_P \leq \mathbb{E}_{P(L,Q)}[-\log \hat{P}(L|Q)].
\end{align}

Now we determine the distribution $P(L,Q)$. We note that for either $L=\pm$, the conditional probability density of the rescaled homodyne outcome is given by the Gaussian convolution~\cite{Dariano01111997,AMOSOV2018165},
\begin{align}
    P(Q=q|L) = \frac{1}{\sqrt{2\pi u}}\int_{-\infty}^\infty dx\; \abs{\psi_L(x)}^2\;\exp\left({-\frac{\abs{q-x}^2}{2u}}\right),
\end{align}
where $u=y/\tau$. Therefore, we have $P(L,Q) = \frac{1}{2}P(Q=q|L)$. Furthermore, for the upper bound we choose the conditional probability, for some $a>0$,
\begin{align}
    \hat{P}(L=+|Q=q) = \frac{1}{1+\exp(-aq\abs{q})}, \quad \hat{P}(L=-|Q=q) = 1- \hat{P}(L=+|Q=q).
\end{align}
Then a straightforward calculation shows that
\begin{align}
    \mathbb{E}_{P(L,Q)}[-\log \hat{P}(L|Q)] &\leq \frac{1}{\ln 2}\left(1+\frac{1+au}{2}\right) \int_{0}^\infty dx\;\exp\left(-\frac{a x^2}{1+2ua}\right)\; f(x)^2\nonumber
\end{align}
Combining,
\begin{align}\label{eq:upper-bound}
    S(L|B)_{\rho} \leq \frac{1}{\ln 2}\left(1+\frac{\tau+ay}{2\tau}\right) \int_{0}^\infty dx\;\exp\left(-\frac{a\tau x^2}{\tau+2ya}\right)\; f(x)^2. 
\end{align}

\subsection{Lower bound on $S(L|E)$}
Consider the wavefunction of a squeezed vacuum of position variance, $V$, given by 
\begin{align}
    \phi_V(x) = (2\pi V)^{-1/4}\; \exp\left(-\frac{x^2}{4V}\right).
\end{align}
Assume that Bob performs a measurement with $\{K_0:=\ketbra{\phi_V}{\phi_V}, K_1:=\mathbb{I}-\ketbra{\phi_V}{\phi_V}\}$. We use the isometric extension, $\mathcal{V}:B\to BGF$, given by $\mathcal{V} = \sum_{i=0,1} K_i \otimes \ket{i}_G\ket{i}_F$. Denoting the probability of each outcome by $p_{i}$ for $i=0,1$, we can use the strong subadditivity of von Neumann entropy to write
\begin{align}\label{eq:chain2}
    S(L|E)_\rho \geq S(L|EF)_\rho = \sum_{i=0,1} p_i S(L|E)_{\rho_i}\geq p_0S(L|E)_{\rho_0}.
\end{align}
Here we have used the fact that
\begin{align}
    \rho^{LE}_i = \frac{1}{2p_i} \sum_{l=+,-} \ketbra{l}{l}_L\otimes \Tr_{B}[(K_i\otimes \mathbb{I}_E)\;\mathcal{U}_{\mathcal{G}}\;\ketbra{\psi_l}{\psi_l}\;\mathcal{U}^\dagger_{\mathcal{G}}\;(K^\dagger_i\otimes \mathbb{I}_E)],
\end{align}
is separable for $i=0,1$ implying that $S(L|E)_{\rho_i}\geq 0$. Denoting $\ket{e_l} = (\bra{\phi_V}\otimes \mathbb{I}_E)\;\mathcal{U}_{\mathcal{G}}\ket{\psi_l}$, we can write
\begin{align}
    \rho^{LE}_0 = \frac{1}{2p_0}\sum_{l=+,-}\ketbra{l}{l}_L\otimes \ketbra{e_l}{e_l}_E,\qquad p_0 = \frac{1}{2}\sum_{l=+,-} \langle e_l|e_l\rangle. 
\end{align}
We evaluate
\begin{align}
    \langle e_l|e_l\rangle = \int_{-\infty}^\infty dx \int_{-\infty}^\infty dx'\; \psi_l(x) \psi_l(x')\; \bra{x'}\mathcal{U}^\dagger_{\mathcal{G}}(\ketbra{\psi_V}{\psi_V}\otimes \mathbb{I}_E)\mathcal{U}_{\mathcal{G}}\ket{x}.
\end{align}
Using results from~\cite{Genoni_2016}, it is straightforward to evaluate that
\begin{align}
    G(x,x'):=\bra{x'}\mathcal{U}^\dagger_{\mathcal{G}}(\ketbra{\psi_V}{\psi_V}\otimes \mathbb{I}_E)\mathcal{U}_{\mathcal{G}}\ket{x}= \frac{1}{\sqrt{2\pi\tau (V+y)}}\exp\left[-\frac{\tau(x+x')^2}{8(V+y)}-\frac{(V^{-1}+y)(x-x')^2}{8\tau}\right].
\end{align}
As $\psi_+(x)=\psi_-(-x)$ and $G(x,x')=G(-x,-x')$, we conclude that $\langle e_+|e_+\rangle = \langle e_-|e_-\rangle$ and 
\begin{align}
    p_0 = \int_0^\infty dx \int_0^\infty dx'\; f(x)f(x')\;G(x,x').
\end{align}
Introducing the normalised vectors $\ket{\Tilde{e}_l}=(\sqrt{p_0})^{-1}\ket{e_l}$, we find the conditional entropy is given by 
\begin{align}
    S(L|E)_{\rho_0} = 1 - S(E)_{\rho_0} = 1-h_2\left(\frac{1+\langle \tilde{e}_-|\tilde{e}_+\rangle}{2}\right).
\end{align}
Combining everything we have the following lower bound
\begin{align}
    S(L|E)_{\rho} \geq p_0\left[1-h_2\left(\frac{1+\langle \tilde{e}_-|\tilde{e}_+\rangle}{2}\right)\right].
\end{align}
\subsection{Positivity of coherent information}

To show positivity of coherent information, we choose the following function
\begin{align}
    f(x) = \frac{1}{\sqrt{Z}}\;e^{x^2/4-b^4x^2\ln(b^2x)}\;\sin[(b^2x\ln (b^2x))^2],
\end{align}
where $b=(\tau-y)/8\tau$ and $Z=\int_0^\infty [e^{x^2/4-b^4x^2\ln(b^2x)}\;\sin((b^2x\ln (b^2x))^2)]^2\; dx$. 
Moreover, we choose $$V=\frac{2}{\tau-y},\qquad a=\frac{\tau+y}{\tau-y}\;\frac{\tau}{2y}.$$
Denote $R(s) = e^{-s^2\ln s}\sin((s\ln s)^2)$. For $s\ge 1$, clearly $\abs{R(s)}\le 1\le s$. For $0<s<1$, set
$t=-\ln s$. Using $\abs{\sin x}\le \abs{x}$ and $xe^{-x}\le e^{-1}$
for $x\ge 0$, we obtain
\[
\frac{\abs{R(s)}}{s}
\le (te^{-t/2})^2 e^{te^{-2t}}
\le 4e^{-2+1/(2e)}<1.
\]
Hence $\abs{R(s)}\le s$ for all $s>0$. Moreover, for sufficiently
large $x$, we have
\[
e^{x^2/2}R(b^2x)^2
\le e^{[1/2-2b^4\ln(b^2x)]x^2}
\le e^{-x^2/2}.
\]
Thus $Z<\infty$ for every $b>0$. Then it follows from Inequality~\eqref{eq:upper-bound}, that
\begin{align}\label{eq:upp-fin}
    \boxed{S(L|B)_{\rho} 
     \leq \frac{1}{32Z}\sqrt{\frac{\tau-y}{2\tau}}<\frac{1}{32Z}.}
\end{align}
This can be seen as the following. Since $0<b<1/8$, we have
\[
\frac{a\tau}{\tau+2ya}-\frac12
=\frac{\tau-y}{4y}\ge 2b,
\qquad
1+\frac{\tau+ay}{2\tau}
=\frac54+\frac{1}{16b}\le\frac{1}{4b}.
\]
Hence, using $\abs{R(s)}\le s$, we obtain
\begin{align}
\frac{1}{\ln 2}\left(1+\frac{\tau+ay}{2\tau}\right)
\int_0^\infty e^{-\frac{a\tau x^2}{\tau+2ya}}f(x)^2\,dx
\le \frac{b^3}{4Z\ln 2}\int_0^\infty x^2e^{-2bx^2}\,dx
=\frac{\sqrt{\pi}\,b^{3/2}}{32\sqrt{2}Z\ln 2}
\le \frac{\sqrt b}{16Z}
=\frac{1}{32Z}\sqrt{\frac{\tau-y}{2\tau}}.
\end{align}

On Eve's side, the estimate is a bit more involved. Let $I_+ = Z\sqrt{2\pi\tau (V+y)}\langle e_+|e_+\rangle$, $I_- = Z\sqrt{2\pi\tau (V+y)}\langle e_-|e_+\rangle$ and $\mathcal{S}=(0,\infty)^2$. Then we can write for $\sigma=\pm$,
\begin{align}
    I_{\sigma} = \iint_{\mathcal{S}}  g(x)g(x')e^{2\sigma h xx'}\,dx\,dx'
\end{align}
Here,
\begin{align*}
g(x)=e^{cx^2}R(b^2x); \quad c=\frac{1}{4}-\frac{\tau}{8(V+y)}-\frac{V^{-1}+y}{8\tau},\;
h=\frac{V^{-1}+y}{8\tau}-\frac{\tau}{8(V+y)}.
\end{align*}
Moreover, consider
\begin{align}
    K = \iint_{\mathcal{S}} e^{-c(x^2+x'^2)}\cosh(2hxx')\,dx\,dx'=\frac14\iint_{\mathbb{R}^2}e^{-c(x^2+x'^2)+2hxx'}\,dx\,dx'
    =\frac{\pi}{4\sqrt{c^2-h^2}}.
\end{align}
Since
\[
c^2-h^2=\frac{2-(\tau-y)^2}{32\tau(V+y)},
\]
we obtain
\[
\frac{K}{\sqrt{2\pi\tau(V+y)}}
=\sqrt{\frac{\pi}{2-(\tau-y)^2}}
>\sqrt{\frac{\pi}{2}}>\frac65.
\]
Moreover, $\tau(V+y)\geq\tau V>2$, so $K>\sqrt{2}\pi>4$. We find that for both $\sigma=\pm 1$,
\begin{align}\label{ineq:diff-IminusK}
    \abs{I_\sigma -K}<2.
\end{align}
As $K>4$, this would imply $\frac{K}{2}<I_{\sigma}<\frac{3K}{2}$. In particular, this implies $I_+ >\frac{K}{2}$ and $\langle \tilde{e}_-|\tilde{e}_+\rangle = I_-/I_+>1/3$. Therefore we would obtain
\begin{align}
    ZS(L|E)_{\rho} &\geq Zp_0\left[1-h_2\left(\frac{1+\langle \tilde{e}_-|\tilde{e}_+\rangle}{2}\right)\right]\nonumber\\
    &= \frac{I_+}{\sqrt{2\pi\tau(V+y)}}\left[1-h_2\left(\frac{1+\frac{I_-}{I_+}}{2}\right)\right]\nonumber\\
    &> \frac{K}{2\sqrt{2\pi\tau(V+y)}}\left[1-h_2\left(\frac{2}{3}\right)\right] >\frac{3}{5}\cdot\frac{1}{15}=\frac{1}{25}. 
\end{align}
This implies $S(L|E)_{\rho}>\frac{1}{25Z}$, which together with Inequality~\eqref{eq:upp-fin} implies
\begin{align}
    \boxed{I_c(\rho,\mathcal{G})=S(L|E)_{\rho} - S(L|B)_{\rho} >\frac{7}{800Z}>0.}
\end{align}
Therefore we establish that for all single-mode Gaussian channels, $\mathcal{G}$, that are not antidegradable, we have $\mathcal{Q}(\mathcal{G})>0$.
\begin{proof}[Proof of the bound~\eqref{ineq:diff-IminusK}]
By substitution, $c-h=b$. Also, $h\ge0$ since
$(V+y)(V^{-1}+y)\ge(1+y)^2\ge\tau^2$. Set
\begin{equation}\label{eq:gc-moments}
  m_n=\int_0^\infty x^n g(x)\,dx,\qquad
  k_n=\cos\!\left(\frac{n\pi}{2}\right)
       \int_0^\infty x^n e^{-cx^2}\,dx.
\end{equation}
Expanding the exponential and the hyperbolic cosine gives
\begin{equation}\label{eq:gc-series}
  I_\sigma-K=\sum_{n=0}^\infty
  \frac{(2\sigma h)^n}{n!}(m_n-k_n)(m_n+k_n).
\end{equation}
We can integrate term by term since $c>h$ and $g$ decays faster than any Gaussian. To compare the moments, $m_n,k_n$, we write both integrals on the same ray in the complex plane. Put
\begin{equation}\label{eq:gc-phase}
  W(w)=iw^2\operatorname{Log}w\,(\operatorname{Log}w+i),
  \qquad \theta=\frac{\pi}{2}-b.
\end{equation}
Here $\operatorname{Log}$ is the principal logarithm. Since
$R(s)=\operatorname{Im}e^{W(s)}$ and
$k_n=\operatorname{Im}\int_0^{i\infty} z^n e^{cz^2}\,dz$,
rotating the real and imaginary axes for the integrals of $m_n$ and $k_n$ respectively to the ray $\arg z=\theta$ gives
\begin{equation}\label{eq:gc-ray}
  m_n\pm k_n=\operatorname{Im}\int_0^{\infty e^{i\theta}}
  z^n e^{cz^2}\bigl(e^{W(b^2z)}\pm1\bigr)\,dz.
\end{equation}
To justify the rotations, write $\ell=\ln s$ and note that
\begin{equation}\label{eq:gc-real-part}
  \frac{\operatorname{Re}W(se^{it})}{s^2}
  =-(1+2t)\ell\cos(2t)+(t+t^2-\ell^2)\sin(2t).
\end{equation}
This tends uniformly to $-\infty$ as $s\to\infty$ on $[0,\theta]$.
For $t\le\pi/8$ use $\cos(2t)\ge1/\sqrt2$, and for $t\ge\pi/8$
use $\sin(2t)\ge b$. The Gaussian decays for $\theta\le t\le\pi/2$,
and both integrands are bounded at zero. Thus the connecting arcs vanish. Furthermore, both integrands are analytic in their respective sectors away from the origin. Therefore Cauchy's integral theorem justifies the contour rotations.

On this ray, let $z=xe^{i\theta}$, $s=b^2x$ and $\omega=W(b^2z)$. Then
\begin{align}
  \operatorname{Re}\omega
  &\le s^2(5+5|\ell|-b\ell^2)
  \le s^2\left(5+\frac{25}{4b}\right)\le 7b^3x^2,\label{eq:gc-omega-real}\\
  |\omega|&\le s^2(\ell^2+7)\le s(1+5s+s^2)\le se^{5s}.\label{eq:gc-omega-abs}
\end{align}
Here $s(\ln s)^2\le(s-1)^2$ follows by Cauchy--Schwarz applied to $\int_1^s dt/t$.
Using $\cos(2b)\ge1-2b^2$, $c<1/4$ and $b\le1/8$, we obtain
\begin{equation}\label{eq:gc-gaussian}
  |e^{cz^2}|\,e^{\max(0,\operatorname{Re}\omega)}
  \le e^{(-c+2cb^2+7b^3)x^2}\le e^{-(h+3b/4)x^2}.
\end{equation}
Thus $|e^\omega-1|\le |\omega|e^{\max(0,\operatorname{Re}\omega)}$ and
$5s\le bx^2/4+25b^3\le bx^2/4+\ln 2$ give
\begin{equation}\label{eq:gc-moment-bounds}
  |m_n-k_n|\le 2b^2\int_0^\infty x^{n+1}e^{-(h+b/2)x^2}\,dx,\qquad
  |m_n+k_n|\le 2\int_0^\infty x^n e^{-(h+b/2)x^2}\,dx.
\end{equation}
Substituting and summing the exponential series gives
\begin{align}
  |I_\sigma-K|
  &\le 4b^2\iint_{\mathcal S}x e^{-h(x-x')^2-b(x^2+x'^2)/2}\,dx\,dx'\nonumber\\
  &\le 4b^2\int_0^\infty x e^{-bx^2/2}\,dx
       \int_0^\infty e^{-bx'^2/2}\,dx'
   =2\sqrt{2\pi b}\le\sqrt{\pi}<2.\label{eq:gc-conclusion}
\end{align}
This completes the proof.
\end{proof}

\subsection{Bound on the energy}
Now we prove that the energy of the input state is upper bounded by $e^{1/b^4}$.
\begin{proof}
Set $y=b^2x$ and $a=e^{1/(4b^4)-1/2}$. Up to normalization,
the wavefunction reads
\[
u(y)=g(y)\sin\phi(y),\qquad
g(y)=e^{y^2\ln(a/y)+(y^2-a^2)/2},\qquad
\phi(y)=y^2\ln^2 y.
\]
The inequality $\ln t\le t-1$ gives $g(y)\le e^{-(y-a)^2/2}$
and, since $(\ln g)'\le 2(a-y)$, $g\ge e^{-1}$ on $[a-1,a]$.
As $\phi'$ is increasing and exceeds $2$ on this interval,
integration by parts yields
\[
\|u\|_2^2\ge e^{-2}\int_{a-1}^a\sin^2\phi(y)\,dy
\ge \frac{e^{-2}}{4}.
\]
Writing $m=\max\{a,y\}$ and using $a>e^{1000}$, we have
\[
|u'|+b^{-4}y|u|\le 10m\ln^2(m)\,g\le m^2g.
\]
Hence the expectation value of the bosonic Hamiltonian is given by 
\begin{align*}
\langle \hat{n}\rangle+\frac{1}{2}
=\frac{b^4\|u'\|_2^2+b^{-4}\|yu\|_2^2}{2\|u\|_2^2}\le 2e^2b^4\int_0^\infty(a^4+y^4)e^{-(y-a)^2}\,dy\le 24e^2b^4a^4\le e^{1/b^4}.
\end{align*}
As the input states $\psi_{\pm}$ are mirror reflection of each other on the X axis about the origin, and the Hamiltonian is symmetric under $x\leftrightarrow-x$, the mean energy of the input state is also upper bounded by $e^{1/b^4}$.
\end{proof}

\newpage
\section{Independent noise is special}

Using the emergent Gaussian works well for independent XZ noise, achieving the optimal threshold ($\approx 0.1464466$, see Table~\ref{tab:pauli-gad-dd-thresholds}). It also captures the threshold for independent XZ noise with different parameters for X and Z, and of course independent noise in other bases (a unitary rotation, like XY). However, out of all unital channels, these are the only families which achieve the optimal threshold by simulation of an emergent Gaussian directly like this. We phrase this result in terms of two figures of merit, rather than work with thresholds of families of channels. Below, $\mathcal{F}$ is a measure of antidegradability such that $\mathcal{F} \leq 0 \iff \text{antidegradable}$. For the emergent Gaussian channels, we use the parameter $\mathcal{R}^{*}$, a slight variation on $S_{max}$ from Sec.~\ref{sec:visualizeAD}.

\begin{lemma}
	A mixed-Pauli channel is antidegradable if and only if $\mathcal{F} \leq 0$ where 
	\[
	\mathcal{F} := \sum_{i=1}^{4} p_i^2 - \tfrac{1}{2} - 4 \sqrt{p_1 p_2 p_3 p_4}.
	\]
\end{lemma}
\begin{proof}
	A result of \cite{paddock2017characterization} says a qubit-to-qubit channel is antidegradable if
	\[
	\mathcal{F} := \Tr J^2 - \Tr J_B^2 - 4 \sqrt{\det J}
	\]
	is nonpositive, where $J = (\idMap \otimes \mathcal{N})(\ketbra{\phi}{\phi})$ is the Choi state. Our claim follows by observing that $p_1, p_2, p_3, p_4$ are the eigenvalues of the Choi state, and $J_B = \id / 2$. Simply expand $\Tr J^2$ and $\det J$ as polynomials of the eigenvalues of $J$ to get the desired condition.
\end{proof}
\begin{lemma}
    For a mixed-Pauli channel with $p_1 \geq p_2 \geq p_3 \geq p_4$, 
    all emergent Gaussians are antidegradable if and only if $\mathcal{R}^{*} := (p_1 - p_4)^2 + (p_2 - p_3)^2 \leq \tfrac{1}{2}$. 
\end{lemma}
\begin{proof}
    In Bloch coordinates, a mixed-Pauli channel looks like $\vec{r} \mapsto A \vec{r}$ where $A$ is diagonal with entries 
    \begin{align*}
        a &= p_1 + p_2 - p_3 - p_4, \\
        b &= p_1 - p_2 + p_3 - p_4, \\
        c &= p_1 - p_2 - p_3 + p_4.
    \end{align*}
    Lemma~\ref{lemma:maxS} establishes that $S_{max}$ is half of the trace minus the smallest eigenvalue of $B = AA^{T}$ for our case, since there is no affine component ($\vec{t}$) of the transformation. For our ordering of Paulis, we get $a \geq b \geq c$, so we expect this to be $\tfrac{1}{2}(a^2 + b^2)$ in general. If this is the case, then 
    \[
        S_{max} = \tfrac{1}{2}(a^2 + b^2) = (p_1 - p_4)^2 + (p_2 - p_3)^2 = \mathcal{R}^{*},
    \]
    and we are done, since $S_{max} \leq \tfrac{1}{2}$ if and only if all emergent Gaussians are antidegradable. However, there are two technical exceptions: if $c$ is negative then $c^2$ may be a larger eigenvalue than $b^2$, and if $c = 0$ (or $b = 0$) then the rank is reduced. Both cases have the same resolution: if $c \leq 0$ then $p_1 + p_4 \leq p_2 + p_3$, and thus $p_1 \leq p_1 + p_4 \leq \tfrac{1}{2}$. Such a channel is antidegradable, and thus all the emergent Gaussians are antidegradable.
\end{proof}
The two thresholds, $\mathcal{F} \leq 0$ and $\mathcal{R}^{*} \leq \tfrac{1}{2}$ are polynomials in the $\sqrt{p_i}$'s and similar, but not identical. In fact, they are related by the equation 
\begin{equation}
\label{eq:gap}
\mathcal{F} = \mathcal{R}^{*} - \tfrac{1}{2} + 2(\sqrt{p_1 p_4} - \sqrt{p_2 p_3})^2,
\end{equation}
which we leave as an algebraic exercise. Notice that the gap vanishes if and only if $\sqrt{p_1 p_4} = \sqrt{p_2 p_3}$. With $p_1 \geq p_2 \geq p_3 \geq p_4$, we claim this happens for independent XY noise, i.e., channels of the form 
\begin{equation}
\label{eq:indepXY}
\rho \mapsto (1-p)(1-q)\rho + p(1-q)X \rho X + (1-p)qY \rho Y + pq Z \rho Z. 
\end{equation}
More generally, the gap vanishes for \emph{independent noise} channels, which we define as any channel that can be obtained by pre- and post-composition of unitaries with independent XY noise.

\begin{theorem}
	Independent noise channels have positive quantum capacity up to their antidegradability point (by a symmetric code). Conversely, there is a gap for any antidegradable unital channel that is \emph{not} independent noise. That is, for any unital on the boundary of antidegradability ($\mathcal{F} = 0$) there exists a ball around the channel for which the best emergent Gaussian channels are antidegradable. 
\end{theorem}
\begin{proof}
	First, suppose $\mathcal{N}$ is an independent noise channel and not antidegradable. There are (by definition) pre- and post-composition unitaries which transform $\mathcal{N}$ into independent XY noise (or vice versa), say with parameters $p, q \in [0,\tfrac{1}{2}]$. If $p_2 < p_3$, then we can further post-compose with a $\begin{psmallmatrix} 1 & 0 \\ 0 & i \end{psmallmatrix}$ phase gate to swap $X$ and $Y$ (and thus $p_2$ and $p_3$). The independent XY channel has $p_1 p_4 = pq(1-p)(1-q) = p_2p_3$, so $\mathcal{F} = \mathcal{R}^{*} - \tfrac{1}{2}$ per \eqref{eq:gap}. Since $\mathcal{N}$ is not antidegradable, we have $\mathcal{F} > 0$, and thus $\mathcal{R} > \tfrac{1}{2}$, and so the emergent Gaussian channel is not antidegradable. By Theorem~\ref{thm:positive-cap-gaussian}, the channel has positive capacity. The aforementioned pre- and post-composed unitaries change the encoding/decoding in this process, but ultimately $\mathcal{N}^{\otimes n}$ can still simulate the Gaussian channel to demonstrate positive capacity.
	
	In the other direction, suppose we have an antidegradable unital channel $\mathcal{N}$, which is not independent noise. Nonetheless, singular value decomposition of the produces pre- and post-composition unitaries $U, V$ such that $\mathcal{N} = V \circ \mathcal{N}' \circ U$, for some mixed-Pauli channel $\mathcal{N}'$ with Pauli probabilities $p_1, p_2, p_3, p_4$. Moreover, we may assume $p_1 \geq p_2 \geq p_3 \geq p_4$ by using post-composition with single-qubit Clifford gates to permute the Paulis. 

	Suppose toward a contradiction that $p_1 p_4 = p_2 p_3$. This implies the matrix $\begin{bsmallmatrix} p_1 & p_2 \\ p_3 & p_4 \end{bsmallmatrix}$ is not full rank, since its determinant is zero. However, the Pauli probabilities are a distribution, so some $p_i$ is nonzero and thus the matrix is rank one. Let us write $\begin{bsmallmatrix} p_1 & p_2 \\ p_3 & p_4 \end{bsmallmatrix} = uv^{T}$. Since the entries of the matrix sum to $1$, we may take $u$ and $v$ to sum to $1$. That is, we may take
	\begin{align*}
		u &= \begin{bmatrix}
			1-q \\
			q 
		\end{bmatrix} & v &= \begin{bmatrix}
			1-p \\
			p 
		\end{bmatrix}
	\end{align*}
	for $p, q \in [0,1]$. From this we derive $p_1 = (1-p)(1-q)$, $p_2 = p(1-q)$, $p_3 = (1-p)q$, and $p_4 = pq$, meaning that $\mathcal{N}'$ is independent XY noise of the form in \eqref{eq:indepXY}, and thus $\mathcal{N}$ is independent noise, a contradiction. We conclude that $\Delta = |\sqrt{p_1 p_4} - \sqrt{p_2 p_3}|$ is nonzero. 
	
	Now take a ball around $\mathcal{N}'$ where $|\sqrt{p_1 p_4} - \sqrt{p_2 p_3}| < \Delta/2$. Intersect with a ball around $\mathcal{N}'$ where $\mathcal{F} < \Delta^2/2$. In other words, a region where 
	\[
	\mathcal{R}^{*} - \tfrac{1}{2} = \mathcal{F} - 2(\sqrt{p_1 p_4} - \sqrt{p_2 p_3})^2 < \Delta^2/2 - 2 (\Delta/2)^2 = 0.
	\]
	Thus, for any unital channel within this ball, we have $\mathcal{R}^{*} < \tfrac{1}{2}$. This implies all emergent Gaussians for these channels are antidegradable.
\end{proof}

\clearpage
\endgroup

\end{document}